\pdfoutput=1
\documentclass[a4paper,11pt]{article}

\usepackage{jheppub}
\usepackage{graphicx}
\usepackage{epstopdf}
\usepackage{amsmath,amsthm,latexsym,amssymb,amsfonts,epsfig}
\usepackage{fontenc,layout}
\usepackage{float}
\usepackage{booktabs}
\usepackage{tabularx}
\usepackage{multirow}
\usepackage{enumerate}
\usepackage{hyperref}
\usepackage{makecell}
\usepackage[normalem]{ulem}
\usepackage{enumitem}
\usepackage{tikz}
\usetikzlibrary{arrows.meta, positioning, calc, patterns}
\usepackage{xcolor}

\newcommand{\be}{\begin{equation}}
\newcommand{\ee}{\end{equation}}
\newcommand{\bea}{\begin{eqnarray}}
\newcommand{\eea}{\end{eqnarray}}
\newcommand{\beq}{\begin{eqnarray}}
\newcommand{\eeq}{\end{eqnarray}}

\numberwithin{equation}{section}

\title{
Ultra-Low Nucleation Phase Transitions: Super-Hubble Bubbles and Non-Standard Dynamics
}

\author[a]{Haibin Chen,}
\author[a]{QiQi Fan,}
\author[a,b]{Yun Jiang,}

\affiliation[a]{\textit{Department of Physics, School of Physics and Astronomy, \\Sun Yat-sen University (Zhuhai Campus), Zhuhai 519082, China.}}

\affiliation[b]{\textit{Guangdong Provincial Key Laboratory of Quantum Metrology and Sensing, \\Sun Yat-sen University, Zhuhai, 519082, China.}}

\emailAdd{chenhb66@mail2.sysu.edu.cn}
\emailAdd{fanqq5@mail2.sysu.edu.cn}
\emailAdd{jiangyun5@sysu.edu.cn}

\abstract{

Strongly supercooled first-order phase transitions (FOPTs) have attracted considerable interest as potential sources of nanohertz gravitational waves. We identify a distinct regime of ultra-low-nucleation FOPTs, in which bubble nucleation is so strongly suppressed that the nucleation temperature becomes ill-defined and vacuum domination (VD) sets in before bubble collisions. In this regime, the expansion histories inside and outside bubbles differ substantially, leading to nonstandard phase-transition dynamics. We derive the physical false-vacuum volume fraction accounting for this inhomogeneous expansion and find that it can first decrease and then increase, so that apparent percolation does not necessarily imply successful completion. Nevertheless, we demonstrate that the phase transition can complete through the eventual collision of a small number of widely separated bubbles, whose mean separation can exceed the Hubble radius by an order of magnitude in the weak-coupling regime. We further show that reheating after bubble collisions can raise the temperature above the critical temperature, potentially triggering symmetry restoration and a subsequent phase transition. Our results establish ultra-low-nucleation FOPTs as a distinct dynamical regime, characterized by nonstandard completion, nontrivial percolation dynamics, and collision-driven reheating, with potential implications for primordial black hole formation, gravitational-wave production, and other cosmological relics.

}

\begin{document}

\maketitle

\section{Introduction}

Cosmological first-order phase transitions (FOPTs) provide a powerful probe of physics beyond the Standard Model. Their dynamics can lead to several observable relics, including the generation of the baryon asymmetry 
~\cite{Kuzmin:1985mm,Cohen:1993nk,Rubakov:1996vz,Morrissey:2012db} and the stochastic gravitational wave (GW) background~\cite{Kosowsky:1992rz,Caprini:2015zlo,Ruan:2018tsw,Caprini:2019egz,Liang:2021bde,NANOGrav:2023hvm,Caprini:2024hue} through out-of-equilibrium processes, and the formation of topological defects associated with spontaneous symmetry breaking~\cite{Zeldovich:1974uw,Kibble:1976sj,Digal:1995vd,Caldwell:2022qsj,Wei:2024qpy}.
The recent observation of nanohertz GW signals by pulsar timing arrays (PTAs)~\cite{Xu:2023wog,EPTA:2023fyk,Reardon:2023gzh} has further stimulated interest in supercooled FOPTs~\cite{Konstandin:2011dr,Kobakhidze:2017mru,Baratella:2018pxi,Wang:2020jrd,Levi:2022bzt,Sagunski:2023ynd,Madge:2023dxc,Xiao:2023dbb,Gonstal:2025qky,Schmitt:2025uap}, which can produce stronger GW signals through enhancing the released vacuum energy, while delaying bubble collisions to lower the characteristic GW frequency into the nanohertz range~\cite{Leitao:2015fmj,Ellis:2019oqb,Jinno:2019jhi,Lewicki:2020jiv,Ellis:2020nnr,Lewicki:2025hxg}.

In supercooled FOPTs, the onset of the phase transition (PT) is governed by the bubble nucleation rate $\Gamma$. As the Universe cools, $\Gamma$ typically grows exponentially until it becomes sufficiently large to produce an $\mathcal O(1)$ number of bubbles per Hubble volume. The corresponding temperature defines the conventional nucleation temperature $T_n$~\cite{Turner:1992tz}, which is commonly used to characterize the onset of the phase transition.
However, in sufficiently suppressed phase transitions, $\Gamma$ may never reach this threshold throughout the cosmological evolution, rendering $T_n$ ill-defined~\cite{Kurup:2017dzf,Cai:2017tmh,Kozaczuk:2019pet,Baum:2020vfl,Biekotter:2021ysx,Biekotter:2022kgf,Chen:2025ksr}. We refer to such cases as {\it low-nucleation phase transitions}. In these phase transitions, only a small number of isolated bubbles nucleate, with a mean separation that can exceed the Hubble radius. Consequently, the phase transition proceeds through the growth and eventual collision of these widely separated bubbles, rather than through the continued production of a dense bubble population. This can significantly delay the conversion of the false-vacuum regions, allowing the false vacuum to persist for an extended period.

Very recently, Refs.~\cite{An:2026hiq,An:2026ghw} demonstrated that a low-nucleation phase transition can eventually satisfy the conventional nucleation criterion $\Gamma/H^4 \gtrsim \mathcal{O}(1)$ if the Hubble parameter $H$ decreases sufficiently as the background energy density is diluted, for instance, following an inflationary epoch. In this case, the initially suppressed nucleation rate can eventually become sufficiently large relative to the Hubble expansion for the conventional nucleation criterion to be fulfilled.
In this work, we focus on a different and more challenging possibility, in which $\Gamma/H^4$ remains below $\mathcal{O}(1)$ throughout the cosmological evolution. 
In particular, as the Universe continues to cool, the radiation energy density redshifts while the false-vacuum energy remains approximately constant, eventually leading to vacuum domination~\cite{Konstandin:2011dr,Ellis:2018mja}. The resulting accelerated expansion can stretch the separation between the rare bubbles, further delaying their collisions and potentially hindering the completion of the phase transition. We refer to this subset of low-nucleation transitions that enter vacuum domination as {\it ultra-low-nucleation phase transitions}. From the perspective of old inflation, one might expect such phase transitions to fail because the false-vacuum background expands too rapidly for rare bubbles to fill space~\cite{Guth:1982pn}. 
However, Athron \emph{et al.}~\cite{Athron:2022mmm} showed that completion remains possible through the eventual collision of a small number of sufficiently large bubbles. This possibility motivates a more careful treatment of the dynamics of sparse bubbles beyond the conventional nucleation criterion. 

A central question is therefore how to determine whether the phase transition actually completes. In the standard treatment with a homogeneous FLRW background, the probability $P_f=e^{-I}$ that a point remains in the false vacuum can be identified as the comoving false-vacuum volume fraction. 
Turner et al.~\cite{Turner:1992tz} emphasized that completion requires the physical false-vacuum volume to decrease, which can be expressed as~\cite{Ellis:2018mja,Wang:2020jrd,Athron:2022mmm}
\[
\frac{d}{dt}\left[a^3(t)P_f(t)\right]<0.
\]
A related but distinct criterion is the continuum-percolation threshold, conventionally characterized by $P_f\simeq0.71$ and used to define a percolation temperature. Both criteria, however, rely on the assumption that the transition can be described by a single homogeneous scale factor and by a sufficiently dense bubble population.

Nonetheless, these assumptions become questionable in the ultra-low-nucleation regime. 
Once vacuum domination begins, the false-vacuum regions and true-vacuum bubble interiors undergo different expansion rates. The former begins to inflate, while the latter remain approximately radiation dominated. 
Consequently, the physical volume of the false vacuum cannot, in general, be tracked using a single scale factor.
Ref.~\cite{Athron:2022mmm} also recognized the need to account for the spatially varying expansion during a phase transition, but left its quantitative treatment for future work. This refinement is particularly important in the ultra-low-nucleation regime. Moreover, when bubbles are extremely sparse, the conventional percolation criterion need not coincide with the onset of bubble collisions. A small false-vacuum fraction can be reached geometrically even while the individual bubbles have not yet encountered one another. Thus, in the ultra-low-nucleation phase transitions, completion, percolation, and bubble collision become dynamically distinct.

In this work, we develop a systematic framework for low- and ultra-low-nucleation phase transitions that incorporates these effects. In Sec.~\ref{sec:Tx} we classify the possible dynamical regimes according to the existence of a conventional nucleation temperature and the onset of vacuum domination. In Sec.~\ref{sec:dyn_ultralowPT} we then formulate a two-scale-factor description that distinguishes the expansion of the false-vacuum exterior from that of the true-vacuum bubble interiors, and derive the corresponding physical false-vacuum fraction. Within this framework, we analyze the evolution of sparsely nucleated bubbles with potentially super-Hubble separations and determine the temperature $T_*$ at which the first bubble collision occurs. Sec.~\ref{sec:Num_res} is devoted to the representative particle-physics models, including a singlet scalar model and a toy model with a persistent barrier. We identify the parameter regions in which super-Hubble-separated bubbles can eventually collide and determine whether the corresponding phase transitions complete. 
The breakdown of the conventional percolation criterion is revealed in Sec.~\ref{sec:Percol_in_lownuclPT}. 
In particular, we show that the conventional percolation threshold can be reached before the first bubble collision, demonstrating that percolation alone does not provide a reliable characterization for ultra-low-nucleation phase transitions. Finally, in Sec.~\ref{sec:reh} we investigate reheating after delayed bubble collisions and show that the inhomogeneous expansion of the false- and true-vacuum regions can qualitatively modify the subsequent thermal evolution, including the possibility of symmetry restoration. Our conclusions are presented in Sec.~\ref{sec:conclusions}.

\section{Phase Transitions with Low Nucleation Rates}
\label{sec:Tx}

\subsection{Bubble Nucleation and the Breakdown of the Nucleation Temperature}

A first-order phase transition is characterized by the coexistence of a metastable false vacuum and a stable true vacuum, separated by an energy barrier. In finite-temperature quantum field theory, this structure is encoded in the effective potential $V_{\rm eff}$. The system initially resides in the false vacuum and can transition to the true vacuum through the nucleation of critical bubbles induced by quantum or thermal fluctuations. Once nucleated, these bubbles expand due to the pressure difference between the two phases and may eventually collide and coalesce, completing the transition.

In the conventional picture, the onset of bubble nucleation is characterized by the nucleation temperature $T_n$, defined as the temperature at which the expected number of nucleated bubbles within one Hubble volume becomes of order unity. This criterion can be expressed as
\be
\label{eq:nucldef}
N(T_n)
\equiv
\int_{t_c}^{t_n} dt\,\frac{\Gamma(t)}{H^3(t)}
\simeq
\int_{T_n}^{T_c}\frac{dT}{T}\,
\frac{\Gamma(T)}{H^4(T)}
\simeq 1 ,
\ee
where $\Gamma(T)$ is the bubble nucleation rate per unit physical volume and time, and $H$ is the Hubble expansion rate. The second expression assumes adiabatic cooling,
$dT/dt\simeq -H(T)T$, and $T_c$ denotes the critical temperature at which the two phases are degenerate.

The nucleation rate is given by~\cite{Coleman:1977py,Linde:1981zj}
\be
\Gamma(T)\approx A(T)e^{-S_E(T)},
\ee
where $A(T)$ is a prefactor setting the dimensional scale and $S_E(T)$ denotes the Euclidean action of the dominant tunneling configuration. In general, the transition can proceed through either quantum tunneling or thermally assisted tunneling. The former is described by an $O(4)$-symmetric bounce with $A(T)\sim R_0^{-4}$ and $S_E=S_4$, while the latter is described by an $O(3)$-symmetric finite-temperature bounce with $A(T)\sim T^4$ and $S_E=S_3(T)/T$. At high temperatures, the $O(3)$ contribution typically dominates, whereas at sufficiently low temperatures the $O(4)$ contribution may become relevant. Since the present work focuses on phase transitions occurring at very low temperatures, we explicitly check that the $O(4)$ contribution does not dominate in the parameter region of interest.
We therefore focus on the $O(3)$ bubble, for which the Euclidean action is
\be
S_3(T)=4\pi \int_0^\infty r^2 {\rm d}r~
\left[
\frac{1}{2}
\left(\frac{\partial \vec{\phi}}{\partial r}\right)^2
+
V_{\rm eff}(\vec{\phi}(r),T)
\right],
\ee
with the corresponding equation of motion
\begin{align}
\frac{d^2 \vec{\phi}(r)}{d r^2}
+\frac{2}{r}\frac{d\vec{\phi}(r)}{dr}
&=
\vec{\nabla} V_{\rm eff}(\vec{\phi}) ,
\label{eq:eom}
\end{align}
subject to
\be
\vec{\phi}(r\to\infty)=\vec{\phi}_F,
\qquad
\left.\frac{d\vec{\phi}}{dr}\right|_{r=0}=0,
\ee
where $\vec{\phi}_F$ denotes the false vacuum.

The nucleation criterion in Eq.~\eqref{eq:nucldef} effectively translates into an upper bound on the tunneling action. For electroweak-scale phase transitions, this gives the familiar estimate
\be
\frac{S_3(T_n)}{T_n}
\sim
4\ln\left(\frac{M_{\rm Pl}}{T_n}\right)
\simeq 140,
\ee
up to logarithmic and prefactor corrections~\cite{Wainwright:2011kj}. If this condition is never satisfied, bubble nucleation remains inefficient throughout the subsequent evolution and the conventional nucleation temperature $T_n$ is no longer well defined. The universe may then remain trapped in the metastable false vacuum for an extended period, a phenomenon commonly referred to as vacuum trapping~\cite{Biekotter:2022kgf,Baum:2020vfl,Biekotter:2021ysx}. For the electroweak phase transition, a permanently trapped false vacuum is phenomenologically unacceptable because the observed universe resides in the broken phase where fundamental particles acquire their masses through the Higgs mechanism.

\begin{figure}[t]
	\centering 
	\includegraphics[width=0.6\textwidth]{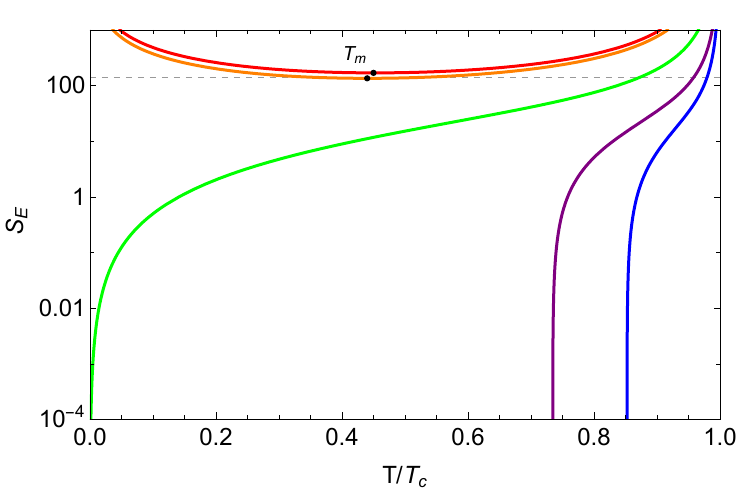}
	\caption{
	Representative temperature dependence of the Euclidean action $S_E(T)$ for usual rapid phase transitions with a rapidly decreasing action (blue and purple), strongly supercooled phase transitions with a slowly decreasing action (green), and phase transitions with a nonmonotonic, U-shaped profile (orange and red). 
	}
	\label{fig:SE_T}
\end{figure}

The existence of a well-defined nucleation temperature therefore depends crucially on the temperature dependence of the Euclidean action. Two qualitatively different behaviors are illustrated in Fig.~\ref{fig:SE_T}. In the conventional case, thermal corrections gradually weaken the barrier below $T_c$, causing $S_E(T)$ to decrease monotonically and the nucleation rate to increase rapidly. Once $\Gamma/H^4$ becomes sufficiently large, bubble nucleation becomes efficient and the phase transition proceeds promptly. If $S_E(T)$ decreases sharply just below $T_c$, one obtains $T_n\simeq T_c$, corresponding to a relatively fast phase transition (blue curve).

A qualitatively different behavior can arise when the decrease of $S_E(T)$ is much slower. This occurs, for example, in models with approximate scale invariance or conformal dynamics~\cite{Konstandin:2011dr,Marzo:2018nov,Ellis:2020nnr,Sagunski:2023ynd}. The nucleation rate then remains exponentially suppressed over a broad temperature range, delaying bubble formation to temperatures far below $T_c$. Such transitions are commonly referred to as supercooled phase transitions (green curve).
 
\begin{figure}[t]
	\centering 
	\includegraphics[width=0.49\textwidth]{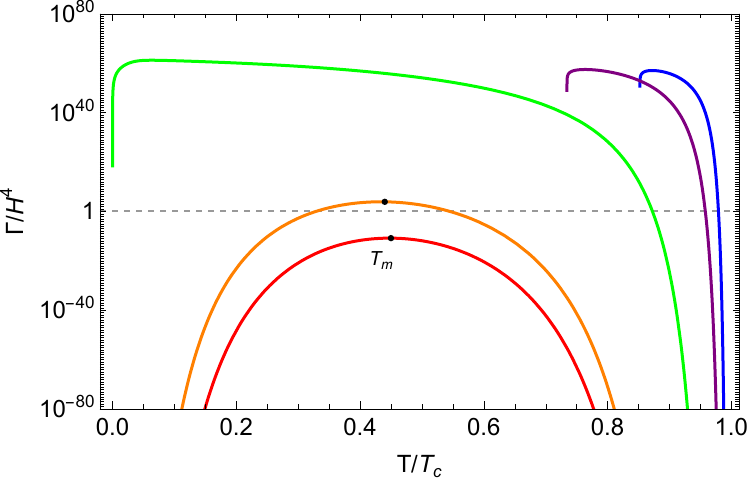}
	\includegraphics[width=0.49\textwidth]{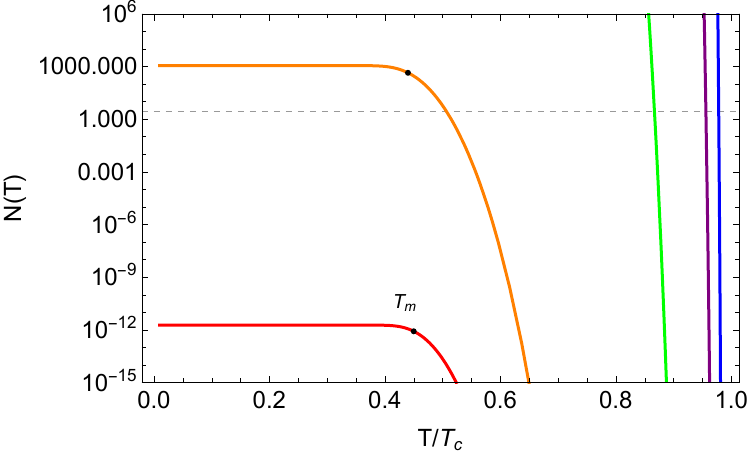}
	\caption{Temperature dependence of $\Gamma/H^4$ (left) and $N$ (right) defined in Eq.~\eqref{eq:nucldef}, with colors corresponding to the typical behaviors of $S_E(T)$ shown in Fig.~\ref{fig:SE_T}. Below the dashed line, the conventional nucleation criterion cannot be satisfied, and the nucleation temperature $T_n$ is therefore ill-defined.}
	\label{fig:Gamma_N}
\end{figure}

An even more distinctive situation occurs when $S_E(T)$ decreases below $T_c$ but subsequently increases again at lower temperatures, producing a U-shaped profile (orange and red curves). In this case, the Euclidean action reaches a minimum at an intermediate temperature $T_m$, and the nucleation rate correspondingly reaches a maximum, as illustrated in Fig.~\ref{fig:Gamma_N}. Unlike the conventional monotonic case, however, this maximum is finite and localized within a limited temperature interval. As the temperature decreases below $T_m$, the increasing tunneling action causes $\Gamma/H^4$ to become suppressed again.

This behavior has a direct consequence for the integrated nucleation measure. As the universe cools, $N(T)$ initially increases while $\Gamma/H^4$ is appreciable, but eventually approaches a finite asymptotic value,
\be
N_{\rm max}\equiv N(T\to 0).
\ee
This quantity measures the cumulative efficiency of bubble nucleation over the entire subsequent thermal history. If
\be
N_{\rm max}\lesssim \mathcal{O}(1),
\ee
the conventional nucleation condition is never satisfied and $T_n$ becomes ill-defined. Bubble nucleation remains inefficient even though the tunneling rate may reach a maximum around $T_m$. We refer to this class of phase transitions as {\it low-nucleation phase transitions}. 

\subsection{Low-Nucleation and Ultra-Low-Nucleation Regimes}
\label{sec:low_and_ultra-low_nucl}

A common origin of low nucleation rate is the persistence of a barrier separating the false and true vacua down to very low or even zero temperature~\cite{Ellis:2018mja,Wang:2020jrd}. In such cases, the tunneling rate does not grow monotonically as the universe cools. Instead, it can become localized around $T_m$ at which the Euclidean action reaches its minimum. 
Near this minimum, and assuming that the prefactor varies slowly compared with the exponential contribution, the nucleation rate can be approximated by a Gaussian in cosmic time~\cite{Megevand:2016lpr},
\be
\Gamma(t)
\simeq
\Gamma_m
\exp\left[
-\frac{1}{2}\beta'^2(t-t_m)^2
\right],
\ee
where
\be
\beta'^2
\equiv
-\left.\frac{d^2 S_E}{dt^2}\right|_{t=t_m},
\ee
and $\Gamma_m=\Gamma(t_m)$. Here $\beta'^{-1}$ characterizes the temporal width of the localized nucleation episode. Unlike the conventional parameter $\beta$, which characterizes an approximately exponential nucleation rate, $\beta'$ describes the width of a localized nucleation profile and should not in general be identified with the usual inverse transition duration.

The resulting bubble production is therefore concentrated within a finite interval around $t_m$, rather than increasing continuously throughout the cooling history. The total number of nucleated bubbles can consequently remain small even when the nucleation rate reaches a well-defined maximum. 
When the cumulative nucleation remains insufficient to satisfy the conventional criterion in Eq.~\eqref{eq:nucldef}, the transition belongs to the low-nucleation regime introduced above.

The localized and inefficient bubble production can significantly prolong the survival of the metastable false vacuum. 
If the false vacuum persists sufficiently long, its vacuum energy density may eventually overtake the redshifting radiation energy density, causing the universe to enter a transient vacuum-dominated (VD) phase. 

Low nucleation and vacuum domination are nevertheless logically distinct phenomena. The former describes the efficiency and temporal structure of bubble production, whereas the latter describes the cosmological background in which the phase transition evolves. A phase transition can therefore exhibit suppressed nucleation while remaining radiation dominated, or it can enter a VD phase even when a conventional nucleation temperature exists and the nucleation rate grows rapidly. These two aspects provide two independent organizing principles for classifying first-order phase transitions, leading to the four regimes summarized in Table~\ref{tab:classification}.

Of particular interest is the regime in which extremely inefficient nucleation is accompanied by vacuum domination.  We refer to this regime as {\it ultra-low-nucleation phase transitions}. In this case, only a small number of bubbles may be produced before the background becomes vacuum dominated. The resulting dynamics can involve a bubble separation comparable to or larger than the Hubble radius, and the completion of the phase transition can no longer be understood solely within the standard picture of continuously nucleated bubbles and conventional percolation in a radiation-dominated universe.

\begin{table}[t]
	\caption{Classification of first-order phase transitions according to whether a well-defined nucleation temperature $T_n$ exists (rows) and the cosmological background during the transition (columns), distinguishing radiation domination (RD) from VD.}
	\centering
	\renewcommand{\arraystretch}{1.5} 
	\begin{tabularx}{\textwidth}{c|X|X}
		\hline
		& \textbf{Completion during RD} & \textbf{Evolution into VD} \\
		\hline
				\textbf{$T_n$ exists} 
		& \textbf{Supercooled PTs\textsuperscript{a}:} bubble nucleation is sustained and cumulative; percolation occurs collectively in the RD background; both \(T_n\) and \(T_p\) are well defined. 
		& \textbf{Ultra-supercooled PTs:} nucleation rate is strongly suppressed; percolation, if it occurs, takes place in an inflating background.~\cite{Konstandin:2011dr,Megevand:2016lpr,Kobakhidze:2017mru,Ellis:2018mja,Jinno:2019jhi,Wang:2020jrd,Eichhorn:2020upj,Freese:2022qrl,Athron:2022mmm,Levi:2022bzt,Xiao:2023dbb,Athron:2023mer,Li:2025nja}\\
		\hline
		\textbf{No $T_n$} 
		& \textbf{PTs with low nucleation:} no well-defined nucleation temperature \(T_n\); transition proceeds via rare, effectively instantaneous bubble formation with super-Hubble mean separation.~\cite{Guth:1982pn,Athron:2022mmm,Giombi:2025tkv} 
		& \textbf{PTs with ultra-low nucleation:} bubble nucleation remains extremely suppressed; super-Hubble separation persists in a vacuum-dominated background, strongly hindering completion.~\cite{Athron:2022mmm}\\
		\hline
	\end{tabularx}
	\label{tab:classification}
\begin{minipage}{\textwidth}
	\footnotesize
	\textsuperscript{a} In the literature, terms such as ``(strongly) supercooled'' are often used broadly to describe phase transitions with $T_n,T_p\ll T_c$, including those that undergo vacuum domination. In this work, we adopt a distinction between supercooled and ultra-supercooled PTs based on whether the phase transition completes during the RD era or evolves into the VD era.
\end{minipage}
\end{table}

\subsection{False-Vacuum Fraction and Standard Completion Criteria} 
\label{sec:TpandTf}

The progress of a first-order phase transition can be quantified by the fraction of the universe that remains in the false vacuum. Initially, the universe resides entirely in the false vacuum. As bubbles nucleate and expand, this fraction decreases.

Following the standard stochastic description~\cite{Guth:1979bh,Guth:1981uk}, and assuming a homogeneous cosmic expansion governed by a universal scale factor $a(t)$, the fraction of the physical volume that resides in the false vacuum at time~$t$, denoted $\bar{\mathcal{V}}_f$, can be identified with the probability $P_f(t)$ that a randomly chosen point in space has not been encompassed by any nucleated true-vacuum bubble,
\be
\bar{\mathcal{V}}_f = P_f(t) =\exp\left[-\int^{t}_{t_c}dt'~\Gamma(t')V(t',t)\frac{a^3(t')}{a^3(t)}\right],
\label{eq:Pf1}
\ee
where $V(t',t)$ is the physical volume at time~$t$ of a bubble nucleated at time $t'$ and subsequently expanding with wall velocity $v_w$,
\be
V(t',t)=\frac{4}{3}\pi\left[\left(\frac{R_0(t')}{a(t')}+\int^t_{t'}\frac{dt''v_w(t'')}{a(t'')}\right)a(t)\right]^3.
\ee
Here $R_0(t')$ denotes the initial bubble radius. Since it is typically much smaller than the radius generated by subsequent expansion, it can generally be neglected.

Writing  $P_f(t)=e^{-I(t)}$, one finds\footnote{The quantity $I(t)$ represents the extended volume of all (real and overlapping) bubbles rather than the true-vacuum volume fraction itself, and therefore overestimates the converted volume. This does not affect the validity of Eqs.~\eqref{eq:Pf1}-\eqref{eq:Pf2}, see Ref.~\cite{Athron:2023xlk} for details.} 
\be 
I(t)=\frac{4\pi}{3}\int^t_{t_c}dt'\Gamma(t')a(t')^3\left(\int^t_{t'}\frac{dt''v_w(t'')}{a(t'')}\right)^3, \label{eq:Pf2}
\ee
which can be rewritten in temperature form using $dT/dt=-H(T)T$ assuming adiabatic expansion,  
\be	
\label{Tp_cal}
I(T)=\frac{4\pi}{3}\int^{Tc}_TdT'\frac{\Gamma(T')}{H(T')T'^4}\left(\int^{T'}_TdT''\frac{v_w(T'')}{H(T'')}\right)^3. 
\ee

In the standard picture of continuously nucleated bubbles, the percolation criterion is conventionally defined by
\be
P_f(T_p)=e^{-I(T_p)}\simeq 0.71,
\ee
or equivalently $I(T_p)\simeq0.34$, corresponding to the formation of a spanning cluster of true-vacuum bubbles~\cite{Rintoul:1997tze,lorenz2001precise,lin2018continuum,li2020numerical,Athron:2022mmm}.
The phase transition completes at a later time when the remaining false-vacuum fraction becomes sufficiently small. We define the completion temperature operationally through
\be
P_f(T_f)=\epsilon\ll1,
\label{eq:Tfdef}
\ee
with $\epsilon=0.01$.
These criteria provide a useful baseline for conventional phase transitions. As we will show below, however, they require care when applied to low- and ultra-low-nucleation phase transitions, particularly once the background becomes vacuum dominated. In that regime, the physical false-vacuum fraction and the comoving false-vacuum fraction can exhibit qualitatively different behavior, and the conventional percolation criterion does not provide a reliable characterization of completion.

\subsection{Measures of Supercooling}
\label{sec:supercooling_def}

A commonly used measure of supercooling is the fractional temperature drop below the critical temperature~\cite{Athron:2022mmm},
\be
\label{eq:deltanp}
\delta_{n/p}
\equiv
\frac{T_c-T_{n/p}}{T_c},
\ee
which quantifies how far the universe cools below $T_c$ before nucleation or percolation becomes effective. When $T_n$ or $T_p$ is well defined, $\delta_{n/p}$ provides a simple and largely model-independent measure of supercooling.

Other commonly used quantities include the vacuum-energy fraction $\alpha$ and the inverse duration parameter $\beta/H$. A large $\alpha$ indicates that the vacuum energy is large compared with the radiation energy density, while a small $\beta/H$ corresponds to a transition that evolves slowly compared with the Hubble expansion. Although large $\alpha$ and small $\beta/H$ are often associated with strong supercooling, they characterize the energy budget and temporal evolution of the phase transition rather than the temperature drop itself. Moreover, the conventional definition of $\beta/H$ assumes an approximately exponential nucleation rate and therefore becomes ambiguous when the nucleation rate is localized around a finite temperature.

In low-nucleation phase transitions, $T_n$ and, in some cases, $T_p$ may not be well defined, making the conventional measures of supercooling difficult to apply. 
More importantly, strong supercooling and low nucleation characterize different aspects of the transition: the former concerns the temperature at which the phase transition becomes effective, whereas the latter concerns the efficiency and temporal evolution of bubble production. Vacuum domination provides yet another independent characterization of the cosmological background. 

\section{Dynamics of Sparse Bubbles}
\label{sec:dyn_ultralowPT}

\subsection{Vacuum Domination and Two-Scale-Factor Expansion}
\label{sec:comple_fail}

As discussed above, ultra-low nucleation leads to a sparse population of bubbles, with a mean separation that can become comparable to or larger than the Hubble radius. The phase transition may therefore be substantially prolonged, allowing the false vacuum to survive for an extended period. During this period, the vacuum energy can eventually become comparable to, and subsequently dominate over, the radiation energy density.

\begin{figure}[t]
	\centering 
	\includegraphics[width=0.7\textwidth]{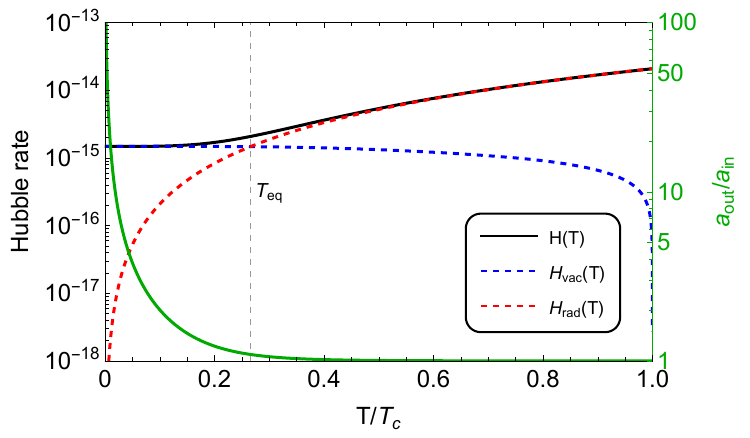}
	\caption{
	Left axis: Hubble parameter as a function of temperature. The black solid curve shows the total Hubble rate $H(T)$, while the red and blue dashed curves denote the radiation and vacuum-energy contributions, $H_{\rm rad}$ and $H_{\rm vac}$, respectively. The vertical dashed line indicates the equality temperature $T_{\rm eq}$, below which vacuum energy dominates and drives inflation. Right axis: the green line shows the scale-factor ratio $a_{\rm  out}/a_{\rm  in}$ between the bubble exterior and interior, which can become large during deep vacuum domination.}	
	\label{fig:H}
\end{figure}

We define the temperature $T_{\rm eq}$ by
\be
\rho_{\rm rad}(T_{\rm eq})=\rho_{\rm vac}(T_{\rm eq}),
\ee
at which the radiation and vacuum contributions to the Hubble expansion are equal. For $T<T_{\rm eq}$, the universe enters the VD phase, as illustrated in Fig.~\ref{fig:H}. During this stage, the false-vacuum regions outside the bubbles undergo accelerated expansion, while the expansion inside the true-vacuum bubbles is governed by a different energy density and hence, in general, a different Hubble rate. As a result, the physical separation between bubbles can further increase, making it more difficult for the bubbles to overlap and collide.

For a phase transition to complete, the depletion of the false vacuum due to bubble nucleation and growth must overcome cosmic expansion, such that the physical false-vacuum volume fraction $\bar{\mathcal{V}}_f$ decreases with time. In the standard treatment~\cite{Turner:1992tz,Ellis:2018mja,Athron:2022mmm}, this condition was expressed as,
\be
\frac{1}{\bar{\mathcal{V}}_f}\frac{d\bar{\mathcal{V}}_f}{dt} = 3H(t) - \frac{dI(t)}{dt} = H(T)\Big(3 + T\frac{dI(T)}{dT}\Big) < 0. \label{eq:sucPTatVD}
\ee
Here, the first term reflects the increase of the physical false-vacuum volume due to cosmic expansion, while the second term describes its depletion through bubble nucleation and growth, with $I(t)$ being the extended volume integral defined in Eq.~\eqref{eq:Pf2}. 

This condition is motivated by writing $\bar{\mathcal{V}}_f \propto a^3 P_f$, where a universal scale factor is assumed for a homogeneous expanding universe. In such a case $\bar{\mathcal{V}}_f=P_f$ can be identified with the comoving false-vacuum volume fraction, which coincides with the physical false-vacuum volume fraction,
\be
\label{eq:vfbar}
	\bar{\mathcal{V}}_f=\frac{\mathcal{V}_{\rm FV}^{\rm phys}}{\mathcal{V}_{\rm tot}^{\rm phys}} = 
	\frac{a^3 V_{\rm FV}^{\rm com}}{a^3 V_{\rm tot}^{\rm com}} = 
	\frac{V_{\rm FV}^{\rm com}}{V_{\rm tot}^{\rm com}}.
\ee

This coincidence, however, ceases to hold once the expansion becomes inhomogeneous.
In a vacuum-dominated phase transition, the true-vacuum bubble interiors and false-vacuum exterior generally experience different expansion histories. In this case, one should introduce two scale factors, $a_{\rm out}(t)$ and $a_{\rm in}(t)$, describing the expansion of the false-vacuum exterior and true-vacuum interiors, respectively (see Appendix~\ref{app:Der_ainaoutratio} for their explicit expressions). At sufficiently low temperatures, $T<T_{\rm eq}$, their ratio can become large,
\be
\frac{a_{\rm out}(T)}{a_{\rm in}(T)}\gg1,
\ee
as shown in Fig.~\ref{fig:H}. Consequently, the comoving false-vacuum fraction and the physical false-vacuum fraction are no longer equivalent.

\begin{figure}[t]
	\centering
	\begin{tikzpicture}[
		scale=0.80,
		every node/.style={font=\small},
		>=Latex
		]
		
		\definecolor{fvbg}{RGB}{254, 244, 232}
		\definecolor{fvbdr}{RGB}{205, 110, 50}
		\definecolor{tvbg}{RGB}{222, 238, 252}
		\definecolor{tvbdr}{RGB}{45, 110, 175}
		
		\pgfdeclareradialshading{bubblewall}{\pgfqpoint{0bp}{0bp}}{
			color(0bp)=(tvbg);
			color(17bp)=(tvbg);
			color(22bp)=(tvbdr!85!white);
			color(24.5bp)=(fvbdr!45!fvbg);
			color(25bp)=(fvbg)
		}
		
		\begin{scope}[shift={(4.90, 7.10)}]
			\node[font=\bfseries\normalsize] at (1.10, 2.55) {(a) Initial state ($t = t_0,\; a_{\rm out} = a_{\rm in} = 1$)};
			
			\filldraw[fill=fvbg, draw=fvbdr, line width=0.65pt, rounded corners=1.5pt] (0,0) rectangle (2.20, 2.20);
			
			\foreach \cx/\cy in {0.68/0.68, 1.52/1.52} {
				\shade[shading=bubblewall] (\cx, \cy) circle (0.18);
				\fill[tvbdr!95!black] (\cx, \cy) circle (1.1pt);
			}
		\end{scope}
		
		\draw[-, line width=0.9pt, draw=black!75] (6.00, 6.90) -- (6.00, 5.85)
		node[midway, right=4pt, font=\footnotesize\bfseries] {Time evolution ($t > t_0$)};
		\draw[-, line width=0.9pt, draw=black!75] (1.10, 5.85) -- (11.45, 5.85);
		\draw[->, line width=0.9pt, draw=black!75] (1.10, 5.85) -- (1.10, 4.90);
		\draw[->, line width=0.9pt, draw=black!75] (6.00, 5.85) -- (6.00, 5.10);
		\draw[->, line width=0.9pt, draw=black!75] (11.45, 5.85) -- (11.45, 5.10);
		
		\node[font=\bfseries\small, align=center] at (1.10, 4.45) {(b) Comoving frame};
		\node[font=\bfseries\small, align=center] at (6.00, 4.55) {(c) Physical frame\\[-1pt]\footnotesize($H_{\rm out} \simeq H_{\rm in} \simeq H_{\rm rad}$)};
		\node[font=\bfseries\small, align=center] at (11.45, 4.55) {(d) Physical frame\\[-1pt]\footnotesize($H_{\rm out} > H_{\rm in} \simeq H_{\rm rad}$)};
		
		\begin{scope}[shift={(0, 1.80)}]
			\filldraw[fill=fvbg, draw=fvbdr, line width=0.65pt, rounded corners=1.5pt] (0,0) rectangle (2.20, 2.20);
			
			\foreach \cx/\cy in {0.68/0.68, 1.52/1.52} {
				\shade[shading=bubblewall] (\cx, \cy) circle (0.38);
				\fill[tvbdr!95!black] (\cx, \cy) circle (1.2pt);
			}
			
			\node[text=tvbdr!95!black, font=\scriptsize\bfseries] (vtvcom) at (0.55, 1.75) {$V_{\rm TV}^{\rm com}$};
			\draw[-, tvbdr!85!black, line width=0.45pt] (vtvcom.south) -- (0.62, 0.96);
			\node[text=fvbdr!95!black, font=\scriptsize\bfseries] at (1.62, 0.38) {$V_{\rm FV}^{\rm com}$};
		\end{scope}
		
		\begin{scope}[shift={(4.35, 0.70)}]
			\filldraw[fill=fvbg, draw=fvbdr, line width=0.65pt, rounded corners=1.5pt] (0,0) rectangle (3.30, 3.30);
			
			\foreach \cx/\cy in {1.02/1.02, 2.28/2.28} {
				\shade[shading=bubblewall] (\cx, \cy) circle (0.57);
				\fill[tvbdr!95!black] (\cx, \cy) circle (1.3pt);
			}
			
			\node[text=tvbdr!95!black, font=\footnotesize\bfseries] (vtvp1) at (0.82, 2.65) {$\mathcal{V}_{\rm TV}^{\rm phys}$};
			\draw[-, tvbdr!85!black, line width=0.45pt] (vtvp1.south) -- (0.95, 1.48);
			\node[text=fvbdr!95!black, font=\footnotesize\bfseries] at (2.45, 0.55) {$\mathcal{V}_{\rm FV}^{\rm phys}$};
		\end{scope}
		
		\begin{scope}[shift={(9.20, -0.50)}]
			\filldraw[fill=fvbg, draw=fvbdr, line width=0.65pt, rounded corners=1.5pt] (0,0) rectangle (4.50, 4.50);
			
			\foreach \cx/\cy in {1.25/1.25, 3.25/3.25} {
				\shade[shading=bubblewall] (\cx, \cy) circle (0.57);
				\fill[tvbdr!95!black] (\cx, \cy) circle (1.3pt);
			}
			
			\node[text=tvbdr!95!black, font=\footnotesize\bfseries] (vtvp2) at (1.20, 3.35) {$\mathcal{V}_{\rm TV}^{\rm phys} \propto a_{\rm in}^3$};
			\draw[-, tvbdr!85!black, line width=0.5pt] (vtvp2.south) -- (1.22, 1.72);
			\node[text=fvbdr!95!black, font=\footnotesize\bfseries] at (3.10, 0.70) {$\mathcal{V}_{\rm FV}^{\rm phys} \propto a_{\rm out}^3$};
		\end{scope}
		
	\end{tikzpicture}
	\caption{Illustration of bubble evolution from the initial state at $t = t_0$ with $a_{\rm out} = a_{\rm in} = 1$ in \textbf{(a)} to a later time $t > t_0$ in \textbf{(b)-(d)}. \textbf{(b)} Comoving frame, the box is fixed and the bubble centers remain stationary, and \textbf{(c)} physical frame with $H_{\rm out} \simeq H_{\rm in} \simeq H_{\rm rad}$, and \textbf{(d)} physical frame with $H_{\rm out} > H_{\rm in} \simeq H_{\rm rad}$. The true-vacuum interiors (blue) and false-vacuum exteriors (orange) expand according to their respective scale factors, $a_{\rm in}^3$ and $a_{\rm out}^3$.}
	\label{fig:a_factorcalc}
\end{figure}
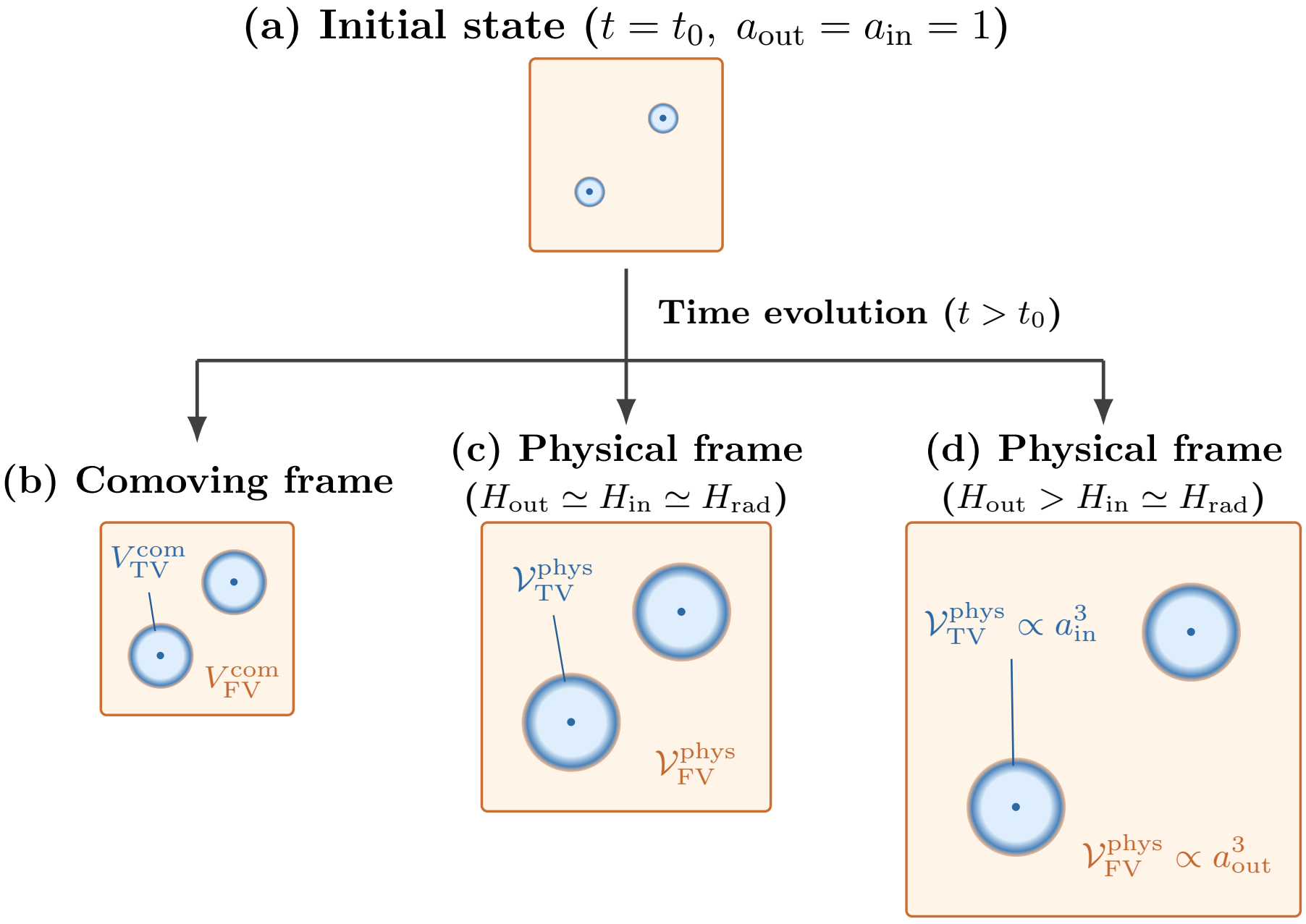

\subsection{Physical False-Vacuum Fraction and Completion}

To capture this effect, we compute the physical false-vacuum volume fraction $\mathcal{V}_f$ without assuming homogeneous expansion.\footnote{We distinguish $\bar{\mathcal{V}}_f$, defined under the assumption of a universal scale factor, from $\mathcal{V}_f$, which is applicable when this assumption breaks down.} 
For a fixed comoving volume $V^{\rm com}$, divided into true- and false-vacuum regions corresponding to bubble interiors and exteriors, respectively (as shown in Fig.~\ref{fig:a_factorcalc}), we have
\be
V^{\rm com}_{\rm TV} + V^{\rm com}_{\rm FV} = V^{\rm com}_{\rm tot},
\ee 
with the corresponding physical volumes given by
\be
\mathcal{V}^{\rm phys}_{\rm TV} = a_{\rm in}^3 V^{\rm com}_{\rm TV}, \qquad \mathcal{V}^{\rm phys}_{\rm FV} = a_{\rm out}^3 V^{\rm com}_{\rm FV}.
\ee
The physical false-vacuum volume fraction is therefore
\be
\mathcal{V}_f = \frac{a_{\rm out}^3 V^{\rm com}_{\rm FV}}{a_{\rm out}^3 V^{\rm com}_{\rm FV} + a_{\rm in}^3 V^{\rm com}_{\rm TV}}.
\ee
Using Eq.~\eqref{eq:vfbar}, this can be written as

\begin{equation}
	\mathcal{V}_f(T) = 
	\frac{\bar{\mathcal{V}}_f(T)}
	{\bar{\mathcal{V}}_f(T) + \big[1 - \bar{\mathcal{V}}_f(T)\big] \left( \dfrac{a_{\rm out}(T)}{a_{\rm in}(T)} \right)^{-3}} .
	\label{eq:VF_correct}
\end{equation}
This equation provides a two-scale-factor generalization of the false-vacuum volume fraction.

\begin{figure}[t]
\centering 
\includegraphics[width=0.65\textwidth]{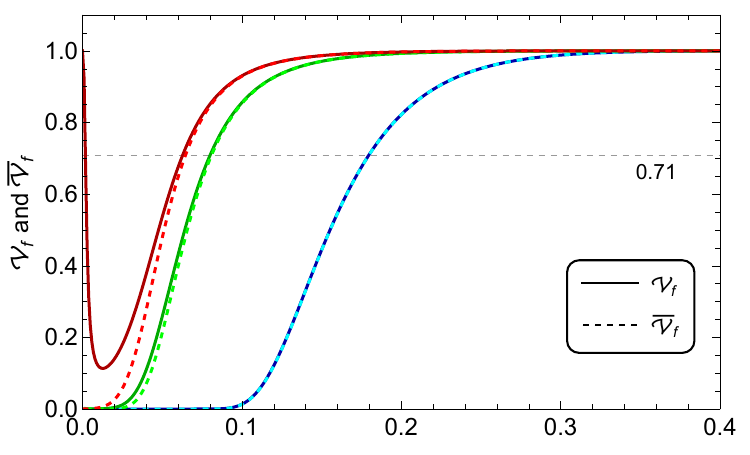}
\caption{Evolution of the physical false-vacuum fraction with temperature.
Solid and dashed curves show the physical false-vacuum fraction $\mathcal{V}_f$ (Eq.~\eqref{eq:VF_correct}) and the comoving fraction $\bar{\mathcal{V}}_f$, respectively. Blue curves represent phase transitions completing predominantly during the RD era, for which $\mathcal{V}_f$ and $\bar{\mathcal{V}}_f$ nearly coincide. Green curves correspond to phase transitions entering the VD era but still completing successfully. Red curves show transitions that fail to complete after prolonged evolution in the VD era, with the physical false-vacuum fraction \(\mathcal{V}_f\) reaching a minimum and subsequently increasing, while $\bar{\mathcal{V}}_f$ continues to decrease.}
\label{fig:PT_complete}
\end{figure}

During radiation domination, the difference between the expansion histories of the two phases is negligible, so that $a_{\rm in}\simeq a_{\rm out}$. Equation~\eqref{eq:VF_correct} then reduces to
\be
\mathcal V_f\simeq\bar{\mathcal V}_f=e^{-I}.
\ee
This behavior is illustrated by the blue curves in Fig.~\ref{fig:PT_complete}, where the physical false-vacuum fraction $\mathcal V_f$ (solid) decreases monotonically together with the comoving fraction $\bar{\mathcal V}_f$ (dashed), leading to successful completion.

The situation changes qualitatively after the onset of vacuum domination. Although the comoving false-vacuum fraction $\bar{\mathcal V}_f$ continues to decrease monotonically as bubbles nucleate and expand, the ratio $a_{\rm out}/a_{\rm in}$ can grow rapidly. Consequently, $\mathcal V_f$ may first decrease, reach a minimum, and subsequently increase again, as shown by the red curves in Fig.~\ref{fig:PT_complete}. Physically, the initial decrease reflects the conversion of false vacuum into true vacuum, while the subsequent increase occurs when the accelerated expansion of the false-vacuum exterior overwhelms the growth of the true-vacuum regions.

This distinction is particularly important for ultra-low-nucleation phase transitions. Since bubble production is localized around $T_m$ and rapidly shuts off afterwards, the early decrease of $\mathcal V_f$ is driven predominantly by the growth of the bubbles produced during this short nucleation episode, rather than by continued bubble production. This differs from phase transitions with a sustained nucleation rate, such as conventional or supercooled phase transitions, where ongoing nucleation continues to populate the false vacuum with new bubbles.

The failure of the single-scale-factor description becomes most apparent in the ultra-low-nucleation limit shown by the red curves in Fig.~\ref{fig:PT_complete}. The quantity $\bar{\mathcal V}_f=e^{-I}$ continues to decrease toward zero, which would suggest complete conversion if it were interpreted as the physical false-vacuum fraction. In contrast, the physical fraction $\mathcal V_f$ reaches a finite minimum and subsequently increases toward unity as $T\to0$. The latter behavior reflects the fact that the physical volume of the false-vacuum regions continues to grow faster than that of the sparse true-vacuum bubbles.

Thus, in a vacuum-dominated background, $\bar{\mathcal V}_f$ alone does not sufficiently predict the completion of the phase transition. The physically relevant quantity is instead $\mathcal V_f$, which accounts for the different expansion histories of the two phases. This observation also motivates caution in applying the conventional percolation criterion in a vacuum-dominated background, which will be discussed in Sec.~\ref{sec:Percol_in_lownuclPT}.

Strictly speaking, complete conversion requires $\mathcal V_f=0$. As in the conventional treatment, we adopt an operational criterion and regard the phase transition as completed if the minimum value of $\mathcal{V}_f$ falls below a small threshold $\epsilon$ ($\epsilon=0.01$ as above). 
This criterion requires the true-vacuum regions to occupy a sufficiently large physical volume before the accelerated expansion of the false vacuum becomes dominant. If the minimum remains above this threshold, the phase transition is regarded as incomplete.

The numerical value of $\epsilon$, however, is inherently somewhat arbitrary. This ambiguity is particularly relevant in ultra-low-nucleation phase transitions, where $\mathcal V_f$ can increase substantially after reaching its minimum. In such cases, a sufficiently small physical false-vacuum fraction and the geometrical formation of a percolating bubble cluster are no longer equivalent. A more conservative threshold may therefore be appropriate if one requires the phase transition to remain completed rather than merely pass through a transiently small false-vacuum fraction.

\subsection{Mean Bubble Separation and Super-Hubble Nucleation}
\label{sec:Gamma_Rbar}

The physical false-vacuum fraction characterizes the global progress of the phase transition, but it does not directly determine the temperature at which sparse bubbles collide, which is particularly important for collision-driven phenomena. The occurrence of bubble collisions depends on the competition between bubble growth and the typical separation between neighboring bubbles. We therefore introduce the mean bubble separation $\bar R_{\rm sep}$ as a characteristic length scale for describing the spatial distribution of nucleated bubbles.

Since bubble nucleation occurs only within the false-vacuum regions, the physical bubble number density in the two-scale-factor description is
\be
n_b^{\rm phys}(t) = \frac{1}{V_{\rm tot}^{\rm phys}(t)}
\int_{t_c}^{t} dt'\,
\Gamma(t')\,\mathcal V_f(t')\,V_{\rm tot}^{\rm phys}(t')
\ee
Here $\Gamma(t')\mathcal V_f(t')$ is the nucleation rate per unit physical volume, weighted by the fraction of the physical false-vacuum volume available for nucleation. The volume ratio $V_{\rm tot}^{\rm phys}(t')/V_{\rm tot}^{\rm phys}(t)$ accounts for the dilution of the physical bubble number density due to the subsequent expansion of the total physical volume, given by 
\beq
V_{\rm tot}^{\rm phys}(t) = a_{\rm out}^3(t)V_{\rm FV}^{\rm com}(t) + a_{\rm in}^3(t)V_{\rm TV}^{\rm com}(t).
\eeq

The corresponding mean physical bubble separation is estimated as
\be
\bar R_{\rm sep}(t)\simeq \left[n_b^{\rm phys}(t)\right]^{-1/3}
\ee

In rapid phase transitions, the nucleation rate typically grows exponentially over a short interval, producing many bubbles within each Hubble volume. The corresponding separation is therefore much smaller than the Hubble radius, $\bar R_{\rm sep}H\ll1$. In contrast, for ultra-low-nucleation phase transitions, the total number of bubbles can remain small, allowing $\bar R_{\rm sep}H\gtrsim1$.  
The bubble population is then initially separated by distances larger than the instantaneous Hubble radius.

\begin{figure}[t]
\centering 
\vspace{-4mm}
\includegraphics[width=0.7\textwidth]{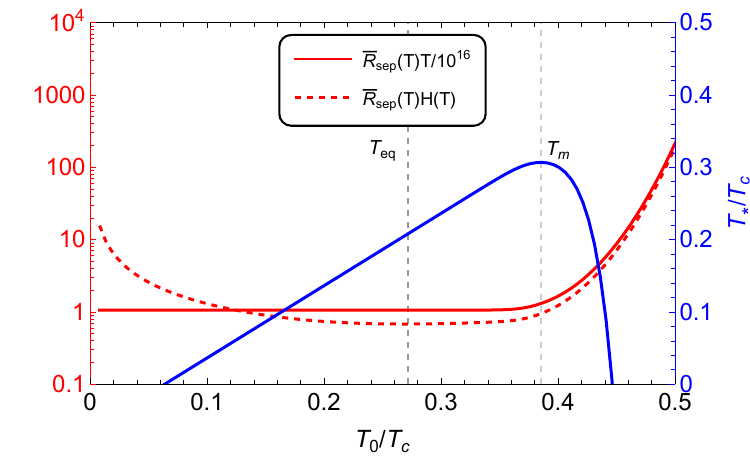}
\caption{Mean bubble separation and mean first-collision temperature. \textit{Left axis:} the solid red curve shows the comoving mean bubble separation, $\bar{R}_{\rm sep}(T)/a(T) \propto \bar{R}_{\rm sep}(T) T$, while the dashed red curve shows the mean physical separation normalized by the Hubble radius, $\bar{R}_{\rm sep}(T) H(T)$, indicating whether the typical bubble separation is sub-Hubble or super-Hubble. \textit{Right axis:} the blue curve shows $T_*/T_c$, where $T_*$ is the temperature at which bubbles nucleated at $T_0$ first collide. The vertical dashed lines mark $T_{\rm eq}$ and $T_m$.}
\label{fig:actionandHR}
\end{figure}

An illustrative example is shown in Fig.~\ref{fig:actionandHR}. At temperatures above $T_m$, where the nucleation rate remains strongly suppressed, $\bar R_{\rm sep}H$ exceeds unity over an extended temperature range, indicating super-Hubble bubble separation. At later times with $T<T_m$, $\bar R_{\rm sep}H$ decreases and can become smaller than unity. 
Just as for the initial decrease of $\mathcal{V}_f$, this decrease does not result from a substantial increase in the number of bubbles due to continued bubble nucleation, but is instead primarily driven by the decline of $H$. This is because the comoving separation, $\bar{R}_{\rm sep}(T)/a(T) \sim \bar{R}_{\rm sep}(T) T$, remains approximately constant, indicating that nucleation has effectively ceased. 
Once the universe becomes deeply vacuum dominated, $H$ approaches a nearly constant value $H(T)\simeq H_{\rm vac}$, while the physical bubble separation continues to grow with the accelerated expansion of the exterior. Consequently, $\bar R_{\rm sep}H$ can increase again at sufficiently low temperatures.

It is important to emphasize that the condition $\bar R_{\rm sep}H<1$ does not signal the occurrence of bubble collision. It only indicates that the typical bubble separation has become smaller than the instantaneous Hubble radius. Thus, $\bar R_{\rm sep}H$ should be regarded as a geometric diagnostic rather than a criterion for bubble collision. Even bubbles that are initially separated by super-Hubble distances may eventually collide if their walls can cover the required comoving distance, while a sub-Hubble separation does not by itself guarantee collision or completion.

\subsection{Bubble Growth and the First-Collision Temperature}
\label{sec:Ts}

Whether bubbles collide depends on the competition between bubble growth and the cosmic expansion. We characterize the onset of collisions by the first-collision temperature $T_*$.

To determine $T_*$, we consider two bubbles nucleated at a temperature $T_0$ and separated by a typical physical distance $\bar R_{\rm sep}(T_0)$. Neglecting their initial radii, the first collision occurs when the two bubble walls have collectively traversed the initial comoving separation,
\be
\label{eq:Tsdef}
\frac{\bar{R}_{\rm sep}(t_0)}{a_{\rm out}(t_0)}
\simeq
2\int_{t_0}^{t_*}\frac{dt}{a_{\rm out}(t)}v_w.
\ee
For a constant wall velocity $v_w$ and adiabatic cooling of the exterior background,
$a_{\rm out}T\simeq{\rm const.}$, this becomes
\be
\label{eq:Tsdef_T}
\frac{\bar{R}_{\rm sep}(T_0)T_0}{2v_w}
\simeq
\int_{T_*}^{T_0}\frac{dT}{H(T)}.
\ee
For a given thermal history $H(T)$, this equation determines the characteristic temperature $T_*$ at which bubbles nucleated around $T_0$ first collide.

Fig.~\ref{fig:actionandHR} also shows $T_*/T_c$ for bubbles nucleated at a given $T_0/T_c$, thereby encoding the mapping between formation and collision epochs. This mapping is non-monotonic. $T_*$ initially increases as $T_0$ is lowered, reaches a maximum, and then decreases for sufficiently low $T_0$. This behavior indicates that the first collisions do not necessarily originate from the earliest nucleated bubbles. Rather, bubbles nucleated too early are separated by large distances and therefore collide only at late times, while bubbles nucleated too late have insufficient time to grow before cosmic expansion suppresses their collision.

In ultra-low-nucleation phase transitions, bubble production is sharply localized around $T_m$. This motivates the approximation $T_0\simeq T_m$, allowing the characteristic separation in Eq.~\eqref{eq:Tsdef_T} to be evaluated at $T_m$ and yielding an analytic estimate of $T_*$.

We first consider the case $T_m>T_{\rm eq}$, where bubble nucleation occurs while the universe is still radiation dominated, and distinguish between collisions that occur before and after the onset of vacuum domination.

{\it (i) Collisions in the radiation-dominated era}

If collisions occur while the universe is radiation dominated, $H(T)\propto T^2$, Eq.~\eqref{eq:Tsdef_T} yields
\be
\label{eq:Ts1}
T_*
=
T_m
\left(
1+\frac{\bar R_{\rm sep}H_m}{2v_w}
\right)^{-1},
\ee
where $ \bar R_{\rm sep}H_m \equiv \bar R_{\rm sep}(T_m)H(T_m)$. 
This solution is self-consistent only if $T_*>T_{\rm eq}$. Equivalently,
\be
\label{eq:RHmbound_rad}
\bar R_{\rm sep}H_m
<
2v_w
\left(
\frac{T_m}{T_{\rm eq}}-1
\right).
\ee

{\it (ii) Collisions after the onset of vacuum domination}

For collisions occurring after the onset of vacuum domination, the comoving distance traveled by the bubble wall can be split into a radiation-dominated contribution from $T_m$ to $T_{\rm eq}$ and a vacuum-dominated contribution from $T_{\rm eq}$ to $T_*$. Using $H(T)=H_m(T/T_m)^2$ during radiation domination and $H(T)\simeq H_{\rm vac}$ during vacuum domination, one obtains
\be
\int_{T_*}^{T_m}\frac{dT}{H(T)}
=
\int_{T_{\rm eq}}^{T_m}\frac{dT}{H(T)}
+
\int_{T_*}^{T_{\rm eq}}\frac{dT}{H_{\rm vac}}
=
\left(
\frac{T_{\rm eq}}{H_{\rm eq}}
-
\frac{T_m}{H_m}
\right)
+
\frac{T_{\rm eq}-T_*}{H_{\rm vac}}.
\ee
Here, the first term is the comoving distance accumulated during the radiation-dominated era, while the second term is the contribution from the subsequent vacuum-dominated era. Substituting this result into Eq.~\eqref{eq:Tsdef_T} with $T_0\simeq T_m$ gives
\be
\frac{\bar R_{\rm sep}(T_m)T_m}{2v_w}
\simeq
\frac{T_{\rm eq}-T_*}{H_{\rm vac}}
+
\left(
\frac{T_{\rm eq}}{H_{\rm eq}}
-
\frac{T_m}{H_m}
\right),
\ee
which leads to
\be
\label{eq:Ts2}
T_*
\simeq
T_{\rm eq}
+
H_{\rm vac}
\left[
\frac{T_{\rm eq}}{H_{\rm eq}}
-
\frac{T_m}{H_m}
-
\frac{\bar R_{\rm sep}(T_m)T_m}{2v_w}
\right].
\ee
This expression shows that the collision temperature in the vacuum-dominated era is obtained by subtracting from $T_{\rm eq}$ the temperature interval corresponding to the remaining comoving distance that the bubble walls must travel after vacuum domination begins.

Requiring $T_*>0$ yields
\be
\label{eq:PT_cond}
\frac{\bar R_{\rm sep}(T_m)T_m}{2v_w}
<
\frac{T_{\rm eq}}{H_{\rm vac}}
+
\frac{T_{\rm eq}}{H_{\rm eq}}
-
\frac{T_m}{H_m}.
\ee
This condition indicates that the initial comoving separation that each bubble wall must cover must be smaller than the maximum comoving propagation distance available from $T_m$ to the asymptotic future $T\to0$.
If this condition is not satisfied, collisions never take place within the assumed cosmological history. 

In addition, there is also a possibility of nucleation occurring only after vacuum domination has already begun, that is $T_m <T_{\rm eq}$. In this case, the entire bubble-growth period is vacuum dominated, with $H(T)\simeq H_{\rm vac}$. Equation~\eqref{eq:Tsdef_T} then gives
\be
\label{eq:Ts3}
T_*
\simeq
T_m
\left(
1-\frac{\bar R_{\rm sep}(T_m)H_{\rm vac}}{2v_w}
\right),
\ee
and eventual collision requires
\be
\frac{\bar R_{\rm sep}(T_m)H_{\rm vac}}{2v_w}<1.
\ee
Thus, even when nucleation takes place after the onset of vacuum domination, bubbles can still collide provided that their walls can cover the required comoving separation.

Even when bubbles collide, however, collision does not by itself guarantee completion of the phase transition. In particular, during vacuum domination the physical false-vacuum fraction $\mathcal V_f(T)$ can continue to increase after the first collision as a consequence of the accelerated expansion of the false-vacuum exterior. A definitive assessment of completion therefore requires both the collision dynamics and the physical false-vacuum fraction criterion introduced above.

The notion of a single characteristic collision temperature $T_*$ is most useful when the nucleation is sharply localized around $T_m$, as is the case for ultra-low-nucleation phase transitions. When bubble production remains substantial over an extended period, there is no unique temperature at which bubbles are predominantly populated, and a full time-dependent treatment of bubble growth and collisions is more appropriate. The approximation $T_0\simeq T_m$ should therefore be regarded as a characteristic estimate specific to the localized nucleation regime.

\section{Numerical results for specific models} \label{sec:Num_res}


We now apply the general framework developed in the previous sections to two models exhibiting suppressed bubble nucleation. For each model, we identify the regions of parameter space in which bubble collisions occur, determine whether the transition enters vacuum domination, and assess whether it ultimately completes using the generalized criterion based on the physical false-vacuum volume fraction. 

\subsection{$\mathbb{Z}_2$ symmetric real singlet scalar model}

As a first example, we consider the $\mathbb{Z}_2$-symmetric real singlet extension of the Standard Model. The model contains an additional real scalar singlet field $S$, odd under a discrete $\mathbb{Z}_2$ symmetry. The most general renormalizable tree-level scalar potential is
\be
V_0(H,S)=-\mu_H^2H^\dagger H+\lambda_H(H^\dagger H)^2-\frac{\mu_S^2}{2}S^2+\frac{1}{4}\lambda_SS^4+\lambda_{HS}H^\dagger H S^2
\label{eq:Vtree}
\ee
where $H$ is the Higgs doublet. 

At zero temperature, we require the $\mathbb{Z}_2$ symmetry to remain unbroken while electroweak symmetry is spontaneously broken, such that only the Higgs field $H$ acquires a vacuum expectation value (vev).
Fixing the Higgs mass $m_h = 125$ GeV and the vev $v = 246$ GeV determines $\lambda_H$ and $\mu_H^2$ through the minimization and mass conditions. The remaining independent parameters are $\lambda_S$, $\lambda_{HS}$, and the singlet mass $m_S$, $m_S^2=-\mu_S^2+\lambda_{HS}v^2$, which is taken as an input parameter in place of $\mu_S^2$.

To study the phase transition dynamics, we construct the one-loop effective potential at finite temperature $V_{\rm eff} (h,s,T)$ in terms of the scalar background fields $h$ and $s$. It can be written schematically as
\be
V_{\rm eff}(h,s,T)=V_0(h,s)+V_{\rm CW}(h,s)+V_{\rm CT}(h,s)+V_{1T}(h,s,T)+V_{\rm daisy}(h,s,T)
\ee
where the tree-level potential is
\be
\label{eq:V0}
V_{0}(h,s) = -\frac{\mu_{H}^2}{2} h^2 + \frac{1}{4}\lambda_{H} h^4 - \frac{\mu_{S}^2}{2} s^2 + \frac{\lambda_{S}}{4} s^4 + \frac{1}{2}\lambda_{HS}  h^2s^2
\ee

The one-loop correction at zero temperature is given by the Coleman-Weinberg potential~\cite{Weinberg:1973am}. In the $\overline{\rm MS}$ scheme, it takes the form
\be
V_{\rm CW}(h,s)=\frac{1}{64\pi^2}\sum_i(-1)^{2s_i}n_i m_i^4(h,s)\left[\ln \frac{m_i^2(h,s)}{Q^2}-C_i\right]
\ee
where the sum runs over particle species with spin $s_i$, multiplicity $n_i$, and field-dependent squared masses $m_i^2(h,s)$. We choose the renormalization scale $Q=v$. 
In the $\overline{\rm MS}$ scheme, $C_i=5/6$ for gauge bosons and $C_i=3/2$ for fermions and scalar bosons.
The counterterm potential $V_{\rm CT}$ is included to preserve the tree-level vacuum conditions.
Following Ref.~\cite{Curtin:2014jma}, we neglect Goldstone contributions, which are numerically subdominant for the present analysis and would require additional infrared treatment because of their vanishing masses at zero temperature~\cite{Martin:2014bca}\footnote{Since our purpose is to classify the qualitative nucleation dynamics, this approximation is sufficient for the present scan.}.

The one-loop finite-temperature correction is
\be
V_{1T}(h,s,T)=\frac{T^4}{2\pi^2}\sum_i n_i J_{B,F}\left(\frac{m_i^2(h,s)}{T^2}\right)
\ee
with
\be
J_{B,F}(y)=\pm\int_{0}^{\infty}dx \ x^2\ln\Big(1\mp\exp\big(-\sqrt{x^2+y}\big)\Big)
\ee
where the upper (lower) sign corresponds to bosons (fermions). Daisy resummation is implemented using the Arnold-Espinosa prescription~\cite{Arnold:1992rz},
\be
V_{\rm daisy}(h,s,T)=-\frac{T}{12\pi}\sum_i n_i\Big(\big(M_i^2(h,s,T)\big)^{\frac{3}{2}}-\big(m_i^2(h,s)\big)^{\frac{3}{2}}\Big)
\ee
where the Debye masses are obtained from
\be
M_{i}^2(h,s,T)=\text{eigenvalues}(\widehat{M}^2_{i}(h,s)+\Pi_{i}(T))
\ee
Here $\widehat{M}^2_{i}$ denotes the field-dependent squared-mass matrix, and $\Pi_{i}(T)$ the corresponding thermal corrections. The explicit expressions can be found in Ref.~\cite{Chen:2025ksr}.

\begin{figure}[t]
\centering
\hspace{-5mm}
\includegraphics[width=0.5\textheight]{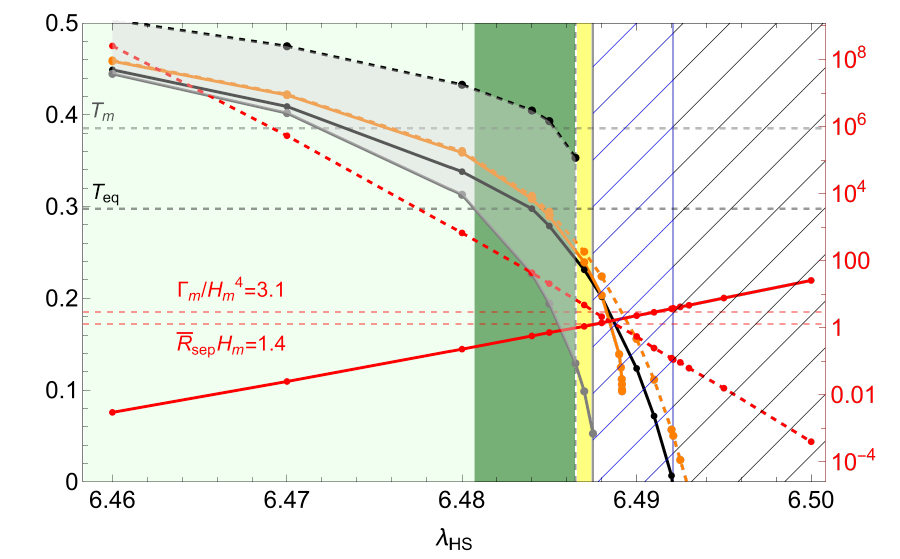}
\caption{
{\it Left axis:} the characteristic temperatures $T_n/T_c$ (black dashed), $T_*/T_c$ (black solid), and $T_f/T_c$ (gray), together with $T_p/T_c$ obtained using the $\bar{\mathcal{V}}_f$ (orange dashed) and $\mathcal{V}_f$ (orange solid). The horizontal dashed lines indicate $T_m$ and $T_{\rm eq}$, while the vertical dashed line marks the boundary beyond which $T_n$ is ill-defined.  
As $\lambda_{HS}$ increases, the shaded regions indicate the transition regimes classified in Table~\ref{tab:classification}: supercooled PTs (light green), ultra-supercooled PTs (dark green), and ultra-low nucleation phase transitions (yellow) with no well-defined $T_n$.
Blue and gray hatching indicate the phase transitions with bubble collisions but no completion, and phase transitions without bubble collisions, respectively.
{\it Right axis (log scale):} the nucleation efficiency $(\Gamma/H^4)_m$ (red dashed) and the mean bubble separation in Hubble units, $\bar R_{\rm sep}H_m$ (red solid), both evaluated at $T_m$.
}
\label{fig:Ts_num_singlet_1step}
\end{figure}	

It has been shown in~\cite{Chen:2025ksr} that phase transitions with suppressed nucleation can arise over a broad region of parameter space. For smaller $m_S$, they are typically associated with a two-step transition at moderate portal coupling, $\lambda_{HS}\lesssim 3$, whereas for larger $m_S$ they are realized through a one-step phase transition at stronger portal coupling.

Here we provide a one-step example, shown in Fig.~\ref{fig:Ts_num_singlet_1step}. We fix $m_S=700$~GeV and $\lambda_S=1$ and vary $\lambda_{HS}$.  
For each value of $\lambda_{HS}$, we determine the nucleation temperature $T_n$ (black dashed), the first-collision temperature $T_*$ (black solid), and the completion temperature $T_f$ (gray), which together delineate the phase transition history whenever they are all well-defined. 
As $\lambda_{HS}$ increases, the phase transition becomes increasingly supercooled. Eventually, the nucleation rate becomes too small for the conventional nucleation criterion to be satisfied, and beyond the critical coupling $\lambda_{HS}^{\rm UB}$ (vertical dashed line), $T_n$ ceases to be well defined. Importantly, the loss of a well-defined $T_n$ does not immediately imply the absence of bubble collisions or completion. In the blue-slashed region, bubbles still collide at a finite temperature $T_*$, although the phase transition fails to complete according to the physical false-vacuum volume criterion. A narrower yellow region supports both bubble collisions and successful completion despite the absence of a well-defined $T_n$. For still larger $\lambda_{HS}$ (gray-slashed region), nucleation is so strongly suppressed that neither $T_*$ nor $T_f$ exists.

The role of vacuum domination can be identified by comparing these characteristic temperatures with $T_{\rm eq}$. Phase transitions extending below $T_{\rm eq}$ enter a vacuum-dominated era, whereas those that complete at $T_f>T_{\rm eq}$ remain radiation dominated throughout their evolution. 
Across the scanned range, $T_{\rm eq}$ varies only mildly with $\lambda_{HS}$, whereas $T_n$, $T_*$, and $T_f$ decrease rapidly. 
This difference arises because $T_{\rm eq}\propto(\Delta V)^{1/4}$, with $\Delta V$ varying approximately linearly with $\lambda_{HS}$, while the other temperatures are governed by the nucleation dynamics. Specifically, increasing $\lambda_{HS}$ raises the bounce action $S_E$ and thereby exponentially suppresses the nucleation rate, $\Gamma\propto e^{-S_E}$. Consequently, a modest increase in $\lambda_{HS}$ can lead to substantially stronger supercooling and eventually vacuum domination.

The benchmark therefore exhibits a continuous sequence of dynamical regimes. At smaller $\lambda_{HS}$, the transition is rapid or moderately supercooled (light green), remains radiation dominated, and completes efficiently. At larger coupling, the transition becomes strongly supercooled and enters vacuum domination while $T_n$ is still well defined (dark green). Upon further increasing $\lambda_{HS}$, the nucleation becomes so inefficient that the conventional $T_n$ no longer exists, giving rise to the ultra-low-nucleation regime (yellow). For sufficiently strong supercooling, one may even find $T_n<T_m$. This should not be interpreted as an enhancement of nucleation efficiency below $T_m$. Rather, the cumulative number of nucleated bubbles remains below unity at $T_m$, while the continued accumulation of bubbles at lower temperatures eventually allows the condition $N(T_n)\simeq1$ to be reached. Since $\Gamma/H^4$ decreases for $T<T_m$, such points occur only near the boundary where the unit-nucleation criterion ceases to be satisfied altogether.

We also examine $\Gamma/H^4$ and $\bar{R}_{\rm sep}H$ evaluated at $T_m$. In the conventional picture, efficient nucleation corresponds roughly to $\Gamma/H^4\gtrsim1$ and $\bar R_{\rm sep}H\lesssim1$. We find, however, that bubble collisions can still occur when $(\bar R_{\rm sep}H)_m$ reaches values as large as $\sim8$ even though $(\Gamma/H^4)_m<1$. Successful completion is considerably more restrictive. Throughout the region where ultra-low-nucleation transitions complete, $(\bar R_{\rm sep}H)_m$ remains close to unity, with a maximum of about $1.4$. Thus, although the conventional nucleation criterion can fail, the successful phase transitions in this model do not allow bubbles to be separated by distances far beyond the Hubble scale.

\begin{figure}[t]
	\centering
	\hspace{-5mm}
	\includegraphics[width=0.45\textheight]{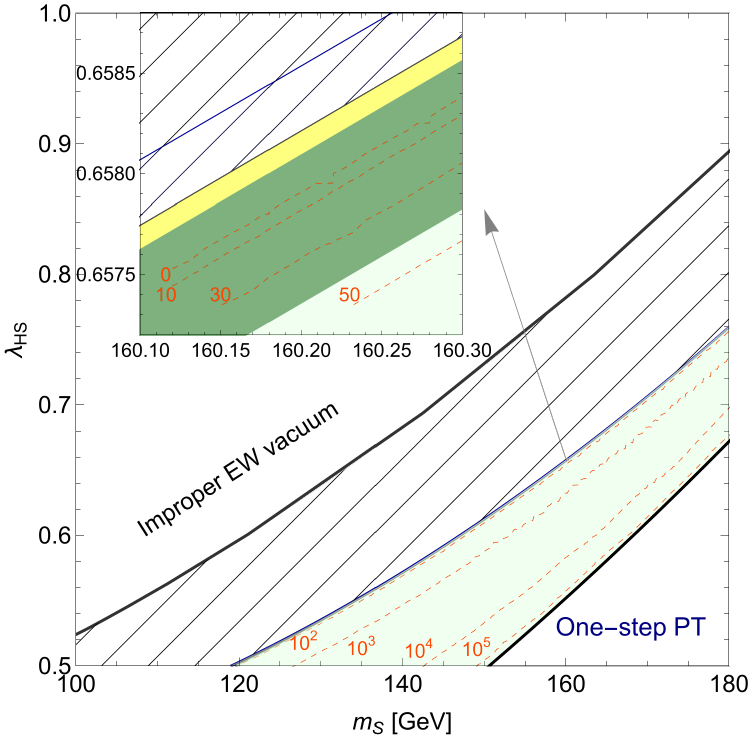}
	\caption{Two-step phase transition in the model within mean-field approximation. The color coding and shaded regions follow the conventions of Fig.~\ref{fig:Ts_num_singlet_1step}. Red dashed contours indicate $\beta/H_n$. The inset shows a zoomed-in view of the narrow ultra-low-nucleation region.
}
	\label{fig:paraspace_singlet}
\end{figure}	

We next extend the analysis to the full parameter space. The results are shown in Fig.~\ref{fig:paraspace_singlet}, with the different regimes classified according to Table~\ref{tab:classification}. 
Increasing $\lambda_{HS}$ or decreasing $m_S$ progressively enhances supercooling, driving the phase transition from rapid or ordinary supercooled phase transitions (light green), through vacuum-dominated ultra-supercooled phase transitions (dark green), and eventually into the ultra-low-nucleation regime (yellow).  
However, the low-nucleation phase transitions are not realized in the scanned parameter space. 
Both exotic regimes, namely, ultra-supercooled and ultra-low-nucleation phase transitions, are highly localized. In particular, the ultra-low-nucleation region forms an extremely narrow strip, with a width of only $\Delta\lambda_{HS}\sim\mathcal{O}(10^{-4})$ around $\lambda_{HS}\sim\mathcal{O}(10^{-1})$.  This narrow parameter region is consistent with the benchmark behavior discussed above. Even near its upper boundary, where the initial bubble separation is largest, $(\bar R_{\rm sep}H)_m$ remains only of order unity. Thus, successful completion in this model requires only a modest departure from the  conventional bubble-nucleation picture.

Figure~\ref{fig:paraspace_singlet} also shows contours of $\beta/H_n$ (red dashed lines), which characterizes the inverse timescale of the phase transition in the conventional exponential nucleation approximation. This quantity decreases rapidly with increasing $\lambda_{HS}$, with the onset of vacuum domination roughly coinciding with $\beta/H_n\lesssim 40$. The model therefore allows for slow phase transitions with $\beta/H_n\sim\mathcal{O}(10)$, a regime that has been extensively studied as a potential source of primordial black holes (PBHs) through delayed bubble nucleation~\cite{Hashino:2021qoq,Kawana:2022olo,Ai:2024cka,Lewicki:2024ghw,Hashino:2025fse,Liu:2021svg,Gouttenoire:2023naa,Kanemura:2024pae,Flores:2024lng,Lewicki:2024sfw}. 

However, a recent analysis~\cite{Franciolini:2025ztf} has shown that the density contrast obtained by treating delayed patches as independent FLRW universes is evaluated in the spatially flat gauge, whereas the PBH collapse threshold is defined in the comoving gauge. Accounting for this gauge mismatch significantly suppresses both PBH formation and the associated scalar-induced gravitational wave (SIGW) signal~\cite{Franciolini:2025ztf,Wang:2026zvz}.
PBH production may nevertheless be revived if post-transition reheating is sufficiently slow to induce a transient matter-dominated era, during which small-scale density perturbations can grow and collapse into PBHs~\cite{Ai:2026zrs}, although the realization of such an early matter-dominated (EMD) era remains to be established.

Deeper into the ultra-supercooled and ultra-low-nucleation regimes, however, $\beta/H_n$ approaches zero and can even become negative, signaling the breakdown of the conventional exponential nucleation approximation. Table~\ref{tab:BMPs_Z2} lists one benchmark point for each case. There, the nucleation rate is instead described by a Gaussian profile characterized by $\beta'_m$, as introduced in Sec.~\ref{sec:low_and_ultra-low_nucl}~\cite{Megevand:2016lpr}. For both benchmark points, the characteristic width of the nucleation profile is well captured by $\beta'/H_m\simeq20$, justifying the simultaneous nucleation approximation adopted in this work.

\begin{table}[t]
	\centering
	\caption{Benchmark points (BMPs) beyond the conventional exponential nucleation approximation for the ultra-supercooled regime (BMP~A) with $\beta/H_n = -11$ and $\beta/H_* = -126.2$, and from ultra-low-nucleation regime (BMP~B) where $T_n$ (and hence $\beta/H_n$) does not exist and $\beta/H_* = -136.8$. The columns list the characteristic dimensionless temperatures $\tilde{T} \equiv T/T_c$,  together with three dimensionless parameters $\beta/H_*$, $\beta'/H_m$, and $\beta/H_n$, that characterize the time dependence of the nucleation rate.
	}
	\label{tab:BMPs_Z2}
	
	\renewcommand{\arraystretch}{1.2}
	\setlength{\tabcolsep}{10.pt}
	
	\begin{tabularx}{\textwidth}{c c c c c c c c c c}
		\toprule
		\makecell{BMP} &
		\makecell{$\tilde{T}_*$} &
		\makecell{$\tilde{T}_n$} &
		\makecell{$\tilde{T}_m$} &
		\makecell{$\tilde{T}_{\rm eq}$} &
		\makecell{$\tilde{T}_p^{\rm new}$} &
		\makecell{$\tilde{T}_f$} &
		\makecell{$\beta/H_*$} &
		\makecell{$\beta'/H_m$} &
		\makecell{$\beta/H_n$} \\
		\midrule
		A & 0.26 & 0.38 & 0.39 & 0.27 & 0.27 & 0.16 & -126.2 & 19.9 & -11\\ 
		B & 0.23 & -- & 0.39 & 0.27 & 0.24 & 0.09 & -136.8 & 19.8 & --\\ 
		\bottomrule
	\end{tabularx}
\end{table}

Overall, the singlet model provides a concrete example in which the breakdown of the conventional nucleation criterion does not automatically preclude bubble collisions or completion, although the parameter region allowing this is extremely limited. Even when the mean bubble separation becomes super-Hubble, successful completion is found only for configurations with $(\bar R_{\rm sep}H)_m=\mathcal{O}(1)$. Thus, in this model, the onset of vacuum domination and the suppression of nucleation tend to coincide with the loss of completion, leaving only a narrow window for ultra-low-nucleation transitions. The resulting impact of super-Hubble bubble separation on the viable parameter space is therefore modest, suggesting that this behavior may be model dependent and motivating the study of an alternative scenario in the next section.

\subsection{A Toy Model with a Persistent Barrier}
\label{sec:toy_model}

To explore scenarios in which super-Hubble effects become more pronounced, we consider a simple toy model that admits phase transitions with low and ultra-low nucleation rates. 
The finite-temperature effective potential for a single scalar condensate $\phi$ is given by~\cite{Dine:1992vs,Megevand:2016lpr,Wang:2020jrd,Athron:2022mmm}
\be
V_{\rm eff}(\phi,T)= D(T^2-T_0^2)\phi^2-(ET+A)\phi^3+\frac{\lambda}{4}\phi^4
\label{eq:toyVeff}
\ee
where $\lambda>0$ ensures the stability of the potential, and $D, E> 0$ generate a thermal barrier, enabling a first-order phase transition. 
When $A=0$, Eq.~\eqref{eq:toyVeff} reduces to the familiar $\phi^4$ theory with tree-level potential $V_0=-\frac{\mu^2}{2}\phi^2+\frac{\lambda}{4}\phi^4$. 
In this case, the barrier is purely thermal and disappears at low temperature. 
By contrast, including the cubic term $-A\phi^3$ with $A>0$, together with $T_0^2<0$, ensures that the barrier persists even as $T \to 0$. This persistent barrier enables strong supercooling and can parametrically suppress the bubble nucleation.

At temperature $T$, the potential admits a nontrivial minimum at
\be
\phi(T)=\frac{3(ET+A)+\sqrt{9(ET+A)^2-8\lambda D(T^2-T_0^2)}}{2\lambda} \,,
\ee
which becomes degenerate with the origin $\phi=0$ at the critical temperature
\be
T_c=\frac{AE+\sqrt{(\lambda D)(A^2+(\lambda D-E^2)T_0^2)}}{\lambda D-E^2} ,
\ee
provided that $\lambda D>E^2$.

The strength of the phase transition at $T_c$ is then
\be
\xi_c \equiv \frac{\phi (T_c) }{T_c}=\frac{2(E+A/T_c)}{\lambda} \,.
\ee
Hence, a small coupling $\lambda$, together with a nonzero $A$, naturally yields $\xi_c \gg 1$, corresponding to a strongly first-order phase transition.

It is useful to trade $T_0^2$ for the zero-temperature vev $v$.
The stationarity condition at $T=0$ gives
\[
T_0^2=\frac{\lambda-3A/v}{2D}v^2 .
\]
Thus the condition $T_0^2<0$ requires $A/v > \lambda/3$. 

The free energy of the broken vacuum relative to the preserved one at zero temperature is
\[
\Delta V_0
\equiv V_{\rm eff}(0,0)-V_{\rm eff}(v,0)
=\frac14\left(\lambda-2\frac{A}{v}\right)v^4 .
\]
Requiring the broken minimum to be the global minimum gives
\[
\frac{A}{v}<\frac{\lambda}{2}.
\]
Combining these constraints, the parameter region of interest is
\be
\label{eq:Avbound}
\frac{\lambda}{3} < \frac{A}{v} < \frac{\lambda}{2} .
\ee

To systematically investigate the phase transition dynamics, we take $\{D,E,\lambda,A/v\}$ as the independent dimensionless input parameters. These parameters can completely determine the structure of the effective potential and hence are sufficient for studying the phase transition, whereas the vev $v$ merely sets the overall energy scale of the theory. 
Consequently, varying $v$ while keeping $\{D,E,\lambda,A/v\}$ fixed simply rescales all dimensionful quantities, including $A$, without affecting the phase transition dynamics. 
For definiteness, we therefore fix
\[
v=10^3~{\rm GeV}.
\]

The coupling $\lambda$ controls the overall stiffness of the potential. Smaller $\lambda$ makes the potential shallower and can enhance the field excursion between the false vacuum and the broken minimum. 
As a result, decreasing $\lambda$ tends to suppress bubble nucleation and favors larger bubble separations.
We then explore the parameter space by varying $\lambda$ over several orders of magnitude. 
For each value of $\lambda$, increasing $A/v$ within the allowed interval raises the relative importance of the zero-temperature cubic term and strengthens the barrier separating the false vacuum from the broken minimum. This modifies both the height and width of the barrier and therefore changes the full temperature dependence of the bounce action $S_E(T)$. In practice, increasing $A/v$ suppresses the maximal nucleation rate reached during the thermal history and drives the transition toward the low-nucleation regime.
By contrast, the parameters $D$ and $E$ mainly affect the temperature dependence of the effective potential and have a weaker influence on suppressing the nucleation (see Appendix~\ref{app:BS_ana} for details).

\begin{figure}[t]
	\centering
	\includegraphics[width=0.45\textheight]{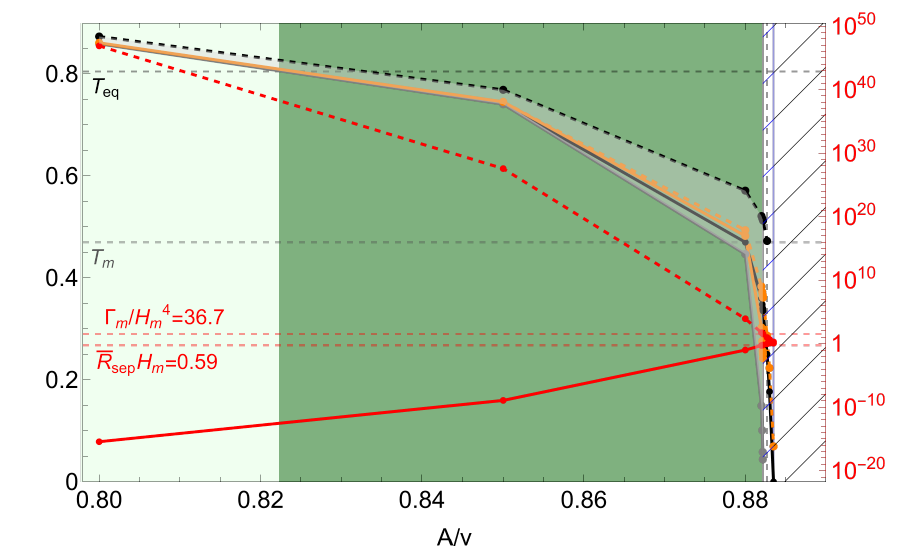}
	\vspace{-3mm}
	\caption{
	Same as Fig.~\ref{fig:Ts_num_singlet_1step}, but for the toy-model potential in Eq.~\eqref{eq:toyVeff} with $D=3$, $E=0.1$, $\lambda=2.1$, and $v=10^3~\rm{GeV}$.
	}
	\label{fig:toy_12}
\end{figure}	

This analysis reveals three qualitatively distinct patterns of phase-transition dynamics. 

{\bf Pattern A: From supercooling to ultra-supercooling.} 
For moderate couplings $\lambda \simeq \mathcal{O}(1)$, increasing $A/v$ progressively suppresses nucleation and drives the phase transition from a supercooled PT completed during radiation domination to an ultra-supercooled PT taking place during vacuum domination, as illustrated in Fig.~\ref{fig:toy_12}. Throughout these regimes, the characteristic bubble separation remains at most $\bar{R}_{\rm sep}H_m = \mathcal{O}(1)$. For sufficiently large $A/v$, a well-defined nucleation temperature $T_n$ may still exist, but the phase transition fails to complete, and neither the percolation nor completion temperature ($T_p$ or $T_f$) can be defined.
	
\begin{figure}[t]
	\centering
	\includegraphics[width=0.45\textheight]{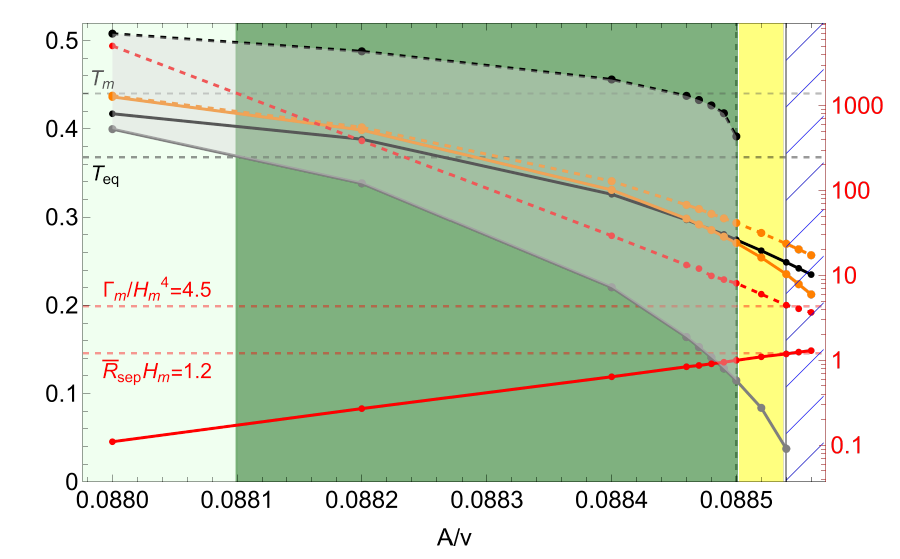}
	\vspace{-3mm}
	\caption{
	Same as Fig.~\ref{fig:Ts_num_singlet_1step}, but with $D=0.3$ and $\lambda=0.21$, keeping $E$ and $v$ fixed at the values used in Fig.~\ref{fig:toy_12}.
	}
	\label{fig:toy_124}
\end{figure}

{\bf Pattern B: From supercooling to ultra-supercooling to ultra-low nucleation.} 
For smaller couplings $\lambda \simeq \mathcal{O}(0.1)$, increasing $A/v$ within the allowed range $A/v \simeq \mathcal{O}(0.1)$ drives the phase transitions from ultra-supercooling into ultra-low nucleation regime. This is shown in Fig.~\ref{fig:toy_124}. Whenever the phase transition completes, the initial bubble separation $\bar{R}_{\rm sep}H_m$ remains at most $\mathcal{O}(1)$, indicating no parametric enhancement of the bubble separation relative to the Hubble radius. 

\begin{figure}[t]
	\centering
	\includegraphics[width=0.45\textheight]{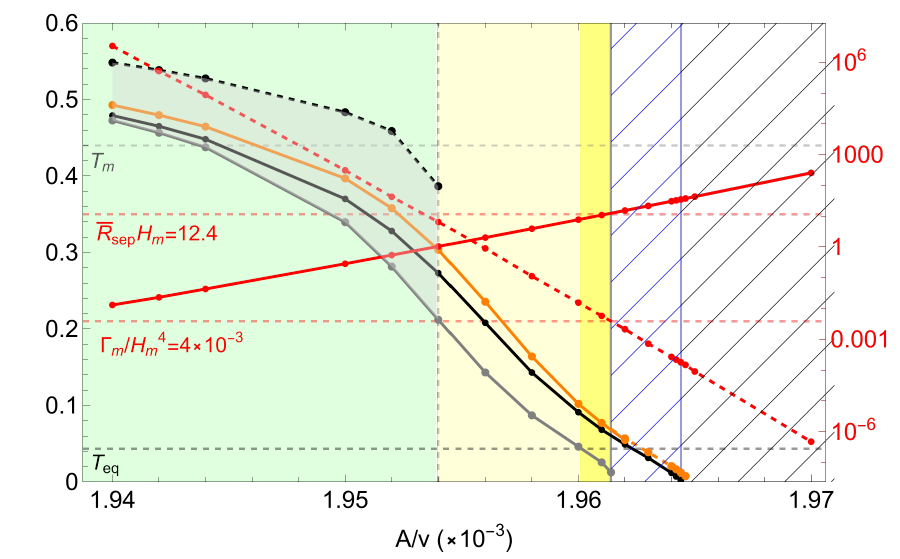}
	\vspace{-3mm}
	\caption{Same as Fig.~\ref{fig:Ts_num_singlet_1step}, but with $D=3\times10^{-4}$, $E=10^{-4}$ and $\lambda=5.1\times10^{-3}$, keeping $v$ fixed at the value used in Fig.~\ref{fig:toy_12}.
In this weak-coupling regime, ultra-low-nucleation (yellow) and additional low-nucleation (light yellow) regions emerge, with the mean bubble separation reaching $\bar{R}_{\rm sep}H_m\sim\mathcal{O}(10)$.
	}
	\label{fig:toy_res}
\end{figure}

{\bf Pattern C: From supercooling to low nucleation to ultra-low nucleation.} 
In the weak-coupling regime $\lambda \simeq \mathcal{O}(10^{-3})$, a qualitatively different dynamical behavior emerges. 
The nucleation rate becomes strongly suppressed, causing the conventional nucleation temperature $T_n$ to become ill-defined. Nevertheless, the phase transition can still complete while the universe remains radiation dominated, corresponding to a low-nucleation phase transition following the supercooled regime, as shown in Fig.~\ref{fig:toy_res}. With further suppression of nucleation, the universe eventually enters the ultra-low-nucleation regime.

In this regime, the super-Hubble effect becomes significantly more pronounced. In particular, the initial bubble separation evaluated at $T_m$ can substantially exceed the Hubble radius, with $\bar{R}_{\rm sep}H_m$ reaching values of order $\mathcal{O}(10)$. The origin of this enhancement can be understood as follows. As discussed above, $T_m$ denotes the temperature at which the nucleation rate reaches its maximum and therefore corresponds to the epoch when the mean bubble separation $\bar{R}_{\rm sep}$ is minimized. In contrast, $T_{\rm eq}$ marks the onset of vacuum domination, after which accelerated expansion strongly suppresses further bubble growth and reduces the likelihood of collisions. Consequently, a large hierarchy $T_m/T_{\rm eq}$ provides a longer RD interval during which bubbles can expand before vacuum domination sets in. This increases the probability of bubble collisions, allowing phase transitions with much larger initial bubble separations to still complete. To understand how such a hierarchy arises, we estimate the two characteristic temperatures analytically.

The temperature $T_m$ is defined by
\[
\left.\frac{dS_E(T)}{dT}\right|_{T=T_m}=0 .
\]
Since $S_E(T)$ depends on the full bounce solution, a closed analytic expression for $T_m$ is generally not available. In the numerical benchmarks considered here, however, $T_m$ tracks the characteristic scale of the phase transition and remains of order the critical temperature,
\[
T_m=\mathcal{O}(T_c)=\mathcal{O}(v).
\]

We next estimate the vacuum-domination temperature $T_{\rm eq}$. In general, we find $T_{\rm eq}/T_c\ll 1$ in Pattern~C, as shown in Fig.~\ref{fig:toy_res}. This implies that thermal corrections to the vacuum energy difference are negligible at $T_{\rm eq}$ and below, consistent with the weak temperature dependence of $H_{\rm vac}$ in this regime, as illustrated in Fig.~\ref{fig:H}. We can therefore approximate $\Delta V(T_{\rm eq})\simeq\Delta V_0$, with $\Delta V_0$ denoting the zero-temperature vacuum energy difference. This gives $T_{\rm eq}\propto\Delta V_0^{1/4}$, with the explicit estimate
\beq
T_{\rm eq}\simeq \left(\frac{\Delta V_0}{\frac{g_*}{30}\pi^2}\right)^{1/4}=\frac{v}{\sqrt{2}}\left(\lambda-2\frac{A}{v}\right)^{1/4}\left(\frac{g_*\pi^2}{30}\right)^{-1/4} ,
\label{eq:Teqapp}
\eeq

We can now extract the weak-coupling scaling of the hierarchy. Within the allowed range specified by Eq.~\eqref{eq:Avbound}, we parameterize $A/v$ as
\[
\frac{A}{v} = \frac{\lambda}{2}(1 - \delta), \quad \text{with} \quad 0 < \delta < \frac{1}{3}.
\]
Taking $\lambda = \mathcal{O}(\epsilon)$, Eq.~\eqref{eq:Teqapp} gives
\[
T_{\rm eq} \sim v (\epsilon \delta)^{1/4}.
\]
For $\delta$ away from the degenerate limit ($\delta \to 0$), its contribution amounts only to an $\mathcal{O}(1)$ prefactor. Consequently,
\[
\frac{T_m}{T_{\rm eq}} \sim \epsilon^{-1/4},
\]
indicating that a parametrically large separation between the nucleation and vacuum-domination epochs naturally emerges in the weak-coupling limit $\epsilon \ll 1$.

\begin{figure}[t]
	\centering
	\includegraphics[width=0.45\textheight]{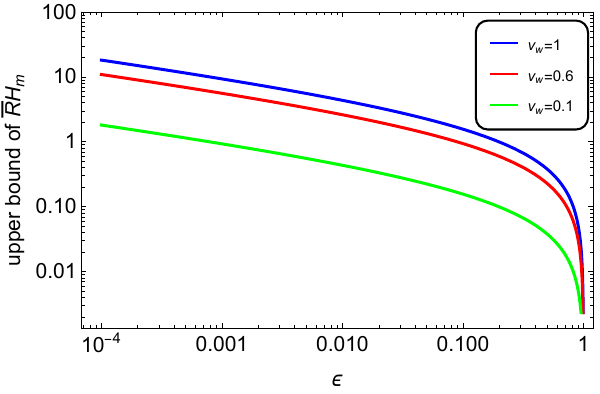}
	\vspace{-3mm}
	\caption{Parametric upper bound on $\bar{R}_{\rm sep}H_m$ from the requirement that bubble collisions occur before vacuum domination as a function of the scaling parameter $\epsilon$. 
	}
	\label{fig:RHmuppbound}
\end{figure}	

This hierarchy explains why much larger initial bubble separations can still be compatible with collisions. If the first collisions occur before vacuum domination, the maximal separation allowed by this condition behaves as
\[
(\bar R_{\rm sep}H_m)_{\rm max}
\sim
2v_w\,(\epsilon^{-1/4}-1)
\]
For $\epsilon\sim10^{-3}$ and relativistic bubble walls, this upper bound can naturally reach values of order ten, as shown in Fig.~\ref{fig:RHmuppbound}. 

However, this behavior does not persist arbitrarily deep into the weak-coupling regime. As the couplings decrease, the potential barrier (scaling as $\epsilon$) becomes increasingly shallow relative to the thermal energy scale, eventually allowing thermal fluctuations to overcome it without bubble nucleation. 
To quantify this limit, we compare the typical thermal fluctuations with the field displacement required to cross the barrier. The thermal variance of the scalar field at temperature $T$ is given by~\cite{Linde:1991sk,Dine:1992wr}
\beq
\langle \phi^2 \rangle_T
= \frac{1}{2\pi^2}\int_0^{\infty}
\frac{k^2\,dk}{\sqrt{k^2+m_{\rm eff}^2}
	\left(e^{\sqrt{k^2+m_{\rm eff}^2}/T}-1\right)}
\simeq \frac{T^2}{12}-\frac{m_{\rm eff}T}{4\pi}\,,
\label{eq:thermal_variance}
\eeq
where the effective mass at the origin is
\beq
m_{\rm eff}^2
\equiv
\left.\frac{\partial^2 V_{\rm eff}(\phi,T)}{\partial \phi^2}\right|_{\phi=0}
= 2DT^2 + v^2\!\left(3\frac{A}{v}-\lambda\right)\,.
\eeq

The barrier location is given by the smaller nonzero stationary point,
\[
\phi_{\rm barrier}(T)
=
\frac{
3(ET+A)
-
\sqrt{
9(ET+A)^2
-
8\lambda D(T^2-T_0^2)
}
}{2\lambda}.
\]

\begin{figure}[t]
	\centering
	\includegraphics[width=0.45\textheight]{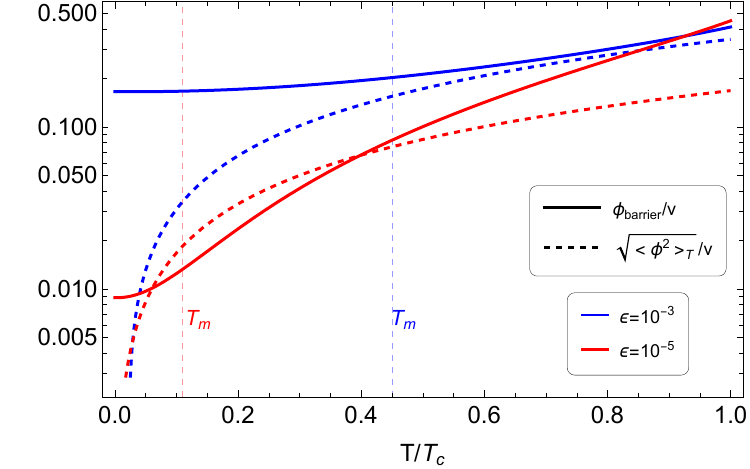}
	\vspace{-3mm}
	\caption{
	Comparison of the field value at the potential barrier (solid curves) and the RMS thermal fluctuation amplitude (dashed curves) for $\epsilon=10^{-3}$ (blue) and $\epsilon=10^{-5}$ (red). The vertical dashed lines indicate the corresponding values of $T_m$.}
	\label{fig:thermal_flu}
\end{figure}	

For $\epsilon \simeq 10^{-3}$, corresponding to the benchmark points in Fig.~\ref{fig:toy_res}, we find that $\sqrt{\langle\phi^2\rangle_T}<\phi_{\rm barrier}(T)$ throughout the relevant temperature range (see Fig.~\ref{fig:thermal_flu}). Thus, thermal fluctuations typically remain insufficient to cross the barrier, supporting the validity of the semiclassical nucleation picture. By contrast, for smaller couplings, $\epsilon \simeq 10^{-5}$, the RMS thermal fluctuations exceed the barrier displacement around $T_m$,  In this regime, the transition is no longer adequately described by rare critical-bubble nucleation, and the super-Hubble mechanism considered in this work does not apply.

\section{Percolation Beyond the Volume-Fraction Criterion}
\label{sec:Percol_in_lownuclPT}

It is known that the percolation temperature is defined as the temperature at which the false-vacuum fraction falls below the critical value of 0.71. 
This criterion is derived under the assumptions of continuous bubble nucleation and a homogeneous cosmological background. As discussed in Sec.~\ref{sec:dyn_ultralowPT}, however, continuous nucleation breaks down and is not achievable in low-nucleation phase transitions, while both assumptions break down in ultra-low-nucleation phase transitions. 
It is therefore important to reassess whether the conventional percolation criterion remains valid.

\subsection{Conventional and Generalized Percolation Temperatures}
\label{sec:percolation_temperatures}

Throughout this section, we distinguish between two definitions of the percolation temperature. The conventional percolation temperature, denoted by $T_p^{\rm old}$, is determined from the homogeneous false-vacuum fraction,
$\bar{\mathcal V}_f=e^{-I}$,
whereas the generalized percolation temperature $T_p^{\rm new}$ is determined from the physical false-vacuum fraction $\mathcal V_f$ introduced in Eq.~\eqref{eq:VF_correct}, which accounts for the different expansion histories inside and outside the bubbles. In both cases, the percolation temperature is defined by the condition that the false-vacuum fraction reaches 0.71. 
We emphasize, however, that $T_p^{\rm new}$ should be understood as a volume-fraction threshold temperature. Whether it corresponds to genuine geometric percolation must be assessed separately from the bubble-growth and collision dynamics.

As demonstrated in Fig.~\ref{fig:PT_complete}, the physical false-vacuum fraction $\mathcal V_f$ can temporarily regrow during vacuum domination. Consequently, the existence of a generalized percolation temperature $T_p^{\rm new}$, defined by $\mathcal V_f=0.71$, does not by itself guarantee the completion of the phase transition. 
Moreover, when nucleation is highly localized, crossing this threshold does not ensure that bubbles have become causally connected or that the false-vacuum fraction will continue to decrease toward zero.

\begin{table}[t]
\centering
\caption{
Summary of percolation scenarios. The upper division comprises (V1–V3) phase transitions that evolve into a VD era, while the lower division comprises R1-R4 that reach percolation during RD. Within each division, scenarios are classified according to the cosmological eras (RD or VD) at nucleation ($T_n$) and completion ($T_f$), with ``$-$'' indicating the absence of a conventional $T_n$. 
For V1–V3, the physical false-vacuum fraction $\mathcal V_f$ reaches a minimum and subsequently increases, leading to $T_p^{\rm new}<T_p^{\rm old}$. Both percolation after bubble collisions, $T_p^{\rm new}<T_*<T_p^{\rm old}$, and apparent percolation without bubble collisions, $T_*<T_p^{\rm new}<T_p^{\rm old}$, are possible. In contrast, R1 and R2 always exhibit the latter behavior, with $T_*<T_p$ and $\mathcal V_f=\bar{\mathcal V}_f$, so that $T_p^{\rm new} = T_p^{\rm old}$.
}
\vspace{3mm}
\label{tab:scenarios}
\begin{tabular}{c|c c c  p{3cm}|c c c}
\toprule
Type & $T_n$ & $T_p$ & $T_f$ & Possible PTs &  $T_*$ \\
\midrule
V1   & RD  & VD & VD & Ultra-supercooled PTs & \makecell[l]{$T_p^{\rm new} < T_* < T_p^{\rm old}$ (toy model) \\ $T_*<T_p^{\rm new}$ ($\mathbb{Z}_2$ model; toy model)}\\
V2   & VD  & VD &VD & Ultra-supercooled PTs & \makecell[l]{$T_p^{\rm new} < T_* < T_p^{\rm old}$ (toy model) \\ $T_*<T_p^{\rm new}$ (toy model)} \\

V3   & --  & VD  &VD & PTs with ultra-low nucleation & \makecell[l]{$T_p^{\rm new} < T_* < T_p^{\rm old}$ (toy model) \\ $T_*<T_p^{\rm new}$ ($\mathbb{Z}_2$ model)} \\
\hline
R1   & RD  & RD  & RD & Supercooled PTs & $T_* < T_p$ (toy model)\\
R2   & RD  & RD  & VD & Ultra-supercooled PTs & $T_* < T_p$ (toy model)\\
R3   & --  & RD  & RD & PTs with low nucleation  & $T_* < T_p$ (toy model)\\
R4   & --  & RD  & VD &  PTs with ultra-low nucleation  & $T_* < T_p$ (toy model)\\
\bottomrule
\end{tabular}
\end{table}

In the following, we focus on benchmark points for which the phase transition successfully completes, allowing us to isolate the relationship between the volume-fraction thresholds and bubble collisions. The benchmark points, summarized in Table~\ref{tab:scenarios}, are taken from both the singlet model and the toy model discussed in the previous section.

\begin{figure}[t]
	\centering
	\hspace{-5mm}
	\includegraphics[width=0.33\textheight]{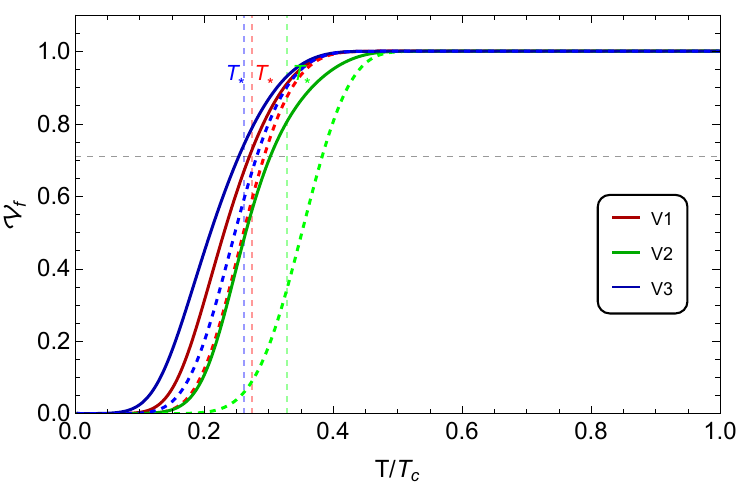}
	\includegraphics[width=0.33\textheight]{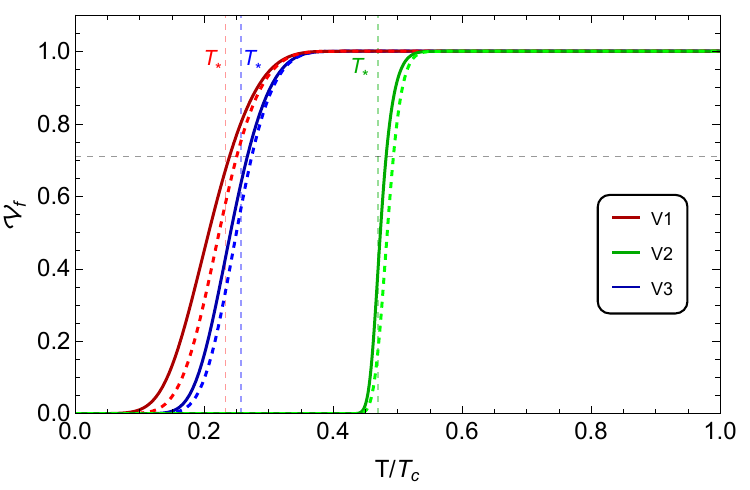}
	\caption{Two percolation scenarios for V1, V2, and V3 defined in Table~\ref{tab:scenarios}: percolation after bubble collisions $T_p^{\rm new}<T_*<T_p^{\rm old}$ (left) and apparent percolation without bubble collisions $T_*<T_p^{\rm new}<T_p^{\rm old}$ (right). The vertical dashed lines mark $T_*$, solid and dashed curves show $\mathcal{V}_f$ and $\bar{\mathcal{V}}_f$, with the percolation temperature $T_p^{\rm new}$ and $T_p^{\rm old}$ defined by $\mathcal{V}_f=0.71$ and $\bar{\mathcal{V}}_f=0.71$, respectively.}
	\label{fig:perco}
\end{figure}

In Fig.~\ref{fig:perco} we first compare the two definitions of the false-vacuum fraction. 
The solid curves correspond to the physical false-vacuum fraction $\mathcal V_f$, while the dashed curves represent $\bar{\mathcal V}_f$. In all cases shown, the generalized criterion yields a lower percolation temperature than the conventional one, $T_p^{\rm new}<T_p^{\rm old}$. 
This shift reflects the slower depletion of the physical false-vacuum volume when the distinct expansion histories inside and outside the bubbles are taken into account.

\subsection{Apparent Percolation Without Bubble Collisions}
\label{sec:apparent_percolation_without_collision}

A more important question, however, is whether either percolation temperature reliably identifies the onset of percolation when nucleation is strongly suppressed. To address this issue, Fig.~\ref{fig:perco} also shows the first-collision temperature $T_*$ for representative benchmark points spanning different dynamical regimes.

Two qualitatively different orderings are realized. The ordering between the percolation and collision temperatures differs qualitatively from the conventional expectation. 
For some benchmark points (shown in the left panel), the temperatures satisfy
\beq
T_p^{\rm new}<T_*<T_p^{\rm old}.
\eeq
In these cases, the conventional percolation is reached before the first bubble collisions, whereas the generalized percolation temperature is reached afterward. Accounting for the different expansion histories therefore shifts the percolation following the collision, providing a reliable estimate of percolation.

For other benchmark points (shown in the right panel), however, the ordering is instead
\beq
T_*<T_p^{\rm new}<T_p^{\rm old},
\eeq

Although $T_p^{\rm new}$ consistently shifts the percolation temperature closer to $T_*$, it does not eliminate the unphysical consequence. Moreover, the separation between $T_p^{\rm new}$ and $T_*$ becomes more pronounced as the nucleation rate is further suppressed. The underlying reason is that only a small number of bubbles are nucleated and they remain widely separated. 
Their expansion can reduce the false-vacuum fraction below $0.71$ without the bubble walls having yet reached one another. As a result, the criterion $\mathcal V_f=0.71$ is satisfied before bubble collisions actually begin. This behavior indicates that the volume-fraction criterion becomes increasingly inadequate as a diagnostic of bubble collisions in the ultra-low-nucleation regime.

\begin{figure}[t]
	\centering
	\hspace{-5mm}
	\includegraphics[width=0.45\textheight]{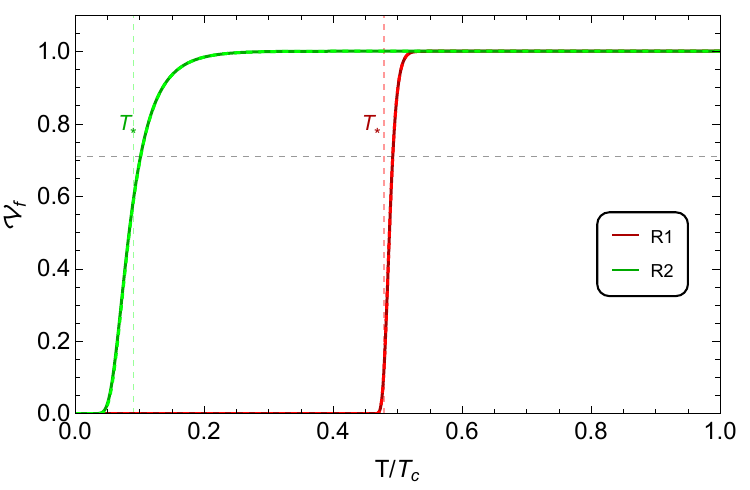}
	\caption{For phase transitions that complete during radiation domination, R1 and R2 defined in Tab.~\ref{tab:scenarios} always exhibit apparent percolation without bubble collisions, with $T_*<T_{p}$. The vertical dashed lines mark $T_*$, the solid and dashed curves show $\mathcal{V}_f$ and $\bar{\mathcal{V}}_f$, which coincide in these cases, with $T_p$ defined by either $\mathcal{V}_f=0.71$ or $\bar{\mathcal{V}}_f=0.71$.}
	\label{fig:perco2}
\end{figure}	

Importantly, this unphysical ordering is not restricted to vacuum-dominated phase transitions. 
Apparent percolation without bubble collisions also occurs in radiation-dominated supercooled and low-nucleation phase transitions, as illustrated in Fig.~\ref{fig:perco2} for the benchmark points listed in Table~\ref{tab:scenarios}. In these cases, $\mathcal V_f=\bar{\mathcal V}_f$, so $T_p^{\rm new} \simeq T_p^{\rm old}$ within the adopted description. 
Thus, the discrepancy between the occurrence of percolation and the onset of bubble collisions cannot be attributed solely to the different expansion histories inside and outside the bubbles. 

Rather, in low- and ultra-low-nucleation phase transitions, the condition $\mathcal V_f=0.71$ should therefore be interpreted as a volume-fraction marker rather than, by itself, a criterion for geometric percolation. The onset of bubble collisions, characterized by $T_*$, provides a complementary dynamical diagnostic, although bubble collisions do not by themselves guarantee global percolation or completion of the phase transition. A consistent description must therefore track bubble growth and collisions alongside the evolution of the physical false-vacuum fraction, rather than relying on the condition $\mathcal V_f=0.71$ alone.

\section{Post-Collision Reheating} 
\label{sec:reh}

\subsection{Limitations of the Standard Reheating Estimate}
\label{sec:rehating}

In a first-order phase transition, the latent heat released during bubble collision reheats the surrounding plasma. For transitions that complete rapidly during radiation domination, with a duration much shorter than the Hubble time ($\Delta t \ll H^{-1}$), cosmic expansion during the phase transition is negligible, and percolation and bubble collisions occur approximately simultaneously. It is therefore customary to evaluate the reheating process at the percolation temperature $T_p$~\cite{Ellis:2018mja,Eichhorn:2020upj}. 
Assuming instantaneous thermalization, the energy transfer can be approximated as an instantaneous injection into the radiation bath.\footnote{If the scalar field undergoes coherent oscillations around the true vacuum, the resulting transient matter-dominated epoch can delay reheating, with the reheating temperature determined by the scalar decay rate $\Gamma_{\rm dec}$~\cite{Ellis:2019oqb}. Throughout this work, we assume sufficiently rapid decay ($\Gamma_{\rm dec}\gtrsim H_*$), such that thermalization is effectively instantaneous.}

Under these assumptions, the reheating temperature is obtained by equating the released vacuum energy to the radiation energy density at $T_p$:
\be
\label{eq:Treheq}
a^3_\text{reh}\rho_\text{rad}(T_\text{reh})=a^3_p\left[\rho_\text{rad}(T_p)+\Delta V\right],
\ee
where $\Delta V$ denotes the released vacuum energy. Defining $\alpha_p \simeq \Delta V / \rho_{\rm rad}(T_p)$ and neglecting cosmic expansion during reheating, so that $a_{\rm reh} \simeq a_p$, one obtains the standard estimate~\cite{Ellis:2018mja}:
\be
\label{eq:Treh_standard}
T_{\rm reh} \simeq T_p (1+\alpha_p)^{1/4}.
\ee
The derivation is presented in Appendix~\ref{app:Treh_derive}. This estimate assumes that percolation and collisions occur at approximately the same epoch and that the universe can be described by a single homogeneous scale factor throughout the phase transition.

\subsection{Effective Reheating with Inhomogeneous Expansion}
\label{sec:inhomogeneous_reheating}

In ultra-supercooled and ultra-low nucleation phase transitions, these assumptions no longer hold. As discussed in the previous section, percolation need not imply that bubbles collide, and the transition may even percolate without collisions, with $T_*<T_p^{\rm new}$. In this case, energy release through bubble collisions has not yet happened until the percolation temperature. The reheating estimate should instead be evaluated at the collision epoch, characterized by $T_*$.

A further complication arises when the universe enters a vacuum-dominated stage where a single global scale factor is insufficient to track the energy budget. To account for the inhomogeneous expansion described by different scale factors in the false-vacuum exterior and the true-vacuum interiors, we estimate the reheating temperature by conserving the total energy between the collision epoch and the post-collision thermalized state
\begin{equation} 
\label{eq:rehcal}
	a^3_{\rm in}(t_{\rm reh}) V^{\rm com}_{\rm tot}\rho_{\rm rad}(T^{\rm inh}_{\rm reh}) = 
	a_{\rm out}^3(t_*) V^{\rm com}_{\rm FV}\left[\rho_{\rm rad}(T_*)+\Delta V\right] 
	+ a_{\rm in}^3(t_*)V^{\rm com}_{\rm TV} \rho_{\rm rad}(T_*),
\end{equation}
where $V_{\rm FV}^{\rm com}$ and $V_{\rm TV}^{\rm com}$ are the comoving volumes occupied by the false- and true-vacuum regions, respectively, and
$V_{\rm tot}^{\rm com}=V_{\rm FV}^{\rm com}+V_{\rm TV}^{\rm com}$.
The left-hand side depends only on the interior scale factor $a_{\rm in}$ because, after complete conversion to the true-vacuum phase and thermalization, the resulting radiation bath is assumed to evolve according to the interior Hubble rate.

Eq.~\eqref{eq:rehcal} provides an effective, instantaneous energy-budget estimate rather than a solution of the full time-dependent reheating dynamics. It assumes that the vacuum energy available in the false-vacuum regions is efficiently converted into radiation at the collision epoch and that the released energy is subsequently thermalized. Under these assumptions, it gives a maximal instantaneous reheating estimate. 

Expressing Eq.~\eqref{eq:rehcal} in terms of the comoving false-vacuum fraction, $\bar{\mathcal{V}}_f = V^{\rm com}_{\rm FV}/V^{\rm com}_{\rm tot}= e^{-I}$, together with $V_{\rm TV}^{\rm com} = (1-\bar{\mathcal V}_f)V_{\rm tot}^{\rm com}$, yields
\be
	\label{eq:Treh_new}
	T^{\rm inh}_{\rm reh} = T_* \left[ \left(\frac{a_{\rm out}}{a_{\rm in}}\right)_*^{\!3} e^{-I(T_*)}(1+\alpha_*) +(1-e^{-I(T_*)}) \right]^{1/4},
\ee 
where $\alpha_*\simeq \Delta V/\rho_{\rm rad}(T_*)$. 

In the limit of homogeneous expansion, $(a_{\rm out}/a_{\rm in})_*=1$, and when collisions occur close to percolation such that $T_*\simeq T_p$ and $I(T_*)\simeq 0$, Eq.~\eqref{eq:Treh_new} reduces to the conventional reheating estimate. Away from this limit, the deviations are controlled by the relative importance of the two opposite effects. First, the collision temperature $T_*$ sets the overall temperature scale and determines the radiation density used to normalize the released vacuum energy through $\alpha_*$. However, $T_*<T_p^{\rm new}$ alone does not guarantee $\alpha_*>\alpha_p$, since the released vacuum energy $\Delta V$ can also vary with temperature. 
Meanwhile, a larger $(a_{\rm out}/a_{\rm in})_*$ enhances the contribution of the remaining false-vacuum regions to the total energy budget. These effects can compete with one another, so there is no universal ordering between $T^{\rm inh}_{\rm reh}$ and the conventional reheating temperature. Nevertheless, for all benchmark points shown in Table~\ref{tab:BMPs_merged}, we find $T^{\rm inh}_{\rm reh}\geq T_{\rm reh}$, indicating that the enhancement from the inhomogeneous expansion dominates over the reduction associated with the lower collision temperature in these examples.

\begin{table}[t]
	\centering
	\caption{Characteristic temperatures and thermodynamic parameters evaluated at $T_*$ for benchmark points in the ultra-supercooled (BMPs~1--4) and ultra-low-nucleation (BMPs~5--6) regimes. Temperatures are normalized by $T_c$, with $\tilde{T}\equiv T/T_c$, and ``$-$'' indicates that the conventional nucleation temperature $T_n$ is ill-defined. The benchmarks exhibit three distinct post-collision thermal histories, determined by the inhomogeneous reheating temperature $\tilde{T}_{\rm reh}^{\rm inh}$. These are metastable symmetry restoration ($1<\tilde{T}_{\rm reh}^{\rm inh}<\tilde{T}_{\rm sp}$; BMPs~1--2), classical symmetry restoration ($\tilde{T}_{\rm reh}^{\rm inh}>\tilde{T}_{\rm sp}$; BMP~3), and no symmetry restoration ($\tilde{T}_{\rm reh}^{\rm inh}<1$; BMPs~4--6).}
	\label{tab:BMPs_merged}
	
	\renewcommand{\arraystretch}{1.2}
	\setlength{\tabcolsep}{2.8pt}
	
	\begin{tabularx}{\textwidth}{c c c c c c c c c c c c c c c}
		\toprule
		\makecell{BMP} &
		\makecell{$\tilde{T}_*$} &
		\makecell{$\tilde{T}_n$} &
		\makecell{$\tilde{T}_m$} &
		\makecell{$\tilde{T}_{\rm eq}$} &
		\makecell{$\tilde{T}_p^{\rm new}$} &
		\makecell{$\tilde{T}_f$} &
		\makecell{$\alpha_*$} &
		\makecell{$\beta/H_*$} &
		\makecell{$\beta'/H_m$} &
		\makecell{$\beta/H_n$} &
		\makecell{$\Big(\frac{a_{\rm out}}{a_{\rm in}}\Big)_*$} &
		\makecell{$\tilde{T}_{\rm reh}$} &
		\makecell{$\tilde{T}_{\rm reh}^{\rm inh}$} &
		\makecell{$\tilde{T}_{\rm sp}$}\\
		\midrule
		1 & 0.43 & 0.55 & 0.49 & 0.84 & 0.42 & 0.37 & 44.5 & -23.0 & 19.0 & 55.6 & 1.56 & 1.12 & 1.26 & 1.54 \\
		2 & 0.47 & 0.56 & 0.49 & 0.79 & 0.46 & 0.41 & 19.4 & -10.5 & 19.2 & 65.6 &1.39 & 0.98 & 1.09 & 1.22 \\
		\hline
		3 & 0.36 & 0.52 & 0.49 & 0.81 & 0.31 & 0.16 & 65.8 & -68.2 & 19.4 & 27.6 &1.74 & 1.03 & 1.36 & 1.27 \\
		\hline
		4 & 0.28 & 0.39 & 0.44 & 0.37 & 0.27 & 0.11 & 2.6  & -126.6 & 19.6 & -43.8 &1.23 & 0.39 & 0.40 & 1.18 \\
		5 & 0.26 & --   & 0.44 & 0.37 & 0.25 & 0.08 & 3.1  & -138.4 & 19.6 & - &1.26 & 0.38 & 0.39 & 1.18 \\
		6 & 0.06 & --   & 0.44 & 0.05 & 0.07 & 0.01 & 0.27 & -609.4  & 18.1 & - &1.03 & 0.06 & 0.06 & 1.12 \\
		\bottomrule
	\end{tabularx}
\end{table}

\subsection{Reheating-Induced Symmetry Restoration}
\label{sec:reheating_isb}

\begin{figure}[t]
	\centering
	\includegraphics[width=0.7\textwidth]{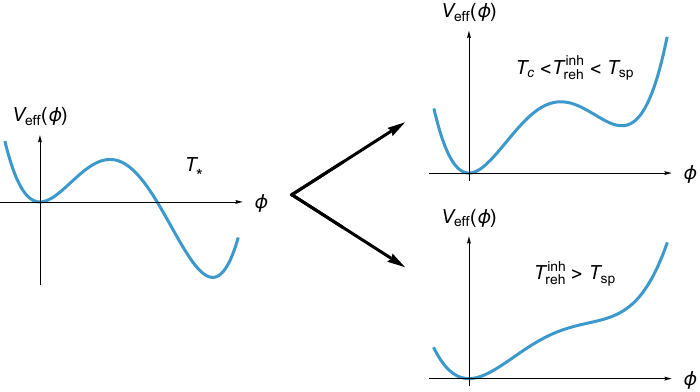}
	\vspace{-3mm}
	\caption{Schematic illustration of symmetry restoration following an ultra-supercooled phase transition. The left panel shows the finite-temperature effective potential $V_{\rm eff}(\phi)$ at the first-collision temperature $T_*$, while the right panels illustrate two possible post-collision thermal histories during reheating, distinguished by the evolution of the effective potential: metastable restoration (top) and classical restoration (bottom).}
	\label{fig:potential_isb}
\end{figure}

The inhomogeneous reheating discussed above can qualitatively modify the post-collision thermal history.
In particular, for benchmark points with sufficiently strong reheating, the reheating temperature can exceed the critical temperature, $\tilde{T}^{\rm inh}_{\rm reh}\equiv T^{\rm inh}_{\rm reh}/T_c >1$, so that the broken phase is no longer thermodynamically favored. 
This opens the possibility of a subsequent restoration of the symmetry after the initial phase transition. 
As sketched in Fig.~\ref{fig:potential_isb}, the finite-temperature effective potential $V_{\rm eff}(\phi,T)$ favors the broken phase at the collision epoch $T_*$. 
After the released vacuum energy thermalizes the plasma and raises the temperature to $T_{\rm reh}^{\rm inh}$, however, the effective potential is correspondingly modified such that the broken minimum is lifted, and the symmetric phase at $\phi=0$ can become the global minimum again.

The subsequent evolution depends on the reheating temperature relative to both the critical temperature $T_c$ and the spinodal temperature $T_{\rm sp}$, at which the metastable broken minimum loses local stability and the potential barrier separating the two phases disappears. We therefore distinguish two possible post-collision regimes, as illustrated in Fig.~\ref{fig:potential_isb}.

\begin{itemize}
	\item \textbf{Scenario A: metastable restoration ($T_c < T_{\rm reh}^{\rm inh} < T_{\rm sp}$).} The symmetric phase becomes the global minimum, while the broken phase remains metastable. The scalar field can subsequently transition to the symmetric phase through thermal activation or quantum tunneling\footnote{These temperature thresholds establish only the thermodynamic conditions for symmetry restoration. Determining whether the inverse phase transition actually completes dynamically requires an explicit evaluation of the corresponding tunneling rate (see, e.g.,~\cite{Dent:2024bhi,Barni:2025ced}), which we leave for future work.}. BMPs~1 and 2 belong to this category.
	
	\item \textbf{Scenario B: classical restoration ($T_{\rm reh}^{\rm inh} > T_{\rm sp}$).} The metastable broken phase disappears, allowing the scalar field to roll classically toward the symmetric phase. This behavior is realized by BMP~3.
\end{itemize}

These benchmark points demonstrate that reheating-induced symmetry restoration is not a generic consequence of ultra-supercooling. It occurs only when the released vacuum energy is sufficient to raise the reheating temperature above $T_c$. Among the benchmark points considered here, this condition is satisfied only by BMPs~1–3. BMP~4, although still belonging to the ultra-supercooled regime, does not release sufficient vacuum energy to restore the symmetry, while the ultra-low-nucleation phase transitions (BMPs~5–6) exhibit even weaker reheating because of their smaller vacuum-energy differences.

A particularly striking example is BMP~2. 
In the conventional homogeneous treatment, one finds $T_{\rm reh} < T_c$, whereas incorporating the different cosmic expansion rates of the false- and true-vacuum regions gives
\be
T_{\rm reh} < T_c < T_{\rm reh}^{\rm inh}.
\ee
Thus, the inhomogeneous expansion qualitatively changes the post-transition thermal history, turning an apparently non-restoring phase transition into one with reheating-induced symmetry restoration.

Once the symmetry is restored after reheating, subsequent cosmological cooling eventually drives the system back into the broken phase through a second phase transition. The resulting thermal history therefore consists of an initial ultra-supercooled phase transition, a reheating-induced restoration of the symmetry, and a subsequent phase transition back to the broken phase. Such a multi-stage phase transition can lead to phenomenological consequences distinct from those of a conventional single first-order phase transition.

At the particle level, temporary symmetry restoration modifies the mass spectrum and interaction rates, potentially opening new channels for non-thermal dark matter production~\cite{Ramazanov:2021eya,Dankovsky:2024ipq,Ferrante:2025avp} and affecting baryogenesis~\cite{Sakstein:2017lfm,Azzola:2026mbq} and leptogenesis~\cite{Ai:2025vfi}. On cosmological scales,  the associated phase transitions can melt previously formed topological defects~\cite{Ramazanov:2021eya,Emond:2021vts,Dankovsky:2024ipq} and generate distinctive GW signals~\cite{Buen-Abad:2023hex,Barni:2024lkj,Barni:2025gnm}. 
If the reheating temperature exceeds $T_c$, symmetry-restoring bubbles may nucleate at a sufficiently low rate that only a few widely separated bubbles form, preventing the phase transition from completing, as can also occur in the low-nucleation regime discussed above. Even so, these bubbles expand during reheating but shrink and eventually disappear as the Universe cools, leaving macroscopic overdense regions that may collapse into PBHs if an early matter-dominated era is present~\cite{Ai:2024cka}.

\section{Conclusions}
\label{sec:conclusions}

In this work, we developed a framework for describing FOPTs with strongly suppressed bubble nucleation, extending the analysis beyond the conventional regime with a well-defined nucleation temperature $T_n$. By tracking the thermal history and the onset of VD, we classify FOPTs into four regimes: supercooled transitions, ultra-supercooled transitions that enter VD despite having a well-defined $T_n$, and low-nucleation transitions in which $T_n$ becomes ill-defined. The latter can further evolve into VD, defining the ultra-low-nucleation regime that is the focus of this work. In this regime, the scarcity of nucleated bubbles makes their eventual collisions and the successful completion of the phase transition highly nontrivial.

To address this issue, we generalized the description of the physical false-vacuum volume fraction $\mathcal{V}_f$ by accounting for the different expansion histories inside and outside bubbles. This provides a consistent criterion for determining whether the phase transition successfully completes, particularly in the presence of VD, where the conventional percolation criterion can become misleading.

Applying this framework to specific models, we determined the maximum bubble separation compatible with successful completion. In the $\mathbb{Z}_2$-symmetric singlet model, successful completion requires $(\bar R_{\rm sep}H)_m\lesssim1.4$, indicating only a modest departure from the conventional picture. By contrast, the toy model in the weak coupling limit exhibits a genuinely ultra-low-nucleation regime in which the transition completes during VD even with super-Hubble bubble separations, reaching $(\bar R_{\rm sep}H)_m\sim\mathcal O(10)$. This large separation originates from the hierarchy $T_m/T_{\rm eq}$, which allows an extended RD epoch during which bubbles can grow substantially before VD begins. The enhancement is nevertheless bounded by the requirement that the phase transition remain genuinely first order and can be described by semiclassical bubble nucleation.

Using the generalized $\mathcal{V}_f$, we determined the first-collision temperature $T_*$ and the modified percolation temperature $T^{\rm new}_p$, defined by $\mathcal V_f=0.71$. Although the generalized $\mathcal{V}_f$ lowers $T^{\rm new}_p$, the hierarchy $T_*<T_p^{\rm new}$ can persist, implying apparent percolation before bubble collisions. 
Moreover, in some cases, $\mathcal{V}_f$ temporarily satisfies the standard percolation criterion but subsequently regrows during deep VD, resulting in fake percolation. These findings demonstrate that conventional percolation criteria neither reliably identify the occurrence of bubble collisions nor guarantee successful phase-transition completion.

FOPTs completing during VD also exhibit qualitatively different reheating dynamics. 
Since the energy release is determined by the collision epoch, the conventional approximation $T_p\simeq T_*$ is no longer generally valid. 
Moreover, the different expansion histories of false- and true-vacuum regions require a generalized reheating prescription that accounts for the inhomogeneous background evolution. 
Applying this prescription to our benchmark points, we find that the reheating temperature can be substantially enhanced and may even exceed the critical temperature, inducing symmetry restoration and a multi-step phase transition.

Overall, our results demonstrate that the conventional framework for FOPTs requires significant revision when bubble nucleation becomes sufficiently suppressed and the transition evolves into VD. In this regime, bubbles can grow to super-Hubble sizes before colliding, potentially leading to important cosmological implications. In particular, collisions between such large bubbles could generate strong GW signals. 
Furthermore, PBH formation may be possible irrespective of whether the symmetry is restored after bubble collisions, arising either from the large density inhomogeneities induced by delayed bubble nucleation during VD or from the overdensities generated by an aborted heating-induced phase transition.

Conversely, if the phase transition fails to complete, the physical volume of the false vacuum may continue to grow far beyond the Hubble scale, potentially leading to an eternally inflating background and connecting this scenario to the pocket-universe and multiverse picture. Meanwhile, bubbles that grow beyond the cosmological event horizon may collapse into PBHs~\cite{Jinno:2023vnr}. The interplay between persistent false-vacuum expansion, the evolution of super-Hubble bubbles, and possible PBH formation deserves further investigation.

\begin{acknowledgments}
We thank Peizhi~Du, R.~Jinno, Jinhui~Guo for helpful discussions and valuable comments.
This work is supported by the National Key Research and Development Program of China (Grant No. 2021YFC2203002). Y. J. is also funded by the GuangDong Basic and Applied Basic Research Foundation (No. 2020A1515110150) and the Sun Yat-sen University Science Foundation.

\end{acknowledgments}

\appendix

\section{The Relative Scale Factor Inside and Outside the Bubble}
\label{app:Der_ainaoutratio}

The different expansion rates of the false-vacuum exterior and the true-vacuum interior of a bubble lead to a nontrivial ratio of their local scale factors, $a_{\rm out}/a_{\rm in}$. This ratio is essential for determining the physical false-vacuum volume fraction and, consequently, the percolation dynamics.

Let $a_{\rm out}$ and $a_{\rm in}$ denote the local scale factors outside and inside the bubble, respectively. The exterior expansion rate, $H_{\rm out}(T)$, is determined by both the radiation energy density and the false-vacuum energy density. Assuming adiabatic expansion of the exterior thermal bath, the cosmic time and the exterior background temperature are related by
\begin{equation}
    dt = -\frac{dT}{H_{\rm out}(T)T}\,.
\end{equation}

Inside the bubble, the false vacuum has been converted into the true vacuum, and prior to bubble collisions and reheating, the released vacuum energy is primarily localized in the kinetic energy of the bubble wall and the thin relativistic fluid shell immediately behind it. Consequently, the bulk interior is free of vacuum energy and remains dominated by the unheated radiation background. Neglecting the slower adiabatic cooling of the interior radiation (which yields $T_{\rm in} > T$, yet still satisfies $H_{\rm rad}(T_{\rm in}) \ll H_{\rm out}$ deep in vacuum domination), we approximate the local interior Hubble rate using the exterior background temperature $T$ as
\begin{equation}
    H_{\rm in}(T) \simeq H_{\rm rad}(T)
    = \sqrt{\frac{\pi^2 g_*}{90 M_{\rm pl}^2}}\,T^2\,,
\end{equation}
where $g_*$ is the effective number of relativistic degrees of freedom and $M_{\rm pl}$ is the reduced Planck mass.

Before the phase transition, the universe evolves in a homogeneous background with a single scale factor. We use its value at $T_c$ to normalize the scale factors of the interior and exterior regions:
\begin{equation}
a_{\rm out}(T_c)=a_{\rm in}(T_c)=1.
\end{equation}

Using $d\ln a_i=H_i\,dt$ and expressing the evolution in terms of the exterior background temperature, we obtain
\begin{align}
    a_{\rm out}(T)
    &= \exp\left(\int_T^{T_c}\frac{dT'}{T'}\right)
    = \frac{T_c}{T}\,,
    \label{eq:aoutder}\\
    a_{\rm in}(T)
    &= \exp\left[
    \int_T^{T_c}
    \frac{H_{\rm in}(T')}{H_{\rm out}(T')}
    \frac{dT'}{T'}
    \right]\,.
    \label{eq:ainder}
\end{align}
In both equations, we use the adiabatic cooling relation of the exterior radiation bath, $dt=-dT/(H_{\rm out}T)$, to replace cosmic time $t$ with the exterior temperature $T$. While $H_{\rm out}$ cancels exactly in Eq.~\eqref{eq:aoutder}, Eq.~\eqref{eq:ainder} retains the ratio $H_{\rm in}/H_{\rm out}$, which captures the relative expansion rates of the interior and exterior regions.

Combining these expressions and using $H_{\rm in}\simeq H_{\rm rad}$, we obtain the relative scale factor:
\begin{equation}
    \frac{a_{\rm out}(T)}{a_{\rm in}(T)}
    = \frac{T_c}{T}
    \exp\left[
    -\int_T^{T_c}
    \frac{H_{\rm rad}(T')}{H_{\rm out}(T')}
    \frac{dT'}{T'}
    \right]\,.
    \label{eq:ainaoutratio}
\end{equation}
Equation~\eqref{eq:ainaoutratio} quantifies the relative expansion of the exterior and interior regions and provides the scale-factor ratio required to evaluate the physical false-vacuum volume fraction and the percolation dynamics in the main text.


\section{Parameter Dependence of the Minimum Bounce Action} 
\label{app:BS_ana}

In this appendix, we investigate the parameter dependence of the minimum three-dimensional bounce action, $(S_3/T)_{\min}$, for a generic finite-temperature quartic potential. By deriving its approximate scaling behavior, we explain the different parameter sensitivities observed in the numerical results and identify the parameters that most effectively control the suppression of bubble nucleation.

We consider the finite-temperature potential
\begin{align}
    V(\phi,T)
    =D(T^2-T_0^2)\phi^2
    -(ET+A)\phi^3
    +\frac{\lambda}{4}\phi^4\,.
    \label{eq:quartic_potential_app}
\end{align}
Introducing the dimensionless parameter
\begin{align}
    \delta (T)
    \equiv \frac{2\lambda D(T^2-T_0^2)}
    {(ET+A)^2}\,,
    \label{eq:delta_app}
\end{align}
using the relation
\begin{equation}
    DT_0^2
    =\frac{1}{2}
    \left(\lambda-\frac{3A}{v}\right)v^2\,,
    \label{eq:DT02_relation_app}
\end{equation}
we can rewrite Eq.~\eqref{eq:delta_app} as
\begin{align}
    \delta(T)
    =\frac{
    2\lambda DT^2
    -\lambda\left(\lambda-\frac{3A}{v}\right)v^2
    }{(ET+A)^2}\,.
    \label{eq:delta_rewrite_app}
\end{align}
The three-dimensional bounce action admits the analytical approximation~\cite{Adams:1993zs}
\begin{align}
    S_3
    =\frac{8\pi(ET+A)}{\lambda^{3/2}}g(\delta)\,,
    \label{eq:S3_analytic_app}
\end{align}
where
\begin{align}
    g(\delta)
    =\frac{8\sqrt{2}}{81}
    (2-\delta)^{-2}\sqrt{\frac{\delta}{2}}
    \left(
    \beta_1\delta+\beta_2\delta^2+\beta_3\delta^3
    \right),
    \label{eq:g_delta_app}
\end{align}
with numerical coefficients $\beta_1=8.2938$, $\beta_2=-5.5330$, and $\beta_3=0.8180$. The corresponding dimensionless thermal bounce action is
\begin{align}
    \frac{S_3}{T}
    =\frac{8\pi}{\lambda^{3/2}}
    \left(E+\frac{A}{T}\right)g(\delta)\,.
    \label{eq:S3T_general_app}
\end{align}

In the low-temperature regime where $T\ll A/E$, the thermal cubic contribution can be neglected in comparison with the tree-level cubic term. Equation~\eqref{eq:S3T_general_app} then reduces to
\begin{align}
    \frac{S_3}{T}
    \simeq
    \frac{8\pi A}{\lambda^{3/2}T}g(\delta),
    \label{eq:S3T_lowT_app}
\end{align}
where 
\begin{align}
    \delta(T)\simeq\delta(x)
    =\frac{
    2\lambda x
    -\lambda\left(\lambda-\frac{3A}{v}\right)v^2
    }{A^2}\,.
    \label{eq:delta_x_app}
\end{align}
and the $ET$ term in the denominator in Eq.~\eqref{eq:delta_rewrite_app} is also dropped. Introducing the parameter $x\equiv DT^2$, the bounce action factorizes as
\begin{align}
    \frac{S_3}{T}
    \simeq
    K\sqrt{D}
    \frac{g(\delta(x))}{\sqrt{x}}\,.
    \label{eq:S3T_factorized_app}
\end{align}
where $K = 8\pi A / \lambda^{3/2}$ is a constant determined entirely by the zero-temperature parameters. 
The parameter $E$ is introduced merely as a small effect to alter the magnitude of $(S_3/T)_{\min}$.

\begin{figure}[t]
	\centering
	\hspace{-4mm}
	\includegraphics[width=0.65\textheight]{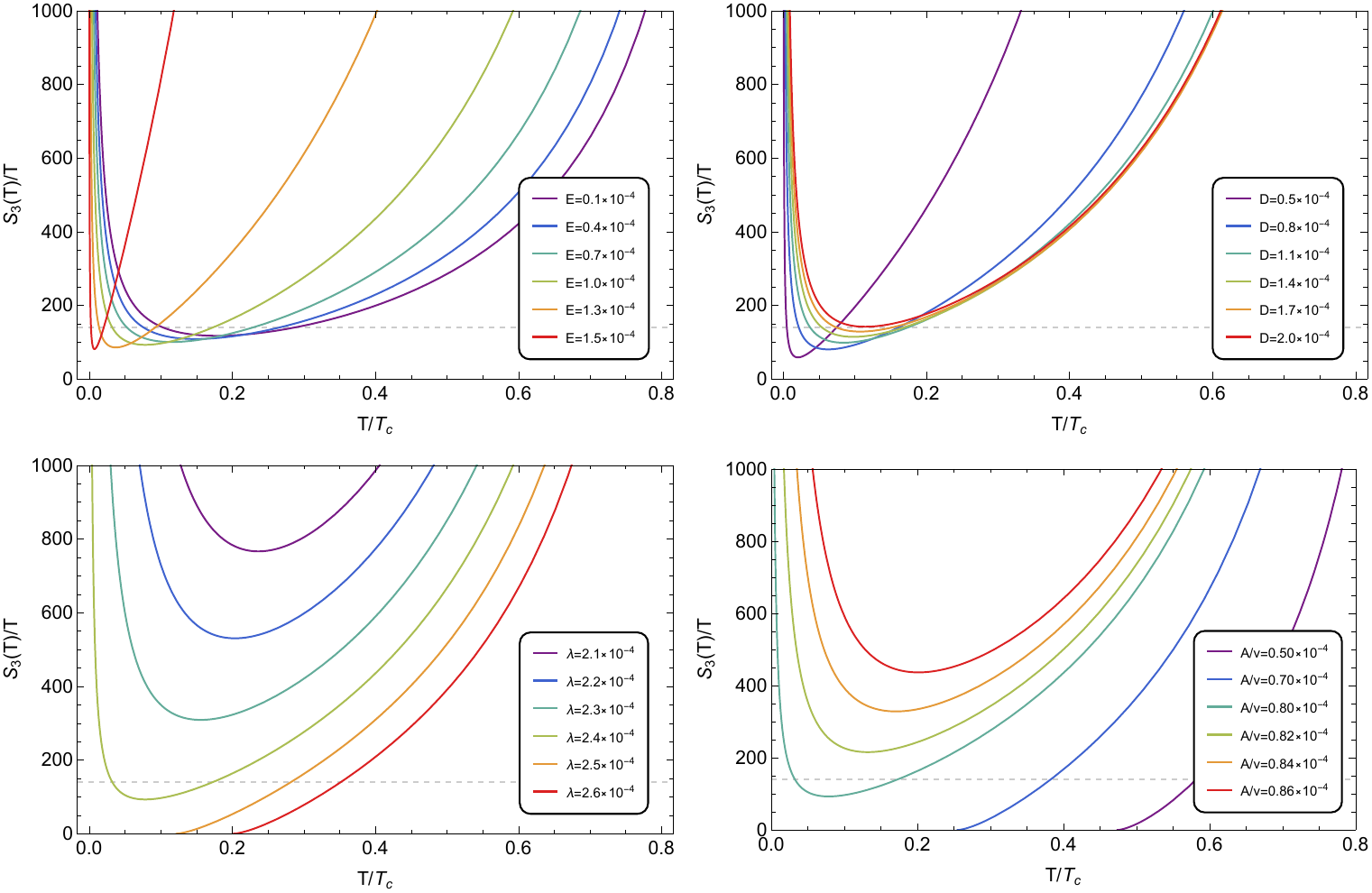}\\
	\vspace{-3mm}
	\caption{Dependence of the bounce action $S_3/T$ on temperature for varying model parameters: $E$ (top left), $D$ (top right), $\lambda$ (bottom left), $A/v$ (bottom right). In each panel, only the labeled parameter is varied while the others are held fixed at a representative benchmark point. The horizontal gray dashed line indicates the typical nucleation threshold $S_3/T \sim 140$.}
	\label{fig:S3T_params}
\end{figure}

As in the main text, we fix the dimensionful scale $v$ and vary the remaining independent dimensionless parameters individually. Fig.~\ref{fig:S3T_params} shows the resulting temperature dependence of $S_3/T$ and the variations in its minimum. 

We now derive the approximate scaling with $D$ and discuss why the dependence on $\lambda$ and $A/v$ is more involved.

\paragraph{Dependence on $D$.}

The minimization condition $\left.d(S_3/T)/dT\right|_{T=T_m}=0$ can be recast as an algebraic equation for $x_m\equiv DT_m^2$,
\begin{equation}
2x_m F'(x_m)-F(x_m)=0,
\end{equation}
where $F(x)\equiv g(\delta(x))$. Assuming that this equation admits a solution corresponding to a minimum, we obtain
\begin{equation}
\left(\frac{S_3}{T}\right)_{\min}
\simeq
K\frac{F(x_m)}{\sqrt{x_m}}\sqrt{D}
=
K\frac{g(\delta(x_m))}{\sqrt{x_m}}\sqrt{D}.
\label{eq:S3Tmin}
\end{equation}

For a given model, the equation determining $x_m$ is independent of $D$, so its solution $x_m$ is also independent of $D$. Consequently, the combination $g(\delta(x_m))/\sqrt{x_m}$ is independent of $D$, while the corresponding minimum temperature scales as $T_m=\sqrt{x_m/D}\propto D^{-1/2}$. We therefore obtain the scaling $(S_3/T)_{\min}\propto\sqrt{D}$.

This scaling is consistent with the numerical results in Fig.~\ref{fig:S3T_params}. For example, increasing $D$ by a factor of four raises $(S_3/T)_{\min}$ from 62 to 142, corresponding to a factor of approximately 2.29, compared with the factor of 2 predicted by the analytical scaling.

\paragraph{Dependence on $\lambda$ and $A/v$.}

The dependence on $\lambda$ and $A/v$ is more intricate. Equation~\eqref{eq:S3T_general_app} contains an explicit prefactor $\lambda^{-3/2}$, which tends to suppress the bounce action as $\lambda$ increases. However, $\lambda$ also enters $\delta(T)$ and therefore changes the temperature dependence of $g(\delta)$. Consequently, the explicit prefactor alone does not determine the scaling of the minimum action with $\lambda$. Similarly, changing $A/v$ modifies both the cubic term in the potential and the dimensionless parameter $\delta(T)$. It therefore affects not only the overall normalization of $S_3/T$, but also the location and value of its minimum. 

The numerical results in Fig.~\ref{fig:S3T_params} show that variations in $\lambda$ and $A/v$ can induce substantially larger changes in $(S_3/T)_{\min}$ than comparable variations in $D$. 
These stronger sensitivities make $\lambda$ and $A/v$ effective control parameters for suppressing bubble nucleation and accessing the ultra-low-nucleation regime. From the figure, we observe that smaller $\lambda$ typically leads to lower nucleation rate. In addition, for the fixed $\lambda$, larger $A/v$ generates a lower nucleation rate. 

\section{Generalized Reheating Temperature with Inhomogeneous Expansion}
\label{app:Treh_derive}

In the standard instantaneous reheating, the released vacuum energy from the phase transition is promptly converted into radiation. Neglecting expansion during reheating, energy conservation gives
\begin{equation}
    a_{\rm reh}^3 \rho_{\rm rad}(T_{\rm reh})
    =
    a_p^3 \left[\rho_{\rm rad}(T_p)+\Delta V(T_p)\right],
\end{equation}
where $T_p$ is the percolation temperature, $T_{\rm reh}$ is the reheating
temperature, $\rho_{\rm rad}(T)=\frac{\pi^2}{30}g_*T^4$, and $\Delta V(T_p)$ is the vacuum-energy difference between
the false and true vacua. Taking $a_{\rm reh}\simeq a_p$ since the instantaneous reheating completes much shorter than one Hubble time and defining
\begin{equation}
    \alpha_p \equiv
    \frac{\Delta V(T_p)}{\rho_{\rm rad}(T_p)},
\end{equation}
one obtains the conventional estimate
\begin{equation}
    T_{\rm reh}\simeq T_p(1+\alpha_p)^{1/4},
    \label{eq:Treh_standard_App}
\end{equation}
where we have assumed that $g_*$ does not change appreciably during reheating. 
We stress that this expression implicitly assumes the background expansion described by a single scale factor throughout the phase transition and that the released vacuum energy is effectively distributed over the entire volume.

In the ultra-supercooled regime, however, bubble collisions may occur
after the onset of vacuum domination, when the expansion rates inside
and outside the bubbles differ significantly. Moreover, the collision
temperature $T_*$ need not coincide with the percolation temperature
$T_p$. The conventional estimate in Eq.~\eqref{eq:Treh_standard_App} may
therefore be inadequate. Below we derive a generalized estimate that
accounts for the non-universal expansion of the false- and true-vacuum
regions, which are denoted by $a_{\rm out}$ and $a_{\rm in}$, respectively. 

Assuming that the radiation
in both regions can be characterized by the background temperature at collision
$T_*$, the total energy at the collision time is approximated by
\be
    E_* ={}
    a_{\rm out}^3(t_*)V_{\rm FV}^{\rm com}
    \left[\rho_{\rm rad}(T_*)+\Delta V(T_*)\right]
    +
    a_{\rm in}^3(t_*)V_{\rm TV}^{\rm com}
    \rho_{\rm rad}(T_*).
    \label{eq:E_collision}
\ee
where $V_{\rm FV}^{\rm com}$ and $V_{\rm TV}^{\rm com}$ denote the comoving
volumes occupied by the false and true vacua, respectively, with $V_{\rm tot}^{\rm com} = V_{\rm FV}^{\rm com} +V_{\rm TV}^{\rm com}$.
Here, the vacuum-energy contribution is included only in the false-vacuum
regions, whereas the true-vacuum regions contain radiation.

After bubble collisions and rapid thermalization, we assume that the
system is filled by the true vacuum and that the resulting energy is
converted into radiation. The energy at reheating is then approximated
by
\begin{equation}
    E_{\rm reh}
    =
    a_{\rm in}^3(t_{\rm reh})V_{\rm tot}^{\rm com}
    \rho_{\rm rad}(T_{\rm reh}).
    \label{eq:E_reheating}
\end{equation}
Neglecting expansion during the short reheating stage,
$a_{\rm in}(t_{\rm reh})\simeq a_{\rm in}(t_*)$, and equating
$E_*=E_{\rm reh}$ yields
\begin{align}
    \rho_{\rm rad}(T_{\rm reh}) ={}&
    \left(\frac{a_{\rm out}}{a_{\rm in}}\right)_*^3
    \frac{V_{\rm FV}^{\rm com}}{V_{\rm tot}^{\rm com}}
    \left[\rho_{\rm rad}(T_*)+\Delta V(T_*)\right]
    \nonumber\\
    &+
    \frac{V_{\rm TV}^{\rm com}}{V_{\rm tot}^{\rm com}}
    \rho_{\rm rad}(T_*).
    \label{eq:rho_reh_general}
\end{align}

Recall that the comoving false-vacuum volume fraction is
\begin{equation}
    \bar{\mathcal V}_f(T_*)
    \equiv
    \frac{V_{\rm FV}^{\rm com}}{V_{\rm tot}^{\rm com}}
    =e^{-I(T_*)},
    \label{eq:Vfbar_reh}
\end{equation}
Consequently,
$V_{\rm TV}^{\rm com}/V_{\rm tot}^{\rm com}=1-e^{-I(T_*)}$.
Defining
\begin{equation}
    \alpha_* \equiv
    \frac{\Delta V(T_*)}{\rho_{\rm rad}(T_*)},
\end{equation}
and using $\rho_{\rm rad}\propto T^4$, we obtain the generalized reheating
temperature
\begin{equation}
    \label{eq:Treh_inh}
    T_{\rm reh}^{\rm inh}
    =
    T_*
    \left[
    \left(\frac{a_{\rm out}}{a_{\rm in}}\right)_*^3
    e^{-I(T_*)}(1+\alpha_*)
    +1-e^{-I(T_*)}
    \right]^{1/4}
\end{equation}
The factor $(a_{\rm out}/a_{\rm in})_*^3$ accounts for the relative
physical-volume weighting of the false- and true-vacuum regions, while
$e^{-I(T_*)}$ specifies the false-vacuum fraction in comoving coordinates.

In the limit of homogeneous expansion, with a single scale factor such that $(a_{\rm out}/a_{\rm in})_*=1$, Eq.~\eqref{eq:Treh_inh} becomes
\begin{equation}
    T_{\rm reh}^{\rm inh}
    =
    T_*\left[1+e^{-I(T_*)}\alpha_*\right]^{1/4}.
\end{equation}
However, homogeneous expansion alone is insufficient to recover the standard result, Eq.~\eqref{eq:Treh_standard_App}, which additionally assumes that the false-vacuum volume fraction remains close to unity when the released vacuum energy is evaluated, i.e., $I(T_*)\ll1$.

\bibliographystyle{JHEP}
\bibliography{SupercoolingPT}

@article{Kuzmin:1985mm,
    author = "Kuzmin, V. A. and Rubakov, V. A. and Shaposhnikov, M. E.",
    title = "{On the Anomalous Electroweak Baryon Number Nonconservation in the Early Universe}",
    reportNumber = "IC/85/8",
    doi = "10.1016/0370-2693(85)91028-7",
    journal = "Phys. Lett. B",
    volume = "155",
    pages = "36",
    year = "1985"
}

@article{Cohen:1993nk,
    author = "Cohen, Andrew G. and Kaplan, D. B. and Nelson, A. E.",
    title = "{Progress in electroweak baryogenesis}",
    eprint = "hep-ph/9302210",
    archivePrefix = "arXiv",
    reportNumber = "UCSD-PTH-93-02, BUHEP-93-4",
    doi = "10.1146/annurev.ns.43.120193.000331",
    journal = "Ann. Rev. Nucl. Part. Sci.",
    volume = "43",
    pages = "27--70",
    year = "1993"
}

@article{Rubakov:1996vz,
    author = "Rubakov, V. A. and Shaposhnikov, M. E.",
    title = "{Electroweak baryon number nonconservation in the early universe and in high-energy collisions}",
    eprint = "hep-ph/9603208",
    archivePrefix = "arXiv",
    reportNumber = "CERN-TH-96-13, INR-0913-96",
    doi = "10.1070/PU1996v039n05ABEH000145",
    journal = "Usp. Fiz. Nauk",
    volume = "166",
    pages = "493--537",
    year = "1996"
}

@article{Morrissey:2012db,
    author = "Morrissey, David E. and Ramsey-Musolf, Michael J.",
    title = "{Electroweak baryogenesis}",
    eprint = "1206.2942",
    archivePrefix = "arXiv",
    primaryClass = "hep-ph",
    reportNumber = "NPAC-12-08",
    doi = "10.1088/1367-2630/14/12/125003",
    journal = "New J. Phys.",
    volume = "14",
    pages = "125003",
    year = "2012"
}

@article{Zeldovich:1974uw,
    author = "Zeldovich, Ya. B. and Kobzarev, I. Yu. and Okun, L. B.",
    title = "{Cosmological Consequences of the Spontaneous Breakdown of Discrete Symmetry}",
    reportNumber = "SLAC-TRANS-0165, IPM-MOSCOW-15",
    journal = "Zh. Eksp. Teor. Fiz.",
    volume = "67",
    pages = "3--11",
    year = "1974"
}

@article{Kibble:1976sj,
    author = "Kibble, T. W. B.",
    title = "{Topology of Cosmic Domains and Strings}",
    reportNumber = "ICTP/75/5",
    doi = "10.1088/0305-4470/9/8/029",
    journal = "J. Phys. A",
    volume = "9",
    pages = "1387--1398",
    year = "1976"
}

@article{Digal:1995vd,
    author = "Digal, Sanatan and Srivastava, Ajit M.",
    title = "{Formation of topological defects with explicit symmetry breaking}",
    eprint = "hep-ph/9509263",
    archivePrefix = "arXiv",
    reportNumber = "IP-BBSR-95-83",
    doi = "10.1103/PhysRevLett.76.583",
    journal = "Phys. Rev. Lett.",
    volume = "76",
    pages = "583--586",
    year = "1996"
}

@article{Caldwell:2022qsj,
    author = "Caldwell, Robert and others",
    title = "{Detection of early-universe gravitational-wave signatures and fundamental physics}",
    eprint = "2203.07972",
    archivePrefix = "arXiv",
    primaryClass = "gr-qc",
    doi = "10.1007/s10714-022-03027-x",
    journal = "Gen. Rel. Grav.",
    volume = "54",
    number = "12",
    pages = "156",
    year = "2022"
}

@article{Wei:2024qpy,
    author = "Wei, Dongdong and Chen, Haibin and Fan, Qiqi and Jiang, Yun",
    title = "{Cosmological first-order phase transitions without bubbles}",
    eprint = "2401.08801",
    archivePrefix = "arXiv",
    primaryClass = "hep-ph",
    month = "1",
    year = "2024"
}

@article{Kosowsky:1992rz,
    author = "Kosowsky, Arthur and Turner, Michael S. and Watkins, Richard",
    title = "{Gravitational waves from first order cosmological phase transitions}",
    reportNumber = "FERMILAB-PUB-91-333-A-REV, FERMILAB-PUB-91-333-A",
    doi = "10.1103/PhysRevLett.69.2026",
    journal = "Phys. Rev. Lett.",
    volume = "69",
    pages = "2026--2029",
    year = "1992"
}

@article{Caprini:2015zlo,
    author = "Caprini, Chiara and others",
    title = "{Science with the space-based interferometer eLISA. II: Gravitational waves from cosmological phase transitions}",
    eprint = "1512.06239",
    archivePrefix = "arXiv",
    primaryClass = "astro-ph.CO",
    reportNumber = "DESY-15-246",
    doi = "10.1088/1475-7516/2016/04/001",
    journal = "JCAP",
    volume = "04",
    pages = "001",
    year = "2016"
}

@article{Ruan:2018tsw,
    author = "Ruan, Wen-Hong and Guo, Zong-Kuan and Cai, Rong-Gen and Zhang, Yuan-Zhong",
    title = "{Taiji program: Gravitational-wave sources}",
    eprint = "1807.09495",
    archivePrefix = "arXiv",
    primaryClass = "gr-qc",
    doi = "10.1142/S0217751X2050075X",
    journal = "Int. J. Mod. Phys. A",
    volume = "35",
    number = "17",
    pages = "2050075",
    year = "2020"
}

@article{Caprini:2019egz,
    author = "Caprini, Chiara and others",
    title = "{Detecting gravitational waves from cosmological phase transitions with LISA: an update}",
    eprint = "1910.13125",
    archivePrefix = "arXiv",
    primaryClass = "astro-ph.CO",
    reportNumber = "DESY-19-159, IPPP/19/27, HIP-2019-14/TH, MITP/19-066, IFT-UAM/CSIC-19-139",
    doi = "10.1088/1475-7516/2020/03/024",
    journal = "JCAP",
    volume = "03",
    pages = "024",
    year = "2020"
}

@article{Liang:2021bde,
    author = "Liang, Zheng-Cheng and Hu, Yi-Ming and Jiang, Yun and Cheng, Jun and Zhang, Jian-dong and Mei, Jianwei",
    title = "{Science with the TianQin Observatory: Preliminary results on stochastic gravitational-wave background}",
    eprint = "2107.08643",
    archivePrefix = "arXiv",
    primaryClass = "astro-ph.CO",
    doi = "10.1103/PhysRevD.105.022001",
    journal = "Phys. Rev. D",
    volume = "105",
    number = "2",
    pages = "022001",
    year = "2022"
}

@article{NANOGrav:2023hvm,
    author = "Afzal, Adeela and others",
    collaboration = "NANOGrav",
    title = "{The NANOGrav 15 yr Data Set: Search for Signals from New Physics}",
    eprint = "2306.16219",
    archivePrefix = "arXiv",
    primaryClass = "astro-ph.HE",
    reportNumber = "FERMILAB-PUB-23-589-T",
    doi = "10.3847/2041-8213/acdc91",
    journal = "Astrophys. J. Lett.",
    volume = "951",
    number = "1",
    pages = "L11",
    year = "2023",
    note = "[Erratum: Astrophys.J.Lett. 971, L27 (2024), Erratum: Astrophys.J. 971, L27 (2024)]"
}

@article{Caprini:2024hue,
    author = "Caprini, Chiara and Jinno, Ryusuke and Lewicki, Marek and Madge, Eric and Merchand, Marco and Nardini, Germano and Pieroni, Mauro and Roper Pol, Alberto and Vaskonen, Ville",
    collaboration = "LISA Cosmology Working Group",
    title = "{Gravitational waves from first-order phase transitions in LISA: reconstruction pipeline and physics interpretation}",
    eprint = "2403.03723",
    archivePrefix = "arXiv",
    primaryClass = "astro-ph.CO",
    reportNumber = "LISA-COSWG-24-01, CERN-TH-2024-029",
    doi = "10.1088/1475-7516/2024/10/020",
    journal = "JCAP",
    volume = "10",
    pages = "020",
    year = "2024"
}

@article{Xu:2023wog,
    author = "Xu, Heng and others",
    title = "{Searching for the Nano-Hertz Stochastic Gravitational Wave Background with the Chinese Pulsar Timing Array Data Release I}",
    eprint = "2306.16216",
    archivePrefix = "arXiv",
    primaryClass = "astro-ph.HE",
    doi = "10.1088/1674-4527/acdfa5",
    journal = "Res. Astron. Astrophys.",
    volume = "23",
    number = "7",
    pages = "075024",
    year = "2023"
}

@article{EPTA:2023fyk,
    author = "Antoniadis, J. and others",
    collaboration = "EPTA, InPTA:",
    title = "{The second data release from the European Pulsar Timing Array - III. Search for gravitational wave signals}",
    eprint = "2306.16214",
    archivePrefix = "arXiv",
    primaryClass = "astro-ph.HE",
    doi = "10.1051/0004-6361/202346844",
    journal = "Astron. Astrophys.",
    volume = "678",
    pages = "A50",
    year = "2023"
}

@article{Reardon:2023gzh,
    author = "Reardon, Daniel J. and others",
    title = "{Search for an Isotropic Gravitational-wave Background with the Parkes Pulsar Timing Array}",
    eprint = "2306.16215",
    archivePrefix = "arXiv",
    primaryClass = "astro-ph.HE",
    doi = "10.3847/2041-8213/acdd02",
    journal = "Astrophys. J. Lett.",
    volume = "951",
    number = "1",
    pages = "L6",
    year = "2023"
}

@article{Kurup:2017dzf,
    author = "Kurup, Gowri and Perelstein, Maxim",
    title = "{Dynamics of Electroweak Phase Transition In Singlet-Scalar Extension of the Standard Model}",
    eprint = "1704.03381",
    archivePrefix = "arXiv",
    primaryClass = "hep-ph",
    doi = "10.1103/PhysRevD.96.015036",
    journal = "Phys. Rev. D",
    volume = "96",
    number = "1",
    pages = "015036",
    year = "2017"
}

@article{Turner:1992tz,
    author = "Turner, Michael S. and Weinberg, Erick J. and Widrow, Lawrence M.",
    title = "{Bubble nucleation in first order inflation and other cosmological phase transitions}",
    reportNumber = "FERMILAB-PUB-91-334-A, CU-TP-558, IASSNS-HEP-92-21",
    doi = "10.1103/PhysRevD.46.2384",
    journal = "Phys. Rev. D",
    volume = "46",
    pages = "2384--2403",
    year = "1992"
}

@article{Ellis:2018mja,
    author = "Ellis, John and Lewicki, Marek and No, Jos{\'e} Miguel",
    title = "{On the Maximal Strength of a First-Order Electroweak Phase Transition and its Gravitational Wave Signal}",
    eprint = "1809.08242",
    archivePrefix = "arXiv",
    primaryClass = "hep-ph",
    reportNumber = "KCL-PH-TH/2018-46, CERN-TH/2018-197, IFT-UAM/CSIC-18-94, CERN-TH-2018-197",
    doi = "10.1088/1475-7516/2019/04/003",
    journal = "JCAP",
    volume = "04",
    pages = "003",
    year = "2019"
}

@article{Kozaczuk:2019pet,
    author = "Kozaczuk, Jonathan and Ramsey-Musolf, Michael J. and Shelton, Jessie",
    title = "{Exotic Higgs boson decays and the electroweak phase transition}",
    eprint = "1911.10210",
    archivePrefix = "arXiv",
    primaryClass = "hep-ph",
    reportNumber = "ACFI T19-10",
    doi = "10.1103/PhysRevD.101.115035",
    journal = "Phys. Rev. D",
    volume = "101",
    number = "11",
    pages = "115035",
    year = "2020"
}

@article{Baum:2020vfl,
    author = "Baum, Sebastian and Carena, Marcela and Shah, Nausheen R. and Wagner, Carlos E. M. and Wang, Yikun",
    title = "{Nucleation is more than critical: A case study of the electroweak phase transition in the NMSSM}",
    eprint = "2009.10743",
    archivePrefix = "arXiv",
    primaryClass = "hep-ph",
    reportNumber = "FERMILAB-PUB-20-490-T, EFI-20-18, WSU-HEP-2004",
    doi = "10.1007/JHEP03(2021)055",
    journal = "JHEP",
    volume = "03",
    pages = "055",
    year = "2021"
}

@article{Biekotter:2021ysx,
    author = {Biek{\"o}tter, Thomas and Heinemeyer, Sven and No, Jos{\'e} Miguel and Olea, Mar{\'\i}a Olalla and Weiglein, Georg},
    title = "{Fate of electroweak symmetry in the early Universe: Non-restoration and trapped vacua in the N2HDM}",
    eprint = "2103.12707",
    archivePrefix = "arXiv",
    primaryClass = "hep-ph",
    reportNumber = "DESY-21-034, IFT-UAM/CSIC-21-018",
    doi = "10.1088/1475-7516/2021/06/018",
    journal = "JCAP",
    volume = "06",
    pages = "018",
    year = "2021"
}

@article{Biekotter:2022kgf,
    author = {Biek{\"o}tter, Thomas and Heinemeyer, Sven and No, Jos{\'e} Miguel and Olea-Romacho, Mar{\'\i}a Olalla and Weiglein, Georg},
    title = "{The trap in the early Universe: impact on the interplay between gravitational waves and LHC physics in the 2HDM}",
    eprint = "2208.14466",
    archivePrefix = "arXiv",
    primaryClass = "hep-ph",
    reportNumber = "DESY-22-127, IFT--UAM/CSIC--22-015",
    doi = "10.1088/1475-7516/2023/03/031",
    journal = "JCAP",
    volume = "03",
    pages = "031",
    year = "2023"
}

@article{Chen:2025ksr,
    author = "Chen, Haibin and Jiang, Yun",
    title = "{A Comprehensive Framework for Electroweak Phase Transitions: Thermal History and Dynamics from Bubble Nucleation to Percolation}",
    eprint = "2503.00421",
    archivePrefix = "arXiv",
    primaryClass = "hep-ph",
    month = "3",
    year = "2025"
}

@article{Guth:1982pn,
    author = "Guth, Alan H. and Weinberg, Erick J.",
    title = "{Could the Universe Have Recovered from a Slow First Order Phase Transition?}",
    reportNumber = "MIT-CTP-950",
    doi = "10.1016/0550-3213(83)90307-3",
    journal = "Nucl. Phys. B",
    volume = "212",
    pages = "321--364",
    year = "1983"
}

@article{Athron:2022mmm,
    author = "Athron, Peter and Bal{\'a}zs, Csaba and Morris, Lachlan",
    title = "{Supercool subtleties of cosmological phase transitions}",
    eprint = "2212.07559",
    archivePrefix = "arXiv",
    primaryClass = "hep-ph",
    doi = "10.1088/1475-7516/2023/03/006",
    journal = "JCAP",
    volume = "03",
    pages = "006",
    year = "2023"
}

@article{An:2026hiq,
    author = "An, Haipeng and Li, Tingyu and Yang, Chen",
    title = "{Gravitational waves and primordial black holes produced by dark meta stable vacuum decay}",
    eprint = "2601.14366",
    archivePrefix = "arXiv",
    primaryClass = "hep-ph",
    doi = "10.1007/JHEP08(2026)087",
    journal = "JHEP",
    volume = "08",
    pages = "087",
    year = "2026"
}

@article{An:2026ghw,
    author = "An, Haipeng and Li, Tingyu",
    title = "{A New Origin of the Big Bang from Dark-Sector-Induced Vacuum Decay and Its Gravitational-Wave Signal}",
    eprint = "2606.06587",
    archivePrefix = "arXiv",
    primaryClass = "hep-ph",
    month = "6",
    year = "2026"
}

@article{Athron:2023mer,
    author = "Athron, Peter and Fowlie, Andrew and Lu, Chih-Ting and Morris, Lachlan and Wu, Lei and Wu, Yongcheng and Xu, Zhongxiu",
    title = "{Can Supercooled Phase Transitions Explain the Gravitational Wave Background Observed by Pulsar Timing Arrays?}",
    eprint = "2306.17239",
    archivePrefix = "arXiv",
    primaryClass = "hep-ph",
    doi = "10.1103/PhysRevLett.132.221001",
    journal = "Phys. Rev. Lett.",
    volume = "132",
    number = "22",
    pages = "221001",
    year = "2024"
}

@article{Li:2025nja,
    author = "Li, Jinzheng and Nath, Pran",
    title = "{Supercooled phase transitions: Why thermal history of hidden sector matters in analysis of pulsar timing array signals}",
    eprint = "2501.14986",
    archivePrefix = "arXiv",
    primaryClass = "hep-ph",
    doi = "10.1103/79cb-rssl",
    journal = "Phys. Rev. D",
    volume = "111",
    number = "12",
    pages = "123007",
    year = "2025"
}

@article{Leitao:2015fmj,
    author = "Leitao, Leonardo and Megevand, Ariel",
    title = "{Gravitational waves from a very strong electroweak phase transition}",
    eprint = "1512.08962",
    archivePrefix = "arXiv",
    primaryClass = "astro-ph.CO",
    doi = "10.1088/1475-7516/2016/05/037",
    journal = "JCAP",
    volume = "05",
    pages = "037",
    year = "2016"
}

@article{Megevand:2016lpr,
    author = "Megevand, Ariel and Ramirez, Santiago",
    title = "{Bubble nucleation and growth in very strong cosmological phase transitions}",
    eprint = "1611.05853",
    archivePrefix = "arXiv",
    primaryClass = "astro-ph.CO",
    doi = "10.1016/j.nuclphysb.2017.03.009",
    journal = "Nucl. Phys. B",
    volume = "919",
    pages = "74--109",
    year = "2017"
}

@article{Cai:2017tmh,
    author = "Cai, Rong-Gen and Sasaki, Misao and Wang, Shao-Jiang",
    title = "{The gravitational waves from the first-order phase transition with a dimension-six operator}",
    eprint = "1707.03001",
    archivePrefix = "arXiv",
    primaryClass = "astro-ph.CO",
    reportNumber = "YITP-17-67",
    doi = "10.1088/1475-7516/2017/08/004",
    journal = "JCAP",
    volume = "08",
    pages = "004",
    year = "2017"
}

@article{Baratella:2018pxi,
    author = "Baratella, Pietro and Pomarol, Alex and Rompineve, Fabrizio",
    title = "{The Supercooled Universe}",
    eprint = "1812.06996",
    archivePrefix = "arXiv",
    primaryClass = "hep-ph",
    doi = "10.1007/JHEP03(2019)100",
    journal = "JHEP",
    volume = "03",
    pages = "100",
    year = "2019"
}

@phdthesis{Schmitt:2025uap,
    author = "Schmitt, Daniel",
    title = "{Gravitational wave probes of new physics : echoes from a supercooled universe}",
    doi = "10.21248/gups.94987",
    school = "University Library J. C. Senckenberg, Goethe U., Frankfurt (main), Institute for Theoretical Physics, Goethe University Frankfurt",
    year = "2025"
}

@article{Ellis:2019oqb,
    author = "Ellis, John and Lewicki, Marek and No, Jos{\'e} Miguel and Vaskonen, Ville",
    title = "{Gravitational wave energy budget in strongly supercooled phase transitions}",
    eprint = "1903.09642",
    archivePrefix = "arXiv",
    primaryClass = "hep-ph",
    reportNumber = "KCL-PH-TH/2019-32, CERN-TH-2019-032, IFT-UAM/CSIC-19-32",
    doi = "10.1088/1475-7516/2019/06/024",
    journal = "JCAP",
    volume = "06",
    pages = "024",
    year = "2019"
}

@article{Wang:2020jrd,
    author = "Wang, Xiao and Huang, Fa Peng and Zhang, Xinmin",
    title = "{Phase transition dynamics and gravitational wave spectra of strong first-order phase transition in supercooled universe}",
    eprint = "2003.08892",
    archivePrefix = "arXiv",
    primaryClass = "hep-ph",
    doi = "10.1088/1475-7516/2020/05/045",
    journal = "JCAP",
    volume = "05",
    pages = "045",
    year = "2020"
}

@article{Lewicki:2020jiv,
    author = "Lewicki, Marek and Vaskonen, Ville",
    title = "{Gravitational wave spectra from strongly supercooled phase transitions}",
    eprint = "2007.04967",
    archivePrefix = "arXiv",
    primaryClass = "astro-ph.CO",
    reportNumber = "KCL-PH-TH/2020-36",
    doi = "10.1140/epjc/s10052-020-08589-1",
    journal = "Eur. Phys. J. C",
    volume = "80",
    number = "11",
    pages = "1003",
    year = "2020"
}

@article{Lewicki:2025hxg,
    author = "Lewicki, Marek and Vaskonen, Ville",
    title = "{Impact of cosmic expansion on gravitational wave spectra from strongly supercooled first-order phase transitions}",
    eprint = "2511.15687",
    archivePrefix = "arXiv",
    primaryClass = "astro-ph.CO",
    month = "11",
    year = "2025"
}

@article{Ellis:2020nnr,
    author = "Ellis, John and Lewicki, Marek and Vaskonen, Ville",
    title = "{Updated predictions for gravitational waves produced in a strongly supercooled phase transition}",
    eprint = "2007.15586",
    archivePrefix = "arXiv",
    primaryClass = "astro-ph.CO",
    reportNumber = "KCL-PH-TH/2020-40, CERN-TH-2020-129",
    doi = "10.1088/1475-7516/2020/11/020",
    journal = "JCAP",
    volume = "11",
    pages = "020",
    year = "2020"
}

@article{Freese:2022qrl,
    author = "Freese, Katherine and Winkler, Martin Wolfgang",
    title = "{Have pulsar timing arrays detected the hot big bang: Gravitational waves from strong first order phase transitions in the early Universe}",
    eprint = "2208.03330",
    archivePrefix = "arXiv",
    primaryClass = "astro-ph.CO",
    reportNumber = "UTTG 11-2022, NORDITA 2022-056",
    doi = "10.1103/PhysRevD.106.103523",
    journal = "Phys. Rev. D",
    volume = "106",
    number = "10",
    pages = "103523",
    year = "2022"
}

@article{Levi:2022bzt,
    author = "Levi, Noam and Opferkuch, Toby and Redigolo, Diego",
    title = "{The supercooling window at weak and strong coupling}",
    eprint = "2212.08085",
    archivePrefix = "arXiv",
    primaryClass = "hep-ph",
    doi = "10.1007/JHEP02(2023)125",
    journal = "JHEP",
    volume = "02",
    pages = "125",
    year = "2023"
}

@article{Sagunski:2023ynd,
    author = "Sagunski, Laura and Schicho, Philipp and Schmitt, Daniel",
    title = "{Supercool exit: Gravitational waves from QCD-triggered conformal symmetry breaking}",
    eprint = "2303.02450",
    archivePrefix = "arXiv",
    primaryClass = "hep-ph",
    doi = "10.1103/PhysRevD.107.123512",
    journal = "Phys. Rev. D",
    volume = "107",
    number = "12",
    pages = "123512",
    year = "2023"
}

@article{Madge:2023dxc,
    author = "Madge, Eric and Morgante, Enrico and Puchades-Ib{\'a}{\~n}ez, Cristina and Ramberg, Nicklas and Ratzinger, Wolfram and Schenk, Sebastian and Schwaller, Pedro",
    title = "{Primordial gravitational waves in the nano-Hertz regime and PTA data {\textemdash} towards solving the GW inverse problem}",
    eprint = "2306.14856",
    archivePrefix = "arXiv",
    primaryClass = "hep-ph",
    reportNumber = "MITP-23-029",
    doi = "10.1007/JHEP10(2023)171",
    journal = "JHEP",
    volume = "10",
    pages = "171",
    year = "2023"
}

@article{Gonstal:2025qky,
    author = "Gonstal, Adam and Lewicki, Marek and Swiezewska, Bogumila",
    title = "{Reconstructing early universe evolution with gravitational waves from supercooled phase transitions}",
    eprint = "2502.18436",
    archivePrefix = "arXiv",
    primaryClass = "gr-qc",
    doi = "10.1007/JHEP08(2025)039",
    journal = "JHEP",
    volume = "08",
    pages = "039",
    year = "2025"
}

@article{Konstandin:2011dr,
    author = "Konstandin, Thomas and Servant, Geraldine",
    title = "{Cosmological Consequences of Nearly Conformal Dynamics at the TeV scale}",
    eprint = "1104.4791",
    archivePrefix = "arXiv",
    primaryClass = "hep-ph",
    doi = "10.1088/1475-7516/2011/12/009",
    journal = "JCAP",
    volume = "12",
    pages = "009",
    year = "2011"
}

@article{Marzo:2018nov,
    author = "Marzo, Carlo and Marzola, Luca and Vaskonen, Ville",
    title = "{Phase transition and vacuum stability in the classically conformal B{\textendash}L model}",
    eprint = "1811.11169",
    archivePrefix = "arXiv",
    primaryClass = "hep-ph",
    reportNumber = "KCL-PH-TH/2018-68",
    doi = "10.1140/epjc/s10052-019-7076-x",
    journal = "Eur. Phys. J. C",
    volume = "79",
    number = "7",
    pages = "601",
    year = "2019"
}

@article{Guth:1981uk,
    author = "Guth, Alan H. and Weinberg, Erick J.",
    title = "{Cosmological Consequences of a First Order Phase Transition in the SU(5) Grand Unified Model}",
    reportNumber = "CU-TP-183",
    doi = "10.1103/PhysRevD.23.876",
    journal = "Phys. Rev. D",
    volume = "23",
    pages = "876",
    year = "1981"
}

@article{Coleman:1977py,
    author = "Coleman, Sidney R.",
    title = "{The Fate of the False Vacuum. 1. Semiclassical Theory}",
    reportNumber = "HUTP-77-A004",
    doi = "10.1103/PhysRevD.15.2929",
    journal = "Phys. Rev. D",
    volume = "15",
    pages = "2929--2936",
    year = "1977",
    note = "[Erratum: Phys.Rev.D 16, 1248 (1977)]"
}

@article{Linde:1981zj,
    author = "Linde, Andrei D.",
    title = "{Decay of the False Vacuum at Finite Temperature}",
    reportNumber = "LEBEDEV-81-265",
    doi = "10.1016/0550-3213(83)90072-X",
    journal = "Nucl. Phys. B",
    volume = "216",
    pages = "421",
    year = "1983",
    note = "[Erratum: Nucl.Phys.B 223, 544 (1983)]"
}

@article{Wainwright:2011kj,
    author = "Wainwright, Carroll L.",
    title = "{CosmoTransitions: Computing Cosmological Phase Transition Temperatures and Bubble Profiles with Multiple Fields}",
    eprint = "1109.4189",
    archivePrefix = "arXiv",
    primaryClass = "hep-ph",
    doi = "10.1016/j.cpc.2012.04.004",
    journal = "Comput. Phys. Commun.",
    volume = "183",
    pages = "2006--2013",
    year = "2012"
}

@article{Rintoul:1997tze,
    author = "Rintoul, M. D. and Torquato, S.",
    title = "{Precise determination of the critical threshold and exponents in a three-dimensional continuum percolation model}",
    doi = "10.1088/0305-4470/30/16/005",
    journal = "J. Phys. A",
    volume = "30",
    number = "16",
    pages = "L585",
    year = "1997"
}

@article{lorenz2001precise,
  title={Precise determination of the critical percolation threshold for the three-dimensional “Swiss cheese” model using a growth algorithm},
  author={Lorenz, Christian D and Ziff, Robert M},
  journal={The Journal of Chemical Physics},
  volume={114},
  number={8},
  pages={3659--3661},
  year={2001},
  publisher={AIP Publishing},
  doi={10.1063/1.1338506}
}

@article{lin2018continuum,
  title={Continuum percolation of porous media via random packing of overlapping cube-like particles},
  author={Lin, Jianjun and Chen, Huisu},
  journal={Theoretical and Applied Mechanics Letters},
  volume={8},
  number={5},
  pages={299--303},
  year={2018},
  publisher={Elsevier},
  doi={10.1016/j.taml.2018.05.007}
}

@article{li2020numerical,
  title={Numerical study for the percolation threshold and transport properties of porous composites comprising non-centrosymmetrical superovoidal pores},
  author={Li, Mingqi and Chen, Huisu and Lin, Jianjun},
  journal={Computer Methods in Applied Mechanics and Engineering},
  volume={361},
  pages={112815},
  year={2020},
  publisher={Elsevier},
  doi={10.1016/j.cma.2019.112815}
}

@article{Guth:1979bh,
    author = "Guth, Alan H. and Tye, S. H. H.",
    title = "{Phase Transitions and Magnetic Monopole Production in the Very Early Universe}",
    reportNumber = "SLAC-PUB-2448, CLNS-79-441",
    doi = "10.1103/PhysRevLett.44.631",
    journal = "Phys. Rev. Lett.",
    volume = "44",
    pages = "631",
    year = "1980",
    note = "[Erratum: Phys.Rev.Lett. 44, 963 (1980)]"
}

@article{Arnold:1992rz,
    author = "Arnold, Peter Brockway and Espinosa, Olivier",
    title = "{The Effective potential and first order phase transitions: Beyond leading-order}",
    eprint = "hep-ph/9212235",
    archivePrefix = "arXiv",
    reportNumber = "UW-PT-92-18, USM-TH-60",
    doi = "10.1103/PhysRevD.47.3546",
    journal = "Phys. Rev. D",
    volume = "47",
    pages = "3546",
    year = "1993",
    note = "[Erratum: Phys.Rev.D 50, 6662 (1994)]"
}

@phdthesis{Weinberg:1973am,
    author = "Weinberg, Erick J.",
    title = "{Radiative corrections as the origin of spontaneous symmetry breaking}",
    eprint = "hep-th/0507214",
    archivePrefix = "arXiv",
    school = "Harvard U.",
    year = "1973"
}

@article{Curtin:2014jma,
    author = "Curtin, David and Meade, Patrick and Yu, Chiu-Tien",
    title = "{Testing Electroweak Baryogenesis with Future Colliders}",
    eprint = "1409.0005",
    archivePrefix = "arXiv",
    primaryClass = "hep-ph",
    reportNumber = "YITP-SB-14-33",
    doi = "10.1007/JHEP11(2014)127",
    journal = "JHEP",
    volume = "11",
    pages = "127",
    year = "2014"
}

@article{Martin:2014bca,
    author = "Martin, Stephen P.",
    title = "{Taming the Goldstone contributions to the effective potential}",
    eprint = "1406.2355",
    archivePrefix = "arXiv",
    primaryClass = "hep-ph",
    reportNumber = "FERMILAB-PUB-14-361-T",
    doi = "10.1103/PhysRevD.90.016013",
    journal = "Phys. Rev. D",
    volume = "90",
    number = "1",
    pages = "016013",
    year = "2014"
}

@article{Athron:2023xlk,
    author = "Athron, Peter and Bal{\'a}zs, Csaba and Fowlie, Andrew and Morris, Lachlan and Wu, Lei",
    title = "{Cosmological phase transitions: From perturbative particle physics to gravitational waves}",
    eprint = "2305.02357",
    archivePrefix = "arXiv",
    primaryClass = "hep-ph",
    doi = "10.1016/j.ppnp.2023.104094",
    journal = "Prog. Part. Nucl. Phys.",
    volume = "135",
    pages = "104094",
    year = "2024"
}

@article{Eichhorn:2020upj,
    author = "Eichhorn, Astrid and Lumma, Johannes and Pawlowski, Jan M. and Reichert, Manuel and Yamada, Masatoshi",
    title = "{Universal gravitational-wave signatures from heavy new physics in the electroweak sector}",
    eprint = "2010.00017",
    archivePrefix = "arXiv",
    primaryClass = "hep-ph",
    doi = "10.1088/1475-7516/2021/05/006",
    journal = "JCAP",
    volume = "05",
    pages = "006",
    year = "2021"
}

@article{Adams:1993zs,
    author = "Adams, Fred C.",
    title = "{General solutions for tunneling of scalar fields with quartic potentials}",
    eprint = "hep-ph/9302321",
    archivePrefix = "arXiv",
    reportNumber = "UM-AC-93-4",
    doi = "10.1103/PhysRevD.48.2800",
    journal = "Phys. Rev. D",
    volume = "48",
    pages = "2800--2805",
    year = "1993"
}

@article{Linde:1991sk,
    author = "Linde, Andrei D.",
    title = "{Hard art of the universe creation (stochastic approach to tunneling and baby universe formation)}",
    eprint = "hep-th/9110037",
    archivePrefix = "arXiv",
    reportNumber = "SU-ITP-900",
    doi = "10.1016/0550-3213(92)90326-7",
    journal = "Nucl. Phys. B",
    volume = "372",
    pages = "421--442",
    year = "1992"
}

@article{Dine:1992wr,
    author = "Dine, Michael and Leigh, Robert G. and Huet, Patrick Y. and Linde, Andrei D. and Linde, Dmitri A.",
    title = "{Towards the theory of the electroweak phase transition}",
    eprint = "hep-ph/9203203",
    archivePrefix = "arXiv",
    reportNumber = "SLAC-PUB-5741, SCIPP-92-07, SU-ITP-92-7",
    doi = "10.1103/PhysRevD.46.550",
    journal = "Phys. Rev. D",
    volume = "46",
    pages = "550--571",
    year = "1992"
}

@article{Dine:1992vs,
    author = "Dine, Michael and Leigh, Robert G. and Huet, Patrick and Linde, Andrei D. and Linde, Dmitri A.",
    title = "{Comments on the electroweak phase transition}",
    eprint = "hep-ph/9203201",
    archivePrefix = "arXiv",
    reportNumber = "SLAC-PUB-5740, SCIPP-92-06, SU-ITP-92-6",
    doi = "10.1016/0370-2693(92)90026-Z",
    journal = "Phys. Lett. B",
    volume = "283",
    pages = "319--325",
    year = "1992"
}

@article{Kobakhidze:2017mru,
    author = "Kobakhidze, Archil and Lagger, Cyril and Manning, Adrian and Yue, Jason",
    title = "{Gravitational waves from a supercooled electroweak phase transition and their detection with pulsar timing arrays}",
    eprint = "1703.06552",
    archivePrefix = "arXiv",
    primaryClass = "hep-ph",
    doi = "10.1140/epjc/s10052-017-5132-y",
    journal = "Eur. Phys. J. C",
    volume = "77",
    number = "8",
    pages = "570",
    year = "2017"
}

@article{Dent:2024bhi,
    author = "Dent, James B. and Dutta, Bhaskar and Rai, Mudit",
    title = "{Imprints of early universe cosmology on gravitational waves}",
    eprint = "2411.09757",
    archivePrefix = "arXiv",
    primaryClass = "hep-ph",
    doi = "10.1007/JHEP03(2025)098",
    journal = "JHEP",
    volume = "03",
    pages = "098",
    year = "2025"
}

@article{Barni:2025ced,
    author = "Barni, Giulio and Tesi, Andrea",
    title = "{Super-heated first order phase transitions}",
    eprint = "2508.08362",
    archivePrefix = "arXiv",
    primaryClass = "hep-ph",
    doi = "10.1007/JHEP03(2026)188",
    journal = "JHEP",
    volume = "03",
    pages = "188",
    year = "2026"
}

@article{Ai:2025vfi,
    author = "Ai, Wen-Yuan and Huang, Peisi and Xie, Ke-Pan",
    title = "{When inverse seesaw meets inverse electroweak phase transition: a novel path to leptogenesis}",
    eprint = "2510.09000",
    archivePrefix = "arXiv",
    primaryClass = "hep-ph",
    doi = "10.1007/JHEP02(2026)256",
    journal = "JHEP",
    volume = "02",
    pages = "256",
    year = "2026"
}

@article{Buen-Abad:2023hex,
    author = "Buen-Abad, Manuel A. and Chang, Jae Hyeok and Hook, Anson",
    title = "{Gravitational wave signatures from reheating}",
    eprint = "2305.09712",
    archivePrefix = "arXiv",
    primaryClass = "hep-ph",
    doi = "10.1103/PhysRevD.108.036006",
    journal = "Phys. Rev. D",
    volume = "108",
    number = "3",
    pages = "036006",
    year = "2023"
}

@article{Barni:2024lkj,
    author = "Barni, Giulio and Blasi, Simone and Vanvlasselaer, Miguel",
    title = "{The hydrodynamics of inverse phase transitions}",
    eprint = "2406.01596",
    archivePrefix = "arXiv",
    primaryClass = "hep-ph",
    doi = "10.1088/1475-7516/2024/10/042",
    journal = "JCAP",
    volume = "10",
    pages = "042",
    year = "2024"
}

@article{Barni:2025gnm,
    author = "Barni, Giulio and Blasi, Simone and Madge, Eric and Vanvlasselaer, Miguel",
    title = "{Gravitational waves from the sound shell model: direct and inverse phase transitions in the early Universe}",
    eprint = "2510.21439",
    archivePrefix = "arXiv",
    primaryClass = "hep-ph",
    reportNumber = "DESY-25-144, IFT-UAM/CSIC-25-118",
    doi = "10.1088/1475-7516/2026/03/066",
    journal = "JCAP",
    volume = "03",
    pages = "066",
    year = "2026"
}

@article{Hashino:2025fse,
    author = "Hashino, Katsuya and Kanemura, Shinya and Takahashi, Tomo and Tanaka, Masanori and Yoo, Chul-Moon",
    title = "{Super-critical primordial black hole formation via delayed first-order electroweak phase transition}",
    eprint = "2501.11040",
    archivePrefix = "arXiv",
    primaryClass = "hep-ph",
    reportNumber = "OU-HET-1260",
    doi = "10.1088/1475-7516/2025/09/006",
    journal = "JCAP",
    volume = "09",
    pages = "006",
    year = "2025"
}

@article{Hashino:2021qoq,
    author = "Hashino, Katsuya and Kanemura, Shinya and Takahashi, Tomo",
    title = "{Primordial black holes as a probe of strongly first-order electroweak phase transition}",
    eprint = "2111.13099",
    archivePrefix = "arXiv",
    primaryClass = "hep-ph",
    reportNumber = "OU-HET-1123",
    doi = "10.1016/j.physletb.2022.137261",
    journal = "Phys. Lett. B",
    volume = "833",
    pages = "137261",
    year = "2022"
}

@article{Sakstein:2017lfm,
    author = "Sakstein, Jeremy and Trodden, Mark",
    title = "{Baryogenesis via Dark Matter-Induced Symmetry Breaking in the Early Universe}",
    eprint = "1703.10103",
    archivePrefix = "arXiv",
    primaryClass = "hep-ph",
    doi = "10.1016/j.physletb.2017.09.059",
    journal = "Phys. Lett. B",
    volume = "774",
    pages = "183--188",
    year = "2017"
}

@article{Ferrante:2025avp,
    author = "Ferrante, Steven and Perelstein, Maxim and Yu, Bingrong",
    title = "{Coherent Freeze-Out of Dark Matter}",
    eprint = "2511.16731",
    archivePrefix = "arXiv",
    primaryClass = "hep-ph",
    doi = "10.1103/2f8m-hy53",
    journal = "Phys. Rev. Lett.",
    volume = "136",
    number = "20",
    pages = "201004",
    year = "2026"
}

@article{Emond:2021vts,
    author = "Emond, William T. and Ramazanov, Sabir and Samanta, Rome",
    title = "{Gravitational waves from melting cosmic strings}",
    eprint = "2108.05377",
    archivePrefix = "arXiv",
    primaryClass = "hep-ph",
    doi = "10.1088/1475-7516/2022/01/057",
    journal = "JCAP",
    volume = "01",
    number = "01",
    pages = "057",
    year = "2022"
}

@article{Dankovsky:2024ipq,
    author = "Dankovsky, I. and Ramazanov, S. and Babichev, E. and Gorbunov, D. and Vikman, A.",
    title = "{Numerical analysis of melting domain walls and their gravitational waves}",
    eprint = "2410.21971",
    archivePrefix = "arXiv",
    primaryClass = "hep-ph",
    doi = "10.1088/1475-7516/2025/02/064",
    journal = "JCAP",
    volume = "02",
    pages = "064",
    year = "2025"
}

@article{Ramazanov:2021eya,
    author = "Ramazanov, S. and Babichev, E. and Gorbunov, D. and Vikman, A.",
    title = "{Beyond freeze-in: Dark matter via inverse phase transition and gravitational wave signal}",
    eprint = "2104.13722",
    archivePrefix = "arXiv",
    primaryClass = "hep-ph",
    reportNumber = "INR-TH-2021-009",
    doi = "10.1103/PhysRevD.105.063530",
    journal = "Phys. Rev. D",
    volume = "105",
    number = "6",
    pages = "063530",
    year = "2022"
}

@article{Kawana:2022olo,
    author = "Kawana, Kiyoharu and Kim, TaeHun and Lu, Philip",
    title = "{PBH formation from overdensities in delayed vacuum transitions}",
    eprint = "2212.14037",
    archivePrefix = "arXiv",
    primaryClass = "astro-ph.CO",
    doi = "10.1103/PhysRevD.108.103531",
    journal = "Phys. Rev. D",
    volume = "108",
    number = "10",
    pages = "103531",
    year = "2023"
}

@article{Ai:2024cka,
    author = "Ai, Wen-Yuan and Heurtier, Lucien and Jung, Tae Hyun",
    title = "{Primordial black holes from an interrupted phase transition}",
    eprint = "2409.02175",
    archivePrefix = "arXiv",
    primaryClass = "astro-ph.CO",
    reportNumber = "KCL-PH-TH-2024-46, CTPU-PTC-24-28",
    doi = "10.1103/9yzd-r6kc",
    journal = "Phys. Rev. D",
    volume = "113",
    number = "2",
    pages = "023542",
    year = "2026"
}

@article{Azzola:2026mbq,
    author = "Azzola, Jacopo and Matsedonskyi, Oleksii and Weiler, Andreas",
    title = "{Inverse Electroweak Baryogenesis}",
    eprint = "2603.20414",
    archivePrefix = "arXiv",
    primaryClass = "hep-ph",
    month = "3",
    year = "2026"
}

@article{Jinno:2019jhi,
    author = "Jinno, Ryusuke and Seong, Hyeonseok and Takimoto, Masahiro and Um, Choong Min",
    title = "{Gravitational waves from first-order phase transitions: Ultra-supercooled transitions and the fate of relativistic shocks}",
    eprint = "1905.00899",
    archivePrefix = "arXiv",
    primaryClass = "astro-ph.CO",
    reportNumber = "DESY 19-067, DESY-19-067, CTPU-PTC-19-12, KEK-TH-2125",
    doi = "10.1088/1475-7516/2019/10/033",
    journal = "JCAP",
    volume = "10",
    pages = "033",
    year = "2019"
}

@article{Xiao:2023dbb,
    author = "Xiao, Yang and Yang, Jin Min and Zhang, Yang",
    title = "{Implications of nano-Hertz gravitational waves on electroweak phase transition in the singlet dark matter model}",
    eprint = "2307.01072",
    archivePrefix = "arXiv",
    primaryClass = "hep-ph",
    doi = "10.1016/j.scib.2023.11.025",
    journal = "Sci. Bull.",
    volume = "68",
    pages = "3158--3164",
    year = "2023"
}

@article{Giombi:2025tkv,
    author = "Giombi, Lorenzo and Dahl, Jani and Hindmarsh, Mark",
    title = "{Acoustic gravitational waves beyond leading order in bubble over Hubble radius}",
    eprint = "2504.08037",
    archivePrefix = "arXiv",
    primaryClass = "gr-qc",
    reportNumber = "HIP-2025-13/TH",
    month = "4",
    year = "2025"
}

@article{Liu:2021svg,
    author = "Liu, Jing and Bian, Ligong and Cai, Rong-Gen and Guo, Zong-Kuan and Wang, Shao-Jiang",
    title = "{Primordial black hole production during first-order phase transitions}",
    eprint = "2106.05637",
    archivePrefix = "arXiv",
    primaryClass = "astro-ph.CO",
    doi = "10.1103/PhysRevD.105.L021303",
    journal = "Phys. Rev. D",
    volume = "105",
    number = "2",
    pages = "L021303",
    year = "2022"
}

@article{Gouttenoire:2023naa,
    author = "Gouttenoire, Yann and Volansky, Tomer",
    title = "{Primordial black holes from supercooled phase transitions}",
    eprint = "2305.04942",
    archivePrefix = "arXiv",
    primaryClass = "hep-ph",
    doi = "10.1103/PhysRevD.110.043514",
    journal = "Phys. Rev. D",
    volume = "110",
    number = "4",
    pages = "043514",
    year = "2024"
}

@article{Kanemura:2024pae,
    author = "Kanemura, Shinya and Tanaka, Masanori and Xie, Ke-Pan",
    title = "{Primordial black holes from slow phase transitions: a model-building perspective}",
    eprint = "2404.00646",
    archivePrefix = "arXiv",
    primaryClass = "hep-ph",
    doi = "10.1007/JHEP06(2024)036",
    journal = "JHEP",
    volume = "06",
    pages = "036",
    year = "2024"
}

@article{Flores:2024lng,
    author = "Flores, Marcos M. and Kusenko, Alexander and Sasaki, Misao",
    title = "{Revisiting formation of primordial black holes in a supercooled first-order phase transition}",
    eprint = "2402.13341",
    archivePrefix = "arXiv",
    primaryClass = "hep-ph",
    reportNumber = "IPMU23-0053, YITP-23-169",
    doi = "10.1103/PhysRevD.110.015005",
    journal = "Phys. Rev. D",
    volume = "110",
    number = "1",
    pages = "015005",
    year = "2024"
}

@article{Lewicki:2024ghw,
    author = "Lewicki, Marek and Toczek, Piotr and Vaskonen, Ville",
    title = "{Black Holes and Gravitational Waves from Slow First-Order Phase Transitions}",
    eprint = "2402.04158",
    archivePrefix = "arXiv",
    primaryClass = "astro-ph.CO",
    doi = "10.1103/PhysRevLett.133.221003",
    journal = "Phys. Rev. Lett.",
    volume = "133",
    number = "22",
    pages = "221003",
    year = "2024"
}

@article{Lewicki:2024sfw,
    author = "Lewicki, Marek and Toczek, Piotr and Vaskonen, Ville",
    title = "{Black holes and gravitational waves from phase transitions in realistic models}",
    eprint = "2412.10366",
    archivePrefix = "arXiv",
    primaryClass = "astro-ph.CO",
    doi = "10.1016/j.dark.2025.102075",
    journal = "Phys. Dark Univ.",
    volume = "50",
    pages = "102075",
    year = "2025"
}

@article{Ai:2026zrs,
    author = "Ai, Wen-Yuan and Xie, Ke-Pan",
    title = "{Reviving primordial black hole formation in slow first-order phase transitions}",
    eprint = "2605.11332",
    archivePrefix = "arXiv",
    primaryClass = "hep-ph",
    month = "5",
    year = "2026"
}

@article{Jinno:2023vnr,
    author = "Jinno, Ryusuke and Kume, Jun'ya and Yamada, Masaki",
    title = "{Super-slow phase transition catalyzed by BHs and the birth of baby BHs}",
    eprint = "2310.06901",
    archivePrefix = "arXiv",
    primaryClass = "hep-ph",
    reportNumber = "TU-1209, RESCEU-18/23",
    doi = "10.1016/j.physletb.2024.138465",
    journal = "Phys. Lett. B",
    volume = "849",
    pages = "138465",
    year = "2024"
}

@article{Wang:2026zvz,
    author = "Wang, Xiao and Bal{\'a}zs, Csaba and Ding, Ran and Tian, Chi",
    title = "{How large are curvature perturbations from slow first-order phase transitions? A gauge-invariant analysis}",
    eprint = "2601.14412",
    archivePrefix = "arXiv",
    primaryClass = "hep-ph",
    doi = "10.1103/y9ks-n9sv",
    journal = "Phys. Rev. D",
    volume = "113",
    number = "12",
    pages = "123026",
    year = "2026"
}

@article{Franciolini:2025ztf,
    author = "Franciolini, Gabriele and Gouttenoire, Yann and Jinno, Ryusuke",
    title = "{Curvature Perturbations from First-Order Phase Transitions: Implications to Black Holes and Gravitational Waves}",
    eprint = "2503.01962",
    archivePrefix = "arXiv",
    primaryClass = "hep-ph",
    reportNumber = "CERN-TH-2025-044, KOBE-COSMO-25-05",
    doi = "10.1103/tfcx-kzqx",
    journal = "Phys. Rev. Lett.",
    volume = "136",
    number = "17",
    pages = "171404",
    year = "2026"
}

\end{document}